\documentclass[hidelinks,onefignum,onetabnum]{SIAM_helpers/siamart250211}

\usepackage{lipsum}
\usepackage{amsfonts}
\usepackage{graphicx}
\usepackage{epstopdf}
\usepackage{algorithmic}
\ifpdf
  \DeclareGraphicsExtensions{.eps,.pdf,.png,.jpg}
\else
  \DeclareGraphicsExtensions{.eps}
\fi

\newsiamremark{remark}{Remark}
\newsiamremark{hypothesis}{Hypothesis}
\crefname{hypothesis}{Hypothesis}{Hypotheses}
\newsiamthm{claim}{Claim}
\newsiamremark{fact}{Fact}
\crefname{fact}{Fact}{Facts}

\headers{Data assimilation and model validation}{
Weinburd, 
Strickland,
Maclean, 
Hohn,
Green, 
Everett, 
Bernoff
}

\title{
Data assimilation and model validation\\ for collective behavior\thanks{Submitted to the arXiv \today.
}}

\author{
Jasper Weinburd\thanks{University of St.~Thomas, Saint Paul, MN
(\email{jasper.weinburd@stthomas.edu}).}
\and 
John Maclean\thanks{Adelaide University, Adelaide, SA, 5005, Australia
(\email{john.maclean@adelaide.edu.au}).}
\and 
W.~Christopher Strickland\thanks{University of Tennessee, Knoxville, TN
(\email{cstric12@utk.edu}).} 
\and 
Rebecca A.~Everett\thanks{Haverford College, Haverford, PA    
(\email{reverett@haverford.edu}).}
\and 
Maryann~E.~Hohn\thanks{Institute for Defense Analyses, Center for Computing Sciences, Bowie, MD
(\email{mehohn@super.org}).}
\and 
J.~Edward F.~Green\thanks{Adelaide University, Adelaide, SA, 5005, Australia
(\email{edward.green@adelaide.edu.au}).}
\and    
Andrew J.~Bernoff\thanks{Harvey Mudd College, Claremont, CA  
(\email{bernoff@g.hmc.edu}).}
}

\usepackage{amsopn}

\usepackage{amsmath,amssymb}

\usepackage{changepage}

\usepackage{textcomp,marvosym}

\usepackage[numbers,sort&compress]{natbib}

\usepackage{nameref,hyperref}

\usepackage[nopatch=eqnum]{microtype}
\DisableLigatures[f]{encoding = *, family = * }

\usepackage{array}

\newcolumntype{+}{!{\vrule width 2pt}}

\newlength\savedwidth

\raggedright
\usepackage[aboveskip=1pt,labelfont=bf,labelsep=period,justification=raggedright,singlelinecheck=off]{caption}
\renewcommand{\figurename}{Fig}

\makeatletter
\renewcommand{\@biblabel}[1]{\quad#1.}
\makeatother

\usepackage{enumitem}

\crefname{enumi}{}{}
\crefname{enumii}{}{}
\crefname{enumiii}{}{}
\crefname{enumiv}{}{}
\usepackage{xargs}                      % Use more than one optional parameter in a new commands
\usepackage[pdftex,dvipsnames,table]{xcolor}  % Coloured text, rows in tables, etc.
\usepackage[colorinlistoftodos,prependcaption,textsize=scriptsize]{todonotes}
\newcommandx{\note}[2][1=]{\todo[inline,linecolor=black,backgroundcolor=yellow!5,bordercolor=yellow,#1]{#2}}
\newcommandx{\td}[2][1=]{\todo[inline,linecolor=cyan,backgroundcolor=cyan!5,bordercolor=cyan,#1]{To do. #2}}
\newcommandx{\jm}[2][1=]{\todo[inline,linecolor=teal,backgroundcolor=teal!5,bordercolor=teal,#1]{#2}}
\newcommandx{\jw}[2][1=]{\todo[linecolor=violet,backgroundcolor=violet!5,bordercolor=violet,#1]{JW: #2}}
\newcommandx{\ab}[2][1=]{\todo[linecolor=OliveGreen,backgroundcolor=OliveGreen!5,bordercolor=OliveGreen,#1]{AB: #2}}
\newcommand{\rev}[1]{#1} %{{\color{teal}#1}} % revert these to standard black text
\newcommand{\revv}[1]{#1}%{{\color{teal}#1}}
\makeatletter 
\@mparswitchfalse%
\makeatother
\reversemarginpar %if you want them on the left of your twosided document.

\newcommand{\sa}{\emph{simple averaging model}}
\newcommand{\nn}{\emph{nearest neighbor model}}
\newcommand{\nul}{\emph{no interaction model}}

\newcommand{\w}{\omega}
\newcommand{\wav}{\omega_{\text{a}}}
\newcommand{\wnn}{\omega_\text{n}}
\renewcommand{\l}{\ell}
\newcommand{\lav}{\ell_{\text{a}}}
\newcommand{\lnn}{\ell_{\text{n}}}
\renewcommand{\c}{c}
\newcommand{\cav}{c_{\text{a}}}
\newcommand{\cnn}{c_{\text{n}}}

\newcommand{\cnoise}{\epsilon}

\newcommand{\wnoise}{\omega_{noise}}

\newcommand{\kms}{k_{ms}}
\newcommand{\ksm}{k_{sm}}
\newcommand{\pms}{p_{ms}}
\newcommand{\psm}{p_{sm}}
\newcommand{\cO}{{\mathcal{O}}}
\newcommand{\Sone}{S}
\newcommand{\Stwo}{S^*}{{}}
\newcommand{\Soneset}{\mathcal{S}}
\newcommand{\Stwoset}{\mathcal{S}^*}
\newcommand{\Stwot}{\tilde{S}^*}

\DeclareMathOperator*{\argmin}{arg\,min}

\newcommand{\ND}{\mathcal{N}}
\newcommand{\unit}{\mathbf{u}}
\newcommand{\Deltat}{\Delta t}
\newcommand{\taut}{\mathcal{T}}

\newcommand{\thPred}{\hat{\theta}}

\newcommand{\DthPred}{\widehat{\Delta\theta}}

\newcommand{\FVU}{\text{FVU}}
\newcommand{\ESS}{\text{ESS}}

\newtheorem*{nullhyp}{Null Hypothesis $\mathbf{H_0}$}
\newtheorem*{althyp}{Alternative Hypothesis $\mathbf{H_a}$}

\usepackage[toc,page]{appendix}
\usepackage{placeins}
\usepackage{multicol}
\usepackage{multirow}
\ifpdf
\hypersetup{
  pdftitle={Data assimilation and model validation},
  pdfauthor={Weinburd, 
  Maclean,
  Strickland, 
  Everett, 
  Hohn,
  Green,
  Bernoff}
}
\fi

\providecommand{\noopsort}[1]{}

\begin{document}

\maketitle

% REQUIRED
\begin{abstract}
Numerous biological systems exhibit self-organized collective migration, consisting of aligned groups of individuals with no leader. Many models have been proposed for the interaction of agents in these groups, leading to a multitude of mechanisms that plausibly could produce the observed aligned motion. Even with plentiful and detailed field observations, distinguishing between these models and tuning the parameters within them is challenging at best, particularly when the data includes a large proportion of noise. In this paper we describe an algorithm for validating proposed models. Initially, we apply a Bayesian particle filter to tune the parameters in a candidate model by examining field data on the microscale using the instantaneous positions and orientations of the agents. We also estimate the amplitude of an additive Brownian noise. If a candidate mechanism produces a plausible navigation model, we then simulate the corresponding agent-based model and look at macroscale observables, such as polarization (which measures alignment). Finally, we compare the macroscale observables of the simulated data to those of field data and test for a match. We prototype this method on trajectory data for aligned hopper bands of the Australian plague locust (\emph{Chortoicetes terminifera}). We consider two models for locust interaction: one that considers only the nearest neighbor and one that considers an average over many neighbors. Both of these mechanisms produce plausible microscale models, but the first model fails the macroscale alignment test while the second passes, yielding a plausible interaction model. This promising result validates the proposed strategy; looking forward, we plan to test a broader array of potential interaction models and macroscale observables to further elucidate which mechanisms may explain the observed behavior.

\end{abstract}
\enlargethispage{\baselineskip}
% REQUIRED
% REQUIRED

\newpage

\section{Introduction}
\label{sec:intro}
\begin{figure}[b!]
    \centering
% this figure created with the google slides document here:
    % https://docs.google.com/presentation/d/1MCMpYaMwSOA5GD3nS06HtrN2456l2j_6DsqVEZ_Fmik/edit?usp=sharing
    \includegraphics[width=0.95\textwidth]{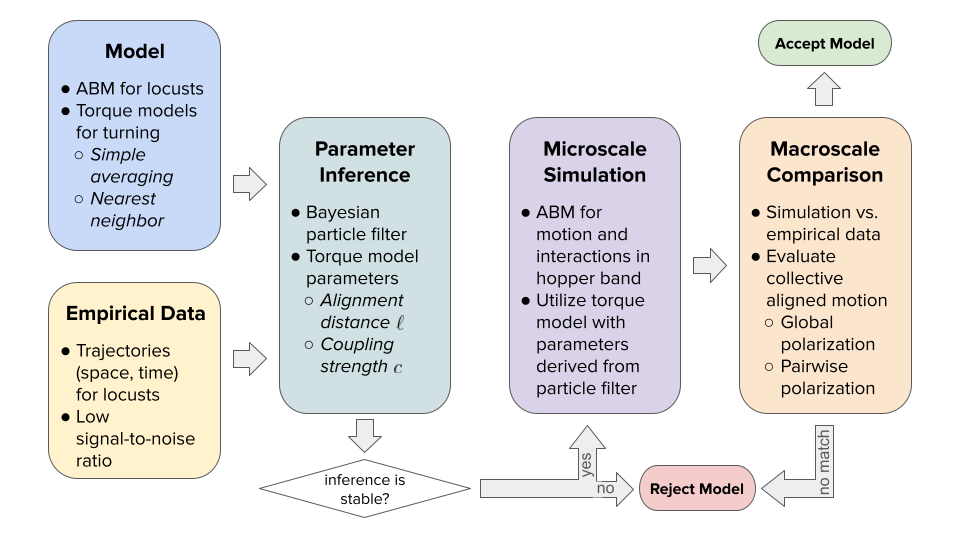}
    \caption{A visual outline of our data assimilation and model validation framework. Given a candidate \emph{torque model} (that is, a model for how an agent turns in response to the configuration of its neighbors), we use locust field data to infer model parameters using a Bayesian particle filter. Assuming this process is stable, the resulting parameters are incorporated into an agent-based model (ABM) to simulate microscale interactions. We then compute macroscale metrics corresponding to collective behavior (e.g., polarization of the swarm) and evaluate the success of the model by comparing to the same metrics computed from the empirical data.     
    }
    \label{fig-flow}
\end{figure}

Mathematical biologists, notably those that study locusts, are inundated with models of how individual behavior drives collective motion \cite{VicCziBen1995, CziBarVic1997, AriAya2015,VicZaf2012, BuhSumCou2006,BuhSwoSim2012,Romanczuk2009,BasRom2020,KroAyaKam2024,SriLiGor2020, GorGovCou2024}. In many physical systems, the interaction of particles is governed by known forces and Newton's law, leading to a single well-defined model. By contrast biologists, guided by plentiful observation and some knowledge of neural capability, are forced to ask the question (speaking colloquially) ``\emph{what is a locust thinking?}'', or more specifically, ``\emph{how does a locust process sensory input to make choices about locomotion?}'' The difficulty is that many models of individual decisions (what we call the \emph{microscale}) may produce the collective behaviors observed in the field or the lab (what we call the \emph{macroscale}). This paper constructs a framework for evaluating microscale navigational mechanisms as possible drivers of macroscale collective behavior which is illustrated in \cref{fig-flow}.

Specifically, given an agent-based model (ABM), our framework assimilates experimental trajectory data for individuals, estimates the parameters in the model, and assesses whether it is a plausible candidate by comparing the macroscale behavior manifested by the ABM to that observed in the field or the lab. The data assimilation makes use of only the microscale data by applying a Bayesian particle filter to each trajectory. This filter infers the optimal parameters for a candidate interaction model in the ABM. Using the resulting parameters, we generate computer simulations of the hopper band and then compare collective properties of the simulations to collective properties of the original data. Models that fail to match empirical metrics such as polarization (a measure of alignment) are rejected. Any remaining models that were not rejected have been optimally parametrized by the particle filter. Our approach represents a novel formalization and implementation for evaluating individual behaviors as drivers of collective motion.

In the next few subsections, we describe the components of this model validation framework. 

\subsection{Model: Agent-based models for locusts}
\label{sec:int_abm}

For decades the standard model of locust hopper bands has been some version of a self-propelled particle (SPP) model \cite{VicCziBen1995, CziBarVic1997, AriAya2015,VicZaf2012, BuhSumCou2006,BuhSwoSim2012,Romanczuk2009}. Such models consider each locust as an individual particle whose velocity is determined through interactions with the state of nearby neighbors. Many of these models specify that a locust explicitly aligns with nearby conspecifics, which leads to the empirically observed aligned collective motion at sufficient densities \cite{BuhSumCou2006}. These models may also include the pause-and-go transitions \cite{AriOphLev2014} observed in many locust species \cite{Weinburd2024}. Almost all these models include an additive noise reflecting the randomness observed in nature \cite{AriAya2015}. 
More recently, focus has shifted to models of locust's visual input \cite{BasRom2020,KroAyaKam2024} and the associated neural processing of this input \cite{SriLiGor2020, GorGovCou2024}. There is emerging agreement that locusts navigate by a decision-making process that selects a bearing based on visual input
\cite{BleSheKam2024, BleGalAya2026, SayCouPet2025}. 

The framework introduced by this paper includes a class of ABMs that vary by substituting different functional forms for the influence of nearby neighbors on a focal individual's direction of motion. We refer to this effect as the \emph{torque model} since it influences the locust's body angle. We think of the torque model as a modular piece of the larger ABM.
In this paper, we evaluate two torque models from the classic SPP alignment paradigm, a \sa{} and a \nn.

\subsection{Empirical Data: Individual trajectories for locusts}
\label{sec:int_fieldData}

Our parameter inference leverages the distinctive data of \citet{Weinburd2024} for the Australian plague locust, \emph{Chortoicetes terminifera}, by taking advantage of its structure as time series for individuals. Most empirical studies of locusts are restricted to either field studies of the swarm as a whole, such as \cite{Uvarov1966, Clark1949, BuhSwoCli2011}, or laboratory experiments with small numbers of locusts, such as \cite{BuhSumCou2006, AriOphLev2014}. A notable predecessor to the data used here recorded individual positions of insects in the field but did not go so far as linking them to create trajectories  \cite{BuhSwoCli2011}. So far as we are aware, the only other data from the field amenable to our methods was analyzed in \cite{GorObeCos2024}. That data was extracted from video of a different species known as the desert locust, \emph{Schistocerca gregaria}, and thus represents an interesting but distinct opportunity for model evaluation.

It is difficult to overstate the level of noise in these data. A sample of the original video is available as supplemental material in \cite{Weinburd2024}, or see \cref{app:vids} for a direct link.
%\td{include direct link?}
When watching the video, the motion of each individual insect appears nearly random as they crawl, pause, turn, and hop. Collisions and crash landings from especially large hops are commonplace. Yet there is a clear trend in the motion from right to left across the screen. What we are observing is a form of collective behavior sometimes called \emph{emergent consensus}, whereby a very small effect compounds through many similar but independent agents to create a significant decision on behalf of the whole.

In formulating our class of ABMs, we elect to model the diverse biological causes of randomness as a single additive brownian noise; we examine this assumption in great detail in Appendix \ref{appendix:noise} . In evaluating the fit of our model in \cref{sec:res_signoise}, we discuss the magnitude of this noise and its importance becomes especially evident. In addition to the large noise in the data, there is a weak but consistent signal as evidenced by the trend in motion. This signal is drawn out by our data assimilation methods and used to infer model parameters.

\subsection{Parameter Inference: Data assimilation via Bayesian particle filter} %in agent-based models
\label{sec:int_dataAss}
Data assimilation refers to a collection of techniques that incorporate data into models.  In our framework, this process is used to tune model parameters at each time step to reproduce individual locust motions as faithfully as possible. Notably this parameter tuning makes use of only microscale information. %Our particular goal, only addressed at the end of the manuscript, is to address whether a model can reproduce locust \emph{collective} motion. 
We adopt the Bayesian point of view on the data assimilation problem, which is to say that we view model outputs as indicators of a prior distribution and seek to fuse the prior information with the data by choice of a suitable likelihood function. 

There is a tension in data assimilation between skillful inference of complex phenomena, like model parameters, and a curse of dimensionality associated with the size of the data and state spaces %\textcolor{red}{RE: how are we determining order of the citations?} 
\cite{snyder_performance_2015,liu_combined_2001,snyder_obstacles_2008,bengtsson_curse--dimensionality_2008}. We will use a classical ``optimal proposal'' Particle Filter \cite{leeuwen_particle_2019,doucet_sequential_2000}, further modified to ameliorate the curse of dimensionality and efficiently estimate parameters in agent-based models.

\subsection{Microscale Simulation \& Macroscale Comparison}
\label{sec:int_macro}

We use the ABM with the fit parameters to simulate a band of locusts with the same number of individuals and domain size as the field observations. This allows for a macroscale comparison of the ABM simulations and the  empirical data. For this system, we are most interested in comparing the collective alignment of the agents which reflects coherent marching. We use two measures of \emph{polarization}, a positive quantity that increases to unity for a completely aligned configuration of agents (see section \ref{sec:meth_metrics}).
Global polarization measures the alignment of the ensemble of all the agents while pairwise polarization considers the mean alignment of the ensemble of randomly chosen pairs of agents. In Appendix \ref{Appendix:Polarization}, we compute the distribution of these metrics for a large number of agents with uniformly distributed orientations. This information can be used to construct a null hypothesis for a swarm being unaligned -- rejection of this null hypothesis is our characterization of an aligned configuration of agents.

\subsection{Paper organization}
In the next section, we describe our data {({\cref{sec:meth_noisyData})}}, introduce our class of agent-based models {({\cref{sec:meth_abm})}}, outline our methods for data assimilation {({\cref{sec:meth_paramEst,sec:meth_partFilt})}}, and define our metrics for collective aligned motion of a hopper band {({\cref{sec:meth_metrics})}}.
\Cref{sec:results} first  reports the optimal parameters inferred by our particle filter {({\cref{sec:res_partFilt}})}, then quantifies the low signal-to-noise ratio of our data {({\cref{sec:res_signoise}})}, next compares collective metrics from simulations to that of the empirical data {({\cref{sec:res_acc,sec:res_metrics}})}, and finally evaluates a null hypothesis for each model {(\cref{sec:res_hyptesting})}. \Cref{sec:discussion} discusses our particular findings from the present application of our framework and highlights its general nature, including a list of several additional interaction models we hope to evaluate in the future. 
Finally, the appendices include additional technical information on our particle filter, how we estimated the magnitude of the noise in our data, a detailed description of our simulation procedures, the related code and data, and additional figures and sample videos.

\section{Methods, models, and data}
\label{sec:methods}

\subsection{Trajectory data from a hopper band}
\label{sec:meth_noisyData}
The data used in our analysis contains information at the \emph{microscale}; specifically, it consists of space-time trajectories for individual locusts marching in a hopper band naturally occurring in the wild. The data is originally presented in \cite{Weinburd2024} where it is extracted from video recorded during an outbreak of the Australian plague locust, \emph{Chortoicetes terminifera}, outside of Hillston, New South Wales, in 2010. In total, the data include over three-million positions and nearly twenty-thousand individual trajectories in twenty-seven one-minute clips. We apply our methods here to only video clips 1, 2, and 3, which are all recordings of a single hopper band. Naming conventions for these clips, as well as other details such as origin and construction of these numerical data from video, can be found in \cite{Weinburd2024}.

In \cref{tab:data_summary}, we present summary statistics for data features relevant to our parameter inference. Each of the three clips we use here consists of 60 seconds of video at 25 frames per second for a total of 1500 frames. Not all locusts are in every frame, so we record the number of observations available for our inference. In each frame, each locust is classified as either moving or stationary, but we use only moving locusts as focal individuals for our parameter inference. The key data features of the $j$\textsuperscript{th} locust are the \emph{position} $\mathbf x_j = ( x_j,y_j ) $ and the \emph{orientation} $\theta_j$ (as measured by the angle of its direction of motion compared to the positive $x$-axis). The average number of neighbors within 0.14 meters is reported in the second to last column from the right. The length scale is chosen based on the observation in \cite{BuhSwoCli2011} that the orientations of locusts were correlated at a maximum distance of 0.135 meters. To demonstrate the consistency of the aligned motion throughout each clip, we report a confidence interval for the mean orientation (averaged over all frames) in the last column.

\renewcommand{\arraystretch}{1.25}
\begin{table}[h!]
    \resizebox{\textwidth}{!}{
    \centering
    \rowcolors{2}{MidnightBlue!7}{darkgray!5}
    \begin{tabular}{|c|c|c|c|c|c|c|}
        \hline
        & \begin{tabular}{@{}c@{}} number of \\ trajectories\end{tabular} & 
        \begin{tabular}{@{}c@{}} number of \\ observations\end{tabular} & 
        \begin{tabular}{@{}c@{}} percent \\ moving\end{tabular} & 
        \begin{tabular}{@{}c@{}} average moving \\ speed (m/sec)\end{tabular} & 
        \begin{tabular}{@{}c@{}}average number \\ of neighbors \end{tabular} &
        \begin{tabular}{@{}c@{}}average orientation \\ (radians) \end{tabular}\\
        \hline
        clip 1 & 1408 & 195399 & 86.0\% & 0.1018 & 7.54 & $3.11 \pm 0.0019$\\
        \hline
        clip 2 & 1520 & 217823 & 87.8\% & 0.09171 & 9.52 & $3.13 \pm 0.0020$\\
        \hline
        clip 3 & 1739 & 227080 & 90.1\% & 0.09537 & 8.26 & $3.09 \pm 0.0019$\\
        \hline
    \end{tabular}
} %end resizebox
    \caption{Summary statistics of data features from \cite{Weinburd2024}, which we use to tune the parameters in our model. The average orientation (right column) is reported with bounds of a 95\%-confidence interval.}
    \label{tab:data_summary}
\end{table}

\subsection{A class of models for locust motion: Self-propelled particles}
\label{sec:meth_abm}
Our class of agent-based models (ABMs) takes after the classic model of \citet{VicCziBen1995}. Let $\mathbf x_j = (x_j,y_j)$ be the spatial coordinates of the $j$\textsuperscript{th} locust and $\theta_j$ be its body's orientation relative to the positive $x$ axis. We include pause-and-go motion of locusts encoded in a state variable $s_j\in\{0,1\}$ (0 for stationary and 1 for moving) and speeds that vary in time $v_j(t)$ for each locust. The equations of motion for our self-propelled particles are
\begin{subequations}\label{eqn:EOM}
    \begin{alignat}{1}
    \frac{d \mathbf x_j}{dt} & = s_j(t) v_j(t) \unit(\theta_j)
    \label{subeqn:velocity} \\
      \frac{d \theta_j}{dt} & = \w_j + \wnoise
      \label{subeqn:torque}
    \end{alignat}
  \end{subequations}
where $\unit(\theta_j)=\langle\cos\theta_j, \sin\theta_j\rangle$ is a unit vector in the direction of $\theta_j$, $\wnoise$ is a stochastic noise term, and $\w_j$ is the influence of nearby neighbors on the $j$\textsuperscript{th} locust's angle -- which we call the \emph{torque} and describe in detail in a subsection below.

\subsubsection*{Pause-and-go motion} We model $s_j(t)$ as a continuous-time Markov process with two states: stationary and moving. We write the transition rates as $k_{sm}$ (stationary to moving) and $k_{ms}$ (moving to stationary), which are the same for all locusts and estimated from our empirical data in \cref{sec:meth_paramEst}.

\subsubsection*{Variable speeds} Upon entering the moving state at a given time $t$, a locust draws a speed $v_j(t)$ from a distribution of possible speeds $\mathcal V$. That locust's speed remains constant until it enters the stationary state. The true distribution of locust speeds $\mathcal V$ is, of course, unknown, so in practice we approximate $\mathcal V$ simply by using a large collection of empirically observed speeds from our data (see \cref{sec:meth_paramEst}).

\subsubsection*{Noise in orientation}

Biological processes are inherently noisy. For locust motion, noise might arise both through an insect's imperfect sensing and from its inability to respond perfectly to stimuli. Noise also captures the insect-scale inhomogeneities in the environment.
We model the effect of noise on a locust's heading as
\begin{equation}
\wnoise = \sqrt{\cnoise} \, \dot{W},
\end{equation}
where $\dot{W}$ is stochastic (white) noise (the derivative of a Wiener process) and $\epsilon$ scales the noise amplitude. When we discretize time in the numerical implementation of our model, this noise term is integrated over a timestep giving rise to a Wiener process. Thus, a Gaussian random variable is added at each time step, 
\begin{equation}
\int_{t=T}^{t=T+\Delta t} \wnoise \, dt = \sqrt{\cnoise}
\int_{t=T}^{t=T+\Delta t} \dot{W} \, dt 
=\sqrt{\cnoise} [ W(T+ \Delta t) - W(T) ]
\sim  \mathcal{N}(0,\cnoise \Delta t)
\label{eqn:white_noise}
\end{equation}
where $ \sim \mathcal{N}(0,\sigma^2)$ indicates that a value is drawn from a normal distribution with mean zero and variance $\sigma^2$. %This scaling of the noise is chosen so that in the absence of any external torque ($\w=0$) the probability distribution of $\theta$ is governed by the diffusion equation with diffusion constant $\epsilon$ (as described in Appendix \ref{appendix:noise}).

    \subsubsection*{Torque models}
    \label{sec:meth_torque}
We refer to the term $\w_j$ as a torque and treat it as a function of nearby neighbors' positions and orientations at each given time. In symbols,
\[
\w_j = \w_j\left( \{ \mathbf{x}_i(t), \theta_i(t)\} \right) 
\]
where $i$ indexes the neighbors near the $j$\textsuperscript{th} locust at time $t$.
We call a particular choice of function a \emph{torque model}. Choosing the torque model specifies a choice of model from our class of ABMs.

For the remainder of this work, we restrict ourselves to three torque models:
\begin{itemize}
    \item the \nul{}, where there is no interaction between locusts;
    \item the \sa, where a focal locust turns towards the average of all neighbors within a given radius;
    % This is run ID 0001
    \item and the \nn, where a focal locust turns towards their closest neighbor.
    % This is run 0005
    % The difference is that 0003 fixes the interaction distance and gets a small c_1, while 0005 fits the interaction distance and has a large c_1
\end{itemize}
The first of these has no parameters, while the latter two each have two parameters that we will infer using our data described earlier. These parameters are the \emph{alignment distance} $\l$ (a maximal length scale between nearby locusts, measured in meters) and the \emph{coupling strength} $\c$ (a non-dimensional scaling factor for the magnitude of interactions between locusts).

Before detailing the torque models, some preliminary notation is helpful. Let
$$I_\l(x) = \begin{cases} 
0, & x>\l\\
1, & x\leq \l\end{cases}$$
be the indicator function in a positive interval of length $\l$. Let $d_{ij} = |\mathbf{x}_j - \mathbf{x}_i|$ be the distance between the $i$\textsuperscript{th} and $j$\textsuperscript{th} locusts. Let $K_j$ be the number of neighbor locusts within the alignment distance $\l$ of locust $j$. 

The \nul{} simply sets $\w_j = 0$, so that there is no interaction between locusts. The dynamics of locust motion are completely random, governed solely by the state switching rates $k_{sm}, k_{ms}$, the speeds $v_j$, and the noise $\wnoise$. This model is our ``straw man'' to which we compare our other torque models.

The \sa{} is derived from the idea that a focal locust adjusts its orientation to better match the average direction of its neighbors. This idea is inspired by experimental results displaying alignment of locusts with conspecifics and also has deep roots in the modeling of collective behavior \cite{VicCziBen1995, CouKraJam2002, BuhSumCou2006}.
Mathematically, the torque is given by
\begin{equation}
    \w_j = (\wav)_j \equiv  \frac{\cav}{K_j} \sum_{i=1}^{K_j} I_{\lav}(d_{ij}) \sin(\theta_i-\theta_j),
    \label{eqn:simple_averaging}
\end{equation}
for $K_j >0$ and $\w_j=0$ when there are no neighbors closer than $\lav$.
The sine function is linear at leading order, so the focal locust is affected by an ``average" of nearby neighbors.
% mention Kuramoto?
Note that we have appended subscripts to the coupling strength $\c=\cav$ and alignment distance $\l=\lav$ to notate their particular values within this model.

The \nn{} restricts the neighbor influence to a single individual. Mathematically, it represents a simplification of the \sa{} where we replace the sum with only the closest neighbor.
In symbols, if $k$ is the index of the closest neighbor to the $j$\textsuperscript{th} locust then 
% \begin{equation}
%     \w = \wnn \equiv \cnn I_{\lnn}(d_{ik}) \sin(\theta_i-\theta_k).
% \end{equation}
\begin{equation}
    \w_j = (\wnn)_j \equiv \cnn I_{\lnn}(d_{jk}) \sin(\theta_k-\theta_j).
    \label{eqn:nearest_neighbor}
\end{equation}
The indicator function $I_{\lnn}(d_{jk})$ vanishes if the nearest neighbor is too far away (that is, if $d_{jk} > \lnn$).
Again, we append subscripts to specify that the parameters $\c=\cnn$ and $\l = \lnn$ are related to the \nn.

\subsection{Parameters estimated directly from data}
\label{sec:meth_paramEst}
We leverage summary statistics of our data to directly estimate parameters that are common to our class of ABMs, that is, the parameters \textbf{not} included in the torque model. Torque model parameters are instead inferred via data assimilation.

For each one-minute clip of data, we directly estimate the average number of locusts ($n$) within the video frame, the switching rates ($\ksm$ and $\kms$), the distribution of speeds ($\mathcal{V}$), and the magnitude of noise in the orientation ($\epsilon$). Values for these parameters are included in \cref{tab:estim_params}.

\subsubsection*{Switching rates} Recall from \cref{sec:meth_abm} that locusts in our class of ABMs transition between moving and stationary states according to a continuous-time Markov process, which is identical for each locust.  Given the instantaneous stationary-to-moving [moving-to-stationary] transition rate is $\ksm$ [$\kms$], we can derive the probability $\psm(\Deltat)$ [$\pms(\Deltat)$] of transitioning from an initial stationary [moving] state to a moving [stationary] state after a time interval $\Deltat$ as
    \begin{align*}
    \psm(\Deltat) & = \frac{\ksm}{\kms+\kms} \left (1- e^{-(\kms+\kms)\Deltat} \right )\\
    \pms(\Deltat) & = \frac{\kms}{\kms+\kms} \left (1- e^{-(\kms+\kms)\Deltat} \right ),
    \end{align*}
where it is possible that multiple state changes have occurred.
We estimate these probabilities for a particular choice of $\Deltat$ using the data from our previous study \cite{Weinburd2024}. In that work, we found that the smallest time lag for which the autocorrelation for trajectories is insignificant is $\tau = 0.36\sec$ (9 frames). We choose this for our time interval $\Deltat =\tau = 0.36 \sec$ and can then approximate $\ksm$ and $\ksm$ as
$$\ksm \approx - \frac{\psm\ln(1-\pms-\psm)}{\Deltat (\psm+\pms)} , \qquad   \kms \approx - \frac{\psm\ln(1-\pms-\psm)}{\Deltat (\psm+\pms)} .$$
These values are provided in \cref{tab:estim_params}.

%Note that the ratio $\ksm/\kms$, reflecting the proportion of stationary to moving locusts in a statistical equilibrium, can be computed as a function of $\Deltat$. We find that this ratio is insensitive to the length of the time interval $\Deltat$, varying by only $1 \%$ when $\Deltat$ is doubled. The individual transition rates, $\ksm$ and $\kms$, decrease by roughly $30\% $ when $\Deltat$ is doubled. These remarks serve to support our choice of a fixed $\Deltat$. 
%\textcolor{magenta}{MEH:  I feel like these last few sentences aren't connected to anything in particular.  I don't see the motivation to worry about a fixed vs not fixed $\Deltat$ so far. Maybe add some context on why we should care about a variable/fixed $\Deltat$?}
%\rev{JWB: Deleted the paragraph Maryann found out of place. I agree with her, it can be added back in if any reviewer cares to hear about other $\Deltat$. See comments in .tex for details.}

\subsubsection*{Speeds} When a locust transitions into the moving state, it moves with a speed taken from the distribution of theoretically possible locust speeds $\mathcal V$. To approximate this distribution $\mathcal V$, we simply collect a list $V$ of all speeds of moving locusts calculated from the empirical data. We approximate sampling from $\mathcal V$ by choosing a random value from $V$. We report average speeds in $V$ as a confidence interval (CI) for each clip of data in \cref{tab:estim_params}. For details on how the speeds in $V$ were calculated, see \cite{Weinburd2024}.

\subsubsection*{Amplitude of noise in orientation} As described above, we assume that the orientation noise is additive white noise with a variance $\cnoise$.
Estimating  $\cnoise$ from our experimental data is challenging because 
\begin{itemize}
    \item the orientation of moving locusts is inferred from their location over multiple frames (see \cite{Weinburd2024}), which smooths orientation variation between frames;
    \item the change in orientation has a deterministic component ($\omega$) and a stochastic component ($\wnoise$), and variation in $\omega$ can potentially mimic random variation and confound the deduction of the noise amplitude;
    \item our analysis of the empirical data suggests that orientation variations due to noise in this framework are normally distributed at small angles but exhibit fat tails as angular variation becomes large; and
    \item plausibly the noise amplitude varies from locust to locust and over time for an individual locust.
\end{itemize}
\cref{appendix:noise} contains an extensive discussion of how we derive an interval of possible noise amplitudes from our empirical data. We summarize that derivation here.  

First, the noise estimates we discuss should be interpreted as means ($\epsilon = \bar{\epsilon}$) over heterogeneity in the noise amplitudes ascribed to different locusts over different times. Next, we note that we, once again, use data separated by 9 frames ($\Deltat = \tau =0.36$) as discussed earlier in this subsection. 
%As mentioned above, our previous study \cite{Weinburd2024} found that this is the smallest time lag $\tau$ of insignificant autocorrelation {\color{red}{I don't think you need this explanation again}}. 
Now, our task is to fit a normal distribution with variance $2\bar{\epsilon} \Delta t$ to the data for changes in orientation $\theta(t)$.

For a given time $t$, we analyze the stochastic variation of a statistic $$S^* = \theta(t)-2\theta(t+\Deltat)+\theta(t+2\Deltat)$$
similar to a central difference for the second derivative of the orientation.  
\rev{The primary advantage of $S^*$ is that the change in orientation due to the deterministic part of the torque $\w$ will cancel (at leading order in $\Deltat$). This results in better noise estimates.}
%\textcolor{magenta}{MEH:  I don't understand this comment.  I thought that we've introduced $\omega$ as an orientation so far.  Can we explain about how the torque model comes into play here?}

To address the non-normality of this orientation change statistic, we introduce three noise estimates:
\begin{enumerate}
\item[(i)] The maximum-likelihood estimate, $\bar{\epsilon}_\text{MLE}$, which uses the variance of the statistic $S^*$.  This measure may be skewed by the heavy tails of the distribution. 
\item[(ii)] A quantile estimate, $\bar{\epsilon}_\text{Q}(p)$, which chooses a width based on the fraction $p$ of the data closest to the mean.  For this choice, the $[1/2-p/2,1/2+p/2]$ quantile range aligns exactly for the empirical data and the imputed normal distribution. This measure favors the normal central core of the distribution over the heavy tails.
\item[(iii)] The total variation estimate, $\bar{\epsilon}_\text{TV}$, which minimizes the $L^1$ error between the cumulative distribution functions of the empirical data and the imputed distribution.
\end{enumerate}
We chose the quantile estimate $\epsilon = \bar{\epsilon}_\text{Q}(0.84)$ for our simulations because it provided an intermediate value within the interval generated by these three estimates {(see \cref{appendix:noise}, \cref{fig:quant_noise})}. The values estimated from each clip of data are reported in \cref{tab:estim_params}. As is common in mathematical biology, while it is clear that this model of stochastic variation is simpler than that observed in nature, our hope is that it reflects the salient features of the dynamics while allowing efficient data analysis and simulation. 

\renewcommand{\arraystretch}{1.25}
\begin{table}[h!]
    \resizebox{\textwidth}{!}{
    \centering
    \rowcolors{2}{MidnightBlue!7}{darkgray!5}
    \begin{tabular}{|c|c|c|c|c|c|c|}
        \hline 
        & \begin{tabular}{@{}c@{}} average number \\ of locusts $n$\end{tabular}
        & \begin{tabular}{@{}c@{}} switching rate $S\to M$\\
        $ k_{sm}$ (sec\textsuperscript{-1})\end{tabular} & 
        \begin{tabular}{@{}c@{}} switching rate $M\to S$ \\   $k_{ms}$ (sec\textsuperscript{-1})\end{tabular}& 
        \begin{tabular}{@{}c@{}} moving speed CI \\ 
        from $V$ (m/sec)\end{tabular} & 
        \begin{tabular}{@{}c@{}} orientation noise amplitude \\
        $\epsilon$ (sec\textsuperscript{-1})\end{tabular} \\
        \hline
        clip 1 & 132 &  1.8454 & 0.3007 & $0.1017 \pm 0.000377$ & 0.2988 \\
        \hline
        clip 2 & 147 & 2.3289 & 0.3138 & $0.09171 \pm 0.000345$ & 0.3078  \\
        \hline
        clip 3 & 152 & 2.2694 & 0.2508 & $0.09537 \pm 0.000318$ & 0.3182 \\
        \hline
    \end{tabular}
 } %end resizebox
    \caption{Parameter estimates from our data, for use in the class of agent-based models. We report here estimates deduced directly from the data for three clips of video. These include the average number of locusts present in the field of view ($n$), 
    %{\color{red}{not sure if this is an issue, but I don't think we define n in the main text until later}}, 
    the stationary/moving switching rates ($\ksm$ and $\kms$), 95\%-confidence intervals for the average speeds of moving locusts (computed from $V$), and the magnitude of additive orientation noise ($\epsilon$). Note that the variation between clips is relatively modest. }
    \label{tab:estim_params}
\end{table}

\subsection{Parameters inferred by data assimilation}
\label{sec:meth_partFilt}
We now turn to the inference of the model parameters used within the torque models, these are the parameters directly impacting \emph{microscale} interactions. They are the length scale $\l$ and the strength $\c$ of neighbor influence, as described in \cref{sec:meth_torque}. Let $\varphi$ denote a vector of these parameters, which we wish to infer using the individual trajectories in the data described in \cref{sec:meth_noisyData}. Recall that these data include the \emph{orientation} $\theta_j$ for the $j$\textsuperscript{th} observed locust in each frame of video, which we index by time $t_i$. 
At each $t_i$, we can use the torque model to create a collection of predictions $\thPred_j(t_{i+1};\varphi)$ for the orientations of these observed locusts at the next timestep $t_{i+1}$.
%$n_i$ focal locusts that are present in the video frames at both time $t_i$ and $t_{i-1}.$ 
Our goal is to use the observed orientations $\theta_j(t_{i+1})$ to infer $\varphi$ to perform \emph{parameter inference}.
We perform this parameter inference in the framework of particle filters as described in \cite{rojahn_particle_2023}. For a detailed derivation, see \cref{app:PF}. Here, we provide some key definitions and a high-level summary. 

First, we define at each time $t_i$ a collection of $n_i$ \emph{focal locusts} suitable for our parameter inference. Each individual in this collection satisfies the following:
\begin{enumerate}
    \item The locust is present in both the current and the next frame of video, at times $t_i$ and $t_{i+1}$, so that a prediction can be made and compared to data.
    \item The locust is sufficiently far from the edge of the frame of video that we are confident it has no influential neighbors for whom we do not have data. We again use a cut-off of 0.14 meters, based on the observations of \cite{BuhSwoCli2011}.
    \item The locust is currently moving, which guarantees a better estimate of the insect's orientation since the orientation was calculated from changes in the position data \cite{Weinburd2024}.
\end{enumerate}

Given the data collection and processing described in \cite{Weinburd2024}, we establish our likelihood model for the observed orientation $\theta_o$ of $n$ locusts as 
\[ \theta \mid \theta_\textrm{o},\, n\; \sim \mathcal{N}( \theta_\textrm{o},\,\sigma_o^2 \mathbf{I}_n) \quad \text{with } \sigma_o = 0.12.\]

By the \emph{particles}, we refer to a collection of $P$ points 
\[ \{(\varphi_{i,p}, \thPred_{j}(t_i;\varphi_{i,p})) \}_{p=1}^P \]
that evolve in time. At a given time $t_i$, the $\varphi_{i,p}$ represent $P$ guesses for the unknown true parameters or a size-$P$ sample from the true parameter distribution. In our numerical implementation, we use $P=10^4.$
The predicted orientations $\thPred_j(t_i;\varphi_{i,p})$ are the center points for a Gaussian mixture model and have associated uncertainties and weights, which are described in \cref{app:PF}.

The Particle Filter (PF) iterates through collections of focal locusts from each timestep in the data. At a given $t_i$, we make predictions $\thPred_j(t_{i+1};\varphi_{i+1,p})$ for the orientation of focal locusts at the next timestep $t_{i+1}$
using 
\begin{itemize}
    \item the current data $\theta_k(t_{i})$ and $\mathbf{x}_k(t_i)$ where $k$ indexes all locusts present at time $t_i$,
    \item the current parameter guesses $\varphi_{i,p}$, and
    \item the ABM's torque model.
\end{itemize}
We associate a Gaussian envelope with each prediction that represents its uncertainty. In \cref{app:PF}, see  \cref{Sig.est} and the related discussion for details. Using the Optimal Proposal Particle Filter \cite[e.g.]{snyder_particle_2011,leeuwen_particle_2019,maclean_particle_2021}, we then calculate weights that allow inference of a new set of parameter guesses for the next time step $\varphi_{i+1,p}$.

Finally, we make use of the fact that each step of the PF relies only on two sequential times of data $t_{i}$ and $t_{i+1}$; so, as long as we keep these pairs together, we can randomly shuffle the order of observation times. In other words, the pairs $(t_i,\,t_{i+1})$ are included in the particle filter in a random order. This shuffling partially mitigates the effect of possible bias that might otherwise stem from the fact that the position data is autocorrelated in time. Thus, we avoid dropping time steps, a harsher solution to the autocorrelation and elect to use all available data.

\subsubsection{Metrics for success of the particle filter}

We identify three desirable properties for a series of parameter samples $\left\{ \varphi_{i,p}\right\}_{p=1}^P$ for $i = 1,2,\dots, 1500$ resulting from a single run of the particle filter. 

 Recall that $\varphi_{i,p}$ represents all parameters in the torque model. In this paper, we focus on two parameters: the alignment distance $\l$ and the coupling strength $\c$. Thus, $\varphi_{i,p} = \langle \l_{i,p}, \c_{i,p}\rangle$ is in fact a pair of time series of parameter samples. In describing the properties below, scalar conditions on $\varphi_{i,p}$ must hold for each entry in the vector. That is, conditions must hold individually for each parameter $\l_{i,p}$ and $\c_{i,p}$. 
 %To simplify notation further we now drop the index $p$ and leave $\varphi_i$ to refer to the parameter samples from a given run of the particle filter, indexed by time. 

First, we quantify the integrity of the series by the effective sample size 
\[
\ESS_i = 1/\sum_p w_{i,p}^2,
\]
approximated by the reciprocal of the sum of the square weights. The weights  $w_{i,p}$ are defined by \eqref{pf.w} in \cref{app:PF}. The ESS is between $1$ and $P$, the total sample size, and approximates how many independent samples would be equivalent to the particle ensemble. We call a particle filter run \emph{non-degenerate} if the effective sample size throughout the run is $\ESS_i > 0.1\,P$ for all $i$. If this condition does not hold, then the particle filter may not have properly explored the parameter space and conclusions about the parameters cannot be trusted.

Second, we say that the particle filter run has \emph{stabilized} if the median $\text{med}_p\{\varphi_{i,p}\}$ of the samples in each time step in the second half of the run ($i>750$) is bounded by the 5\textsuperscript{th} and 95\textsuperscript{th} percentiles of the final sample $\varphi_{1500,p}$. 

Finally, we say two particle filter runs on different data sets are \emph{consistent} if the weighted mean $\overline{\varphi_{1500}} = \tfrac{1}{P} \sum_p w_{1500,p} \varphi_{1500,p}$ of the last parameter sample in one series is between the 5\textsuperscript{th} and 95\textsuperscript{th} percentiles of the final sample from the second series and vice versa.

Stability and consistency, as just defined, do not only speak to performance of the particle filter but imply something about the underlying model. Consider that the particle filter can cover for a weak model by significantly altering the parameter estimates $\varphi_{i,p}$ over the times $t_i$ in order to artificially introduce a behavior that is not included in the model. In this case, the series of samples will not stablize or be consistent. In our view, a good model is one describing the behavior of locusts well and should be able to predict locust behavior at all times using only one parameter value. This is what we attempt to measure with stability and consistency.
    
\subsection{%{\color{red}{Macroscale comparison:}} 
Two polarization metrics for alignment}
\label{sec:meth_metrics}
We use two \emph{macroscale} metrics, mean pairwise polarization and global polarization, to assess the degree to which a group of $n$ agents is aligned \cite{BuhSwoCli2011,Weinburd2024}. We compare these metrics to a null model where the orientations are chosen randomly and uniformly from the unit circle. 

Define 
$$\unit(\theta) = \langle \cos\theta, \sin\theta \rangle$$
to be the unit vector for an agent oriented an angle $\theta$. We also define $\unit_j = \unit(\theta_j)$ where $j$ indexes a set of $n$ agents.
The \textit{pairwise polarization} is defined as
\[
P_2 =P_2 (\theta_1,\theta_2)=\frac{1}{2}\left|\unit_1+\unit_2\right|,
\]
and it varies between $0$ (for an anti-parallel pair of vectors) and $1$ (for a parallel pair of vectors). 
For $N$ pairs \rev{(indexed by $k$) of arbitrary} agents, define the \textit{mean pairwise polarization} as 
$$\mu_{2,N} = \frac{1}{N}  \sum_{k=1}^N (P_2)_k  \ ,$$
which again varies between $0$ and $1$. \rev{In practice, a pair may include the same agent twice and when we select $N$ pairs from our $n$ agents, they are chosen randomly with replacement.} 
In  \cref{Appendix:Polarization}, we compute the expected value and the variance of the mean pairwise polarization for our null model
$$\mathbb{E}\left[\mu_{2,N} \right ] =\frac{2}{\pi} \approx 0.6366 \ , \qquad \mathbf{Var}(\mu_{2,N}) = \frac{ \tfrac 1 2 -\tfrac 4 {\pi^2}}{N} \approx \frac{0.0947}{N}\ . $$
In the large limit $N$, the Central Limit Theorem applies and the distribution approaches normality, allowing us to approximate a 99\%-confidence interval as seen in \cref{fig:res_pairwise}.

Similarly, we define the \textit{global polarization} of $n$ agents (indexed by $j$) to be
\[
P_n=\frac{1}{n}\left|\sum_{j=1}^n \unit_j\right| ,
\]
which varies between $0$ (for a set of angles whose unit vectors sum to zero) and $1$ (for a completely aligned set of agents). 
% For our null model in the limit of large $n$, the global polarization $P_n$ asymptotically has a probability density,
% \begin{equation}
% \rho(z,n) \sim 
% 2 n z e^{-nz^2}\left [ 1+\mathcal{O}(nz^4) \right ]  
% \label{pdf:pairwise}
% \end{equation}
% which has a mean and standard deviation of 
% $$\mu_n \sim 
% \frac{\sqrt{\pi}}{2}  \frac  1 {\sqrt{n}}
% +\mathcal{O} \left (  \frac  1 {n^{3/2}} \right ) , \qquad 
% \sigma_n\sim \frac{\sqrt{4-\pi}}{2} \frac  1 {\sqrt{n}}
% +\mathcal{O} \left (  \frac  1 {n^{3/2}} \right ) .
% $$
In \cref{Appendix:Polarization}, we compute the probability $p$ that the global polarization is larger than some value $z_p$ for the null model, 
$$p \equiv \textrm{Prob}( P_n > z_p )= e^{-nz_p^2}. $$
This implies that for a given $p$ the threshold to reject the null hypothesis is 
$$z_p  = \sqrt{\frac{\ln (1/p)}{n} }$$
which is valid as long as $\ln(1/p) \ll \sqrt{n}$. This is used to compute a 99\%-confidence interval in \cref{fig:res_pol}.

%\subsubsection{Drift of the mean angle}

\section{Results}
\label{sec:results}

\rev{Recall that our goal is to compare macroscale measures of alignment between the empirical data and simulated data from candidate models with optimal parameters determined from microscale information. First, \cref{sec:res_partFilt} provides details from the particle filter tuning of parameters in our candidate torque models. 
Our data contains a low signal-to-noise ratio, which makes traditional methods of parameter fitting difficult.  In \cref{sec:res_signoise}, we analyze this signal-to-noise ratio, underscoring the utility of our methods for similar systems dominated by the randomness of individuals.
Using the tuned parameters, \cref{sec:res_acc} explores the accuracy of the torque models by comparing the predicted change of orientation to the observed change in orientation of each individual locust. Then, we simulate the candidate models and compare the macroscale polarization to that of the data in \cref{sec:res_metrics}. Finally, we evaluate a statistical hypothesis for each candidate model in \cref{sec:res_hyptesting}.}

\subsection{Particle filter infers parameters}
\label{sec:res_partFilt}
We infer parameters for the \sa{} and \nn{} for three clips of data and include the results in \cref{tab:consistency}. \rev{All simulations, e.g. in \cref{sec:res_metrics}, use parameter values given by the weighted mean of the final time step from a corresponding run of the particle filter (see the left-most column for each model).} Since the \nul{} has no parameters, there are no corresponding results from the particle filter.
The values are similar across different data clips (both for these inferred parameters and for the estimated parameters in \cref{tab:estim_params}), and so we include figures only for data clip 1 in the remainder of the paper.

\renewcommand{\arraystretch}{1.25}
\begin{table}[h!]
\resizebox{\textwidth}{!}{
    \centering
    %\rowcolors{2}{MidnightBlue!7}{darkgray!5}
    \begin{tabular}{|c|c|>{\bfseries}cccc|>{\bfseries}cccc|}
     \cline{3-10}
     \multicolumn{2}{c|}{} &  \multicolumn{4}{c|}{\textit{Simple averaging model}} & \multicolumn{4}{c|}{\textit{Nearest neighbor model}}  \\
     \cline{3-10}
     \multicolumn{2}{c|}{} & wtd mean & 5\% & 50\% & 95\% & wtd mean & 5\% & 50\% & 95\% \\
    \hline 
     \multirow{3}{5em}{\textit{Coupling strength} $\c$} &  \cellcolor{darkgray!5} clip 1 & \cellcolor{darkgray!5} 0.5625 & \cellcolor{darkgray!5} 0.4113 & \cellcolor{darkgray!5} 0.5611 & \cellcolor{darkgray!5}  0.7122 & \cellcolor{darkgray!5} 0.2578 & 
     \cellcolor{darkgray!5} 0.1556 & \cellcolor{darkgray!5} 0.2573 & \cellcolor{darkgray!5} 0.3618 \\
     & \cellcolor{MidnightBlue!7} clip 2 & \cellcolor{MidnightBlue!7} 0.5850 &  \cellcolor{MidnightBlue!7} 0.4435 & \cellcolor{MidnightBlue!7} 0.5874 & \cellcolor{MidnightBlue!7} 0.7209 & \cellcolor{MidnightBlue!7} 0.2367 & 
     \cellcolor{MidnightBlue!7} 0.1435 & \cellcolor{MidnightBlue!7} 0.2357 & \cellcolor{MidnightBlue!7} 0.3337 \\
     & \cellcolor{darkgray!5}  clip 3 & \cellcolor{darkgray!5} 0.4646 & \cellcolor{darkgray!5} 0.3120 &
     \cellcolor{darkgray!5} 0.4660 & 
     \cellcolor{darkgray!5} 0.6082 & 
     \cellcolor{darkgray!5} 0.1851 & 
     \cellcolor{darkgray!5} 0.0692 & 
     \cellcolor{darkgray!5} 0.1837 & 
     \cellcolor{darkgray!5} 0.3013 \\
        \hline
    \multirow{3}{5em}{\textit{Alignment distance} $\l$} &  \cellcolor{MidnightBlue!7} clip 1  & \cellcolor{MidnightBlue!7} 0.1314 & \cellcolor{MidnightBlue!7} 0.1195 & \cellcolor{MidnightBlue!7} 0.1327 & \cellcolor{MidnightBlue!7} 0.1393 & \cellcolor{MidnightBlue!7} 0.0958 & 
    \cellcolor{MidnightBlue!7} 0.0475 & \cellcolor{MidnightBlue!7} 0.0982 & \cellcolor{MidnightBlue!7} 0.1363 \\
     & \cellcolor{darkgray!5} clip 2 & \cellcolor{darkgray!5} 0.1313 & 
     \cellcolor{darkgray!5} 0.1179 & 
     \cellcolor{darkgray!5} 0.1328 & 
     \cellcolor{darkgray!5} 0.1393 & 
     \cellcolor{darkgray!5} 0.0876 &
     \cellcolor{darkgray!5} 0.0373 & 
     \cellcolor{darkgray!5} 0.0880 &
     \cellcolor{darkgray!5} 0.1355 \\
     & \cellcolor{MidnightBlue!7} clip 3  & \cellcolor{MidnightBlue!7}  0.1262  & \cellcolor{MidnightBlue!7} 0.1060 & \cellcolor{MidnightBlue!7} 0.1283 & \cellcolor{MidnightBlue!7} 0.1390 & \cellcolor{MidnightBlue!7} 0.0744 & 
     \cellcolor{MidnightBlue!7} 0.0175 & \cellcolor{MidnightBlue!7} 0.0735  &\cellcolor{MidnightBlue!7} 0.1302 \\
     \hline 
    \end{tabular}
    }
    \caption{Parameter values inferred by running the particle filter to three clips of data. We report statistics from the final parameter distributions of each run. These include the weighted mean (\textbf{wtd mean}) and percentiles (5\textsuperscript{th}, 50\textsuperscript{th}, 95\textsuperscript{th}) for both parameters (top/bottom three rows) and both models (left/right four columns).}
    \label{tab:consistency}
\end{table}

    \subsubsection{Non-degeneracy}
All six runs of the particle filter were non-degenerate, as the effective sample size in the second half of the run was always larger than $0.1\,P$.

    \subsubsection{Stability}
\begin{figure}[!ht]
\begin{center}
Stability of the Bayesian particle filter
\end{center}
\includegraphics[width = .49\textwidth]{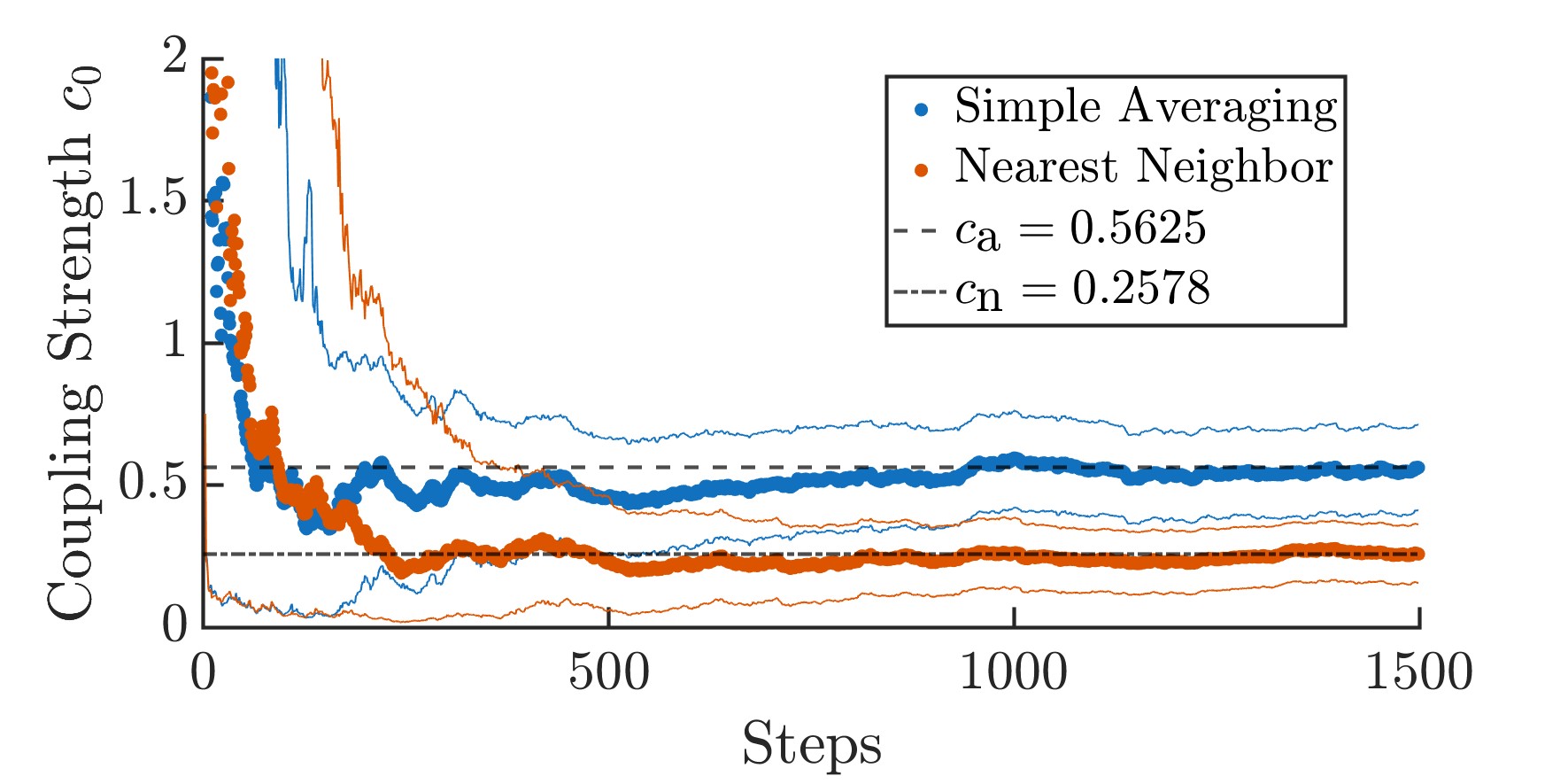}
\includegraphics[width = .49\textwidth]{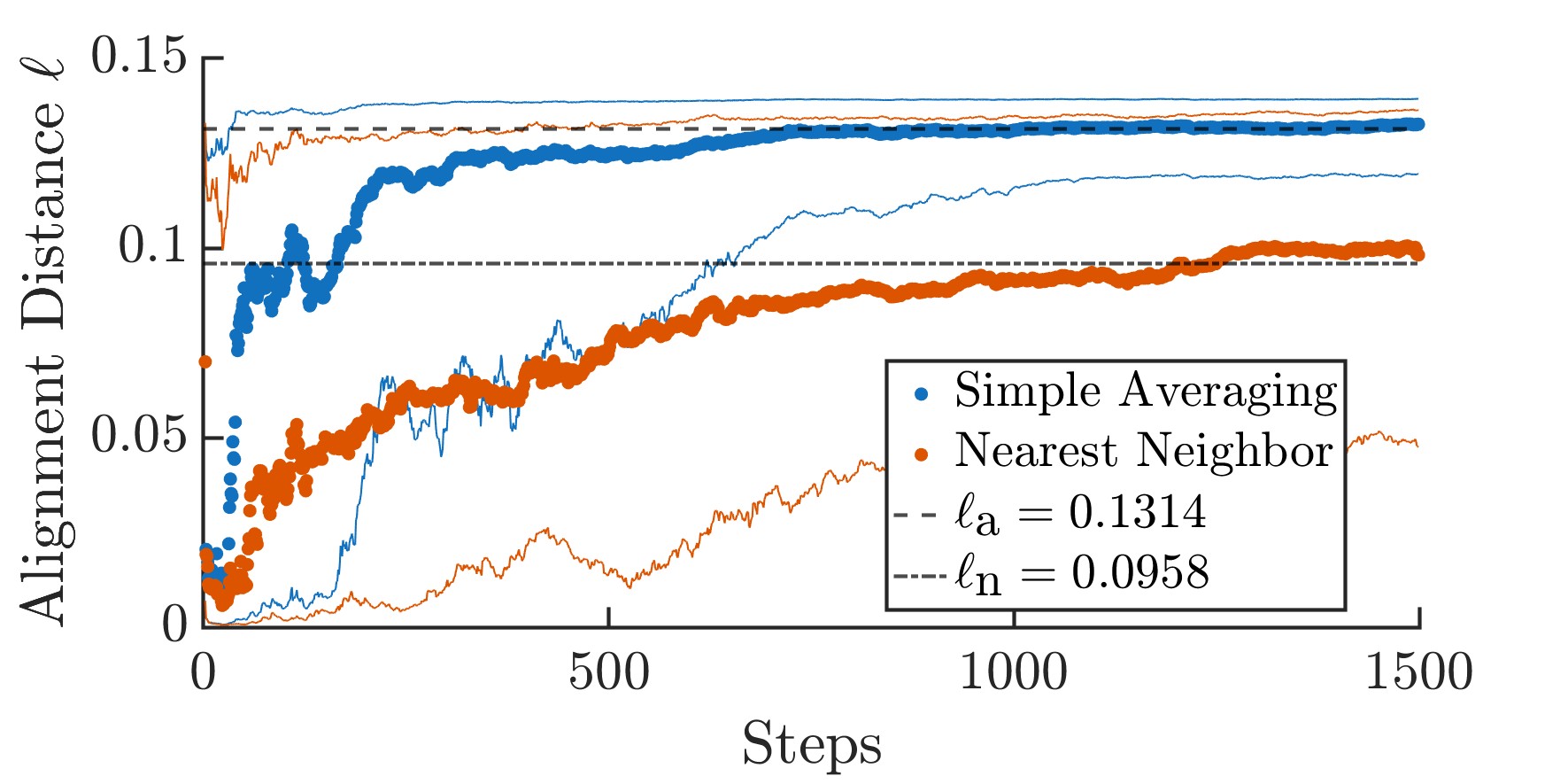}
\caption{ Stabilization of the median of the sample distributions of the coupling strength (left) and alignment distance (right) for both the \sa{} (blue) and the \nn{} (orange). The weighted mean of each parameter distribution at the final step is shown for both models (black dotted and dotted-dashed lines). The $5^\text{th}$ and $95^\text{th}$ percentiles (thin lines) demonstrate further that the sample distributions stabilize in the second half of each run of the particle filter. These results were produced from data clip 1.}
\label{fig:res_PFhist}
\end{figure}

\cref{fig:res_PFhist} summarizes the sample distributions for both parameters over a run of the particle filter on the first data set (clip 1) using each model. The results for clip 2 and clip 3 are similar, so corresponding figures are omitted. The figures clearly show that through the second half of each run the median parameter values (thick blue/orange dots) are bounded by the final 5\textsuperscript{th} and 95\textsuperscript{th} percentiles (thin blue/orange lines).

    \subsubsection{Consistency} 
    For each model, all three runs of the particle filter have the final weighted mean of each parameter being between the 5\textsuperscript{th} and 95\textsuperscript{th} percentiles of the other two runs. So, the three particle filter runs are consistent with each other for both models.

\subsection{Low signal-to-noise ratio in empirical data} 
\label{sec:res_signoise}
\rev{We previously estimated the size of the noise in our data (see the last portion of \cref{sec:meth_paramEst}, or \cref{appendix:noise} for details). We now compare that noise to the magnitude of the deterministic portion of the change in orientation, which is due to the torque model. We compute the fraction of variance unexplained (\FVU). We establish a very low signal-to-noise ratio, which calls for our data assimilation approach to parameter tuning.}

\begin{figure}[!ht]
\begin{center}
Low signal-to-noise ratio in orientation change
\end{center}
\includegraphics[width = .49\textwidth]{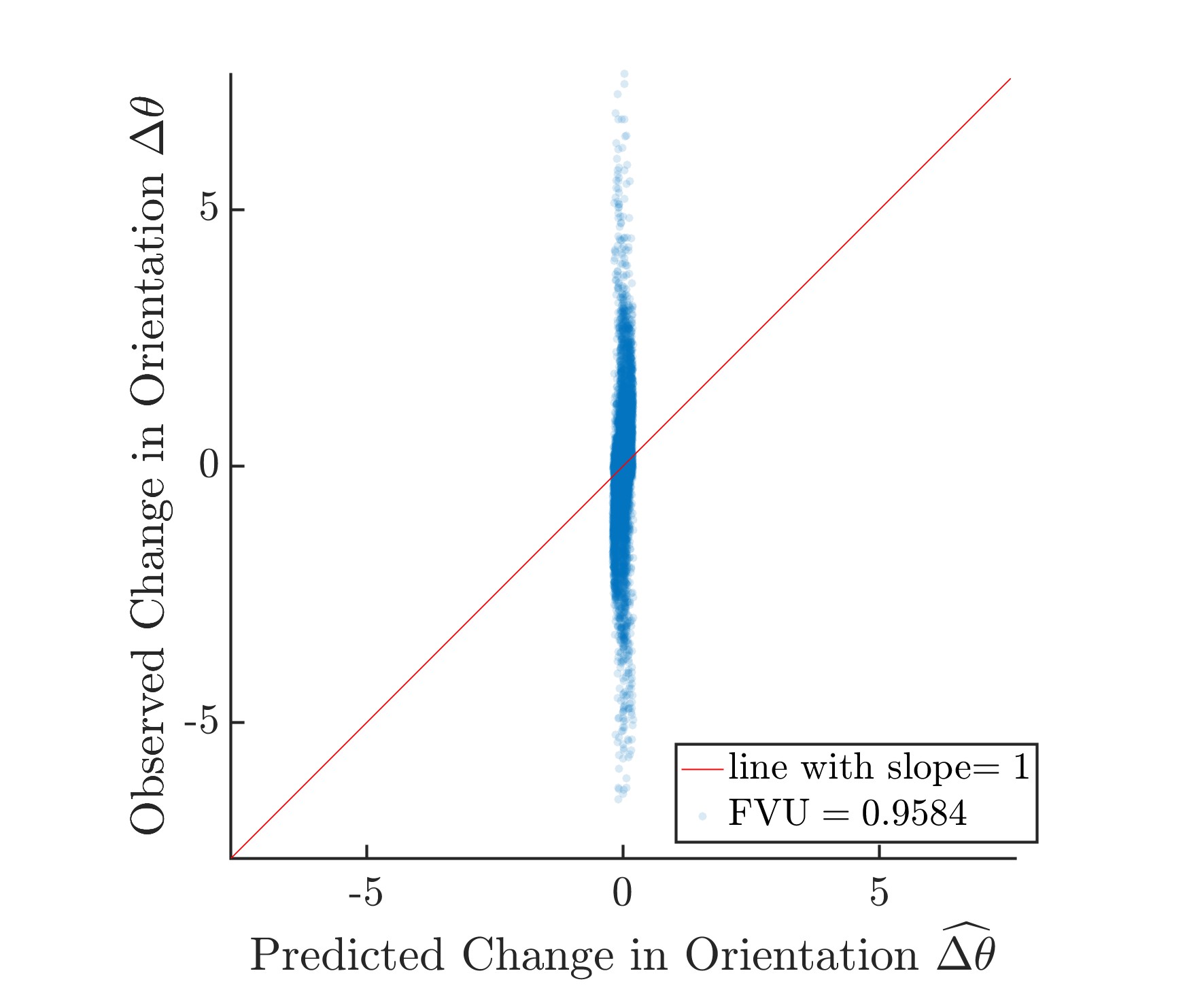}
\includegraphics[width = .49\textwidth]{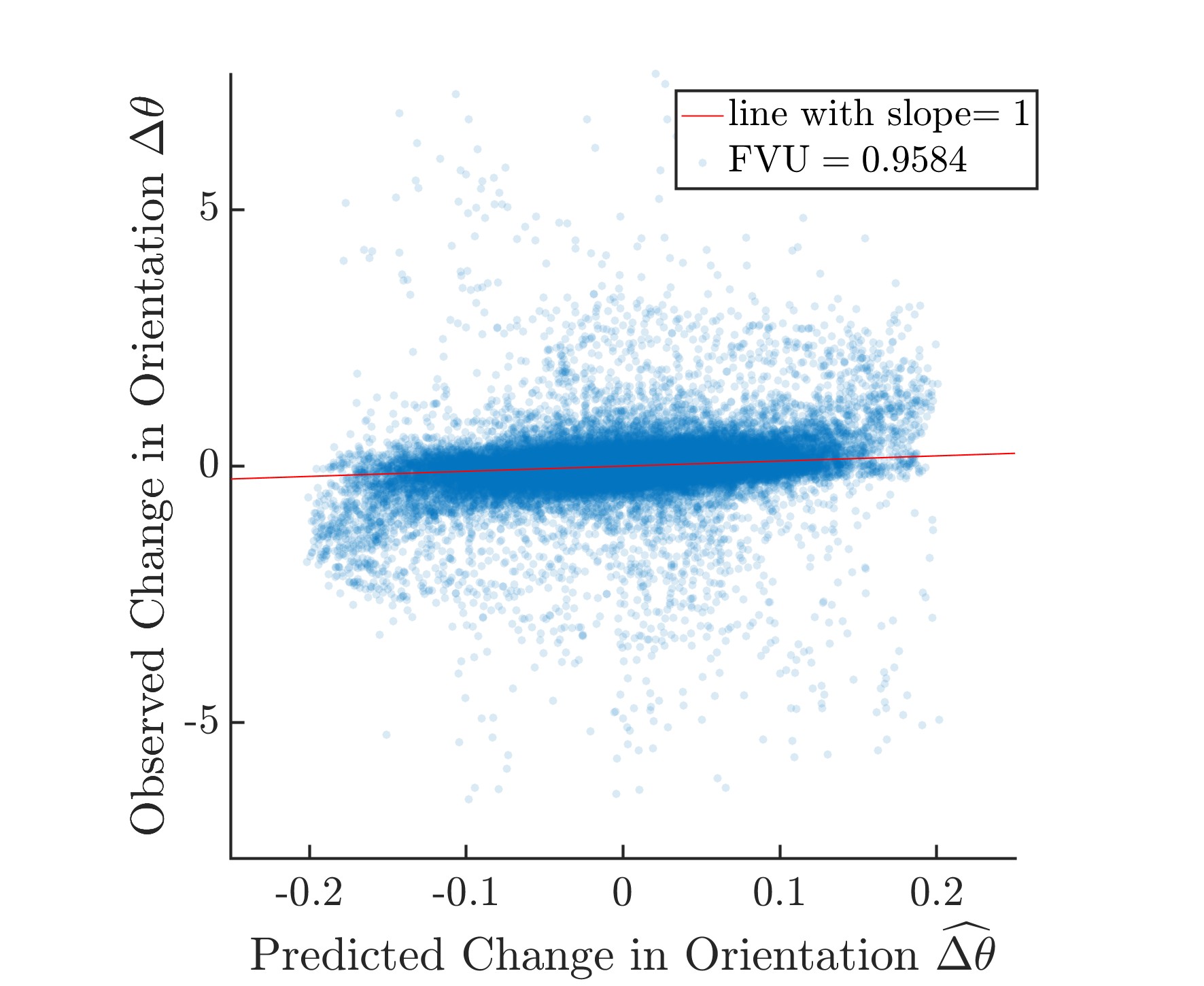}%\\
\caption{Predicted change in orientation $\DthPred$ compared to observed change in orientation $\Delta \theta$. A square aspect ratio (left) and rescaled horizontal axis (right) show different levels of detail, contrasting the appearance of fit to the line with slope 1 (red), which represents perfect model predictions. Predicted orientation changes are computed using the \sa{} based on true positions and orientations in the data.} 
\label{fig:res_scatter}
\end{figure}

\rev{Figure \ref{fig:res_scatter} visualizes the microscale fit of our \emph{simple averaging} torque model and illustrates an exceedingly low signal-to-noise ratio.} We estimate this ratio by comparing the actual change in orientation between frames observed in the data ($\Delta\theta$, vertical axis) to the orientation change predicted by our torque model ($\DthPred = \wav \Deltat$, horizontal axis). 
A line with slope 1 (red) represents perfect model predictions where $\DthPred = \Delta\theta$, with no error or noise present. 

\rev{The left figure panel demonstrates that the observed change in orientation varies over a much larger range than the predicted change in orientation. This panel, which has equal scales on the horizontal and vertical axis, appears to show a poor fit between the data and the line with slope 1. This visually suggests that the torque model does a poor job of predicting the change in orientation for individual locusts.} 
However, by adjusting the horizontal axis' scale, we create the figure panel on the right and reveal that the vast majority of the values of the actual change in orientation are concentrated closer to 0. Moreover, the right panel appears to show a trend consistent with the line of slope 1 after all. In other words, there is a discernible trend, but it is small relative to the size of the remaining variation in the data.

We quantify this signal-to-noise ratio using the fraction of variance unexplained 
$$ \FVU = \frac{\sigma_\text{res}^2}{\sigma_{(\Delta\theta)}^2} = \frac{\sum_{i,j} (\Delta\theta_{i,j} - \DthPred_{i,j})^2}{\sum_{i,j}(\Delta\theta_{i,j} - \overline{\Delta\theta})^2}, $$
where $\Delta\theta_{i,j}$ are the observed data indexed by time step $i$ and locust $j$, and with mean $\overline{\Delta\theta}$. The $\DthPred_{i,j} = \omega_{i,j} \Deltat$ are the values predicted by our torque model. Here, we use the \sa{} with parameters determined by the particle filter applied to data clip 1. We make predictions of the orientation change according to actual positions and orientations from the data, rather than simulating the full agent-based model. We compute $\FVU = 0.9584$. This suggests that our model predicts only about 4.16\% of the variation in the data. 

Such a low number has two possible interpretations, either (1) the magnitude of the unexplainable variation (noise) in the data is extremely large relative to the explainable variation (signal), or (2) the torque model is not capturing very much of the explainable variation and should be improved. Figure \ref{fig:res_scatter} highlights both the size of the noise (left panel) and the degree to which the model captures the signal of the data (right panel). Taken together, these support (1). That is, these data contain unexplainable noise much larger in magnitude than the explainable variation.

Further evidence that our \sa{} explains an appropriate proportion of the variation \rev{comes} from simulating the full agent-based model.  
%\textcolor{magenta}{MEH: This isn't a sentence that makes sense}. 
\rev{We use this model to simulate a group of marching locusts similar to that observed in the empirical data (see  \cref{sec:res_metrics} for procedural details of our simulations). We compute $\FVU = 0.9312$ while treating that simulated data as the observed ground truth $\Delta\theta_{i,j}$.} In other words, we know that the model is correct \rev{(because it was used to create the data)} and yet it still only predicts about $6.88 \%$ of the variation in the data. 
Meanwhile, we will also observe (in \cref{sec:res_metrics}) that this same \sa{} produces aligned collective motion similar to that observed in the empirical data. 
This suggests that the low signal-to-noise ratio is in fact a feature of the model's mechanism for generating collective alignment, rather than a bug. We conclude that we are observing an example in which our \sa{} creates an emergent consensus, a common phenomenon in many systems exhibiting collective behavior that also appears to occur in our empirical data's raw video footage.

%\td{add the \nn model to figure and write up.}

\subsection{Aggregate accuracy of torque models with inferred parameters}
\label{sec:res_acc}
\rev{Having established that a torque model explaining only about 5\% of the microscale variation in the data is sufficient for that model to reproduce macroscale behavior we are interested in, we assess the aggregate accuracy of each torque model. As in the last subsection, we compare the predicted change in orientation to the actual change in orientation. However, we now aggregate the data to examine the correlation of its central tendencies instead of viewing the large-scale noise.}

Recall that we predict the torque $\omega$ for each focal locust (with neighbor locations and orientations from the empirical data) to compute the predicted change in orientation $\DthPred = \omega\Delta t$. Figure \ref{fig:res_scatter} shows these predictions plotted against the actual observed change in orientation $\Delta\theta$ for the \sa{} with data clip 1. As discussed above, these scatter plots obfuscate the true trend in the data, and so, we now generate a binned version for illustrative purposes.

\begin{figure}[!ht]
\begin{center}
Model predictions compared to actual orientation change
\end{center}
\includegraphics[width = .49\textwidth]{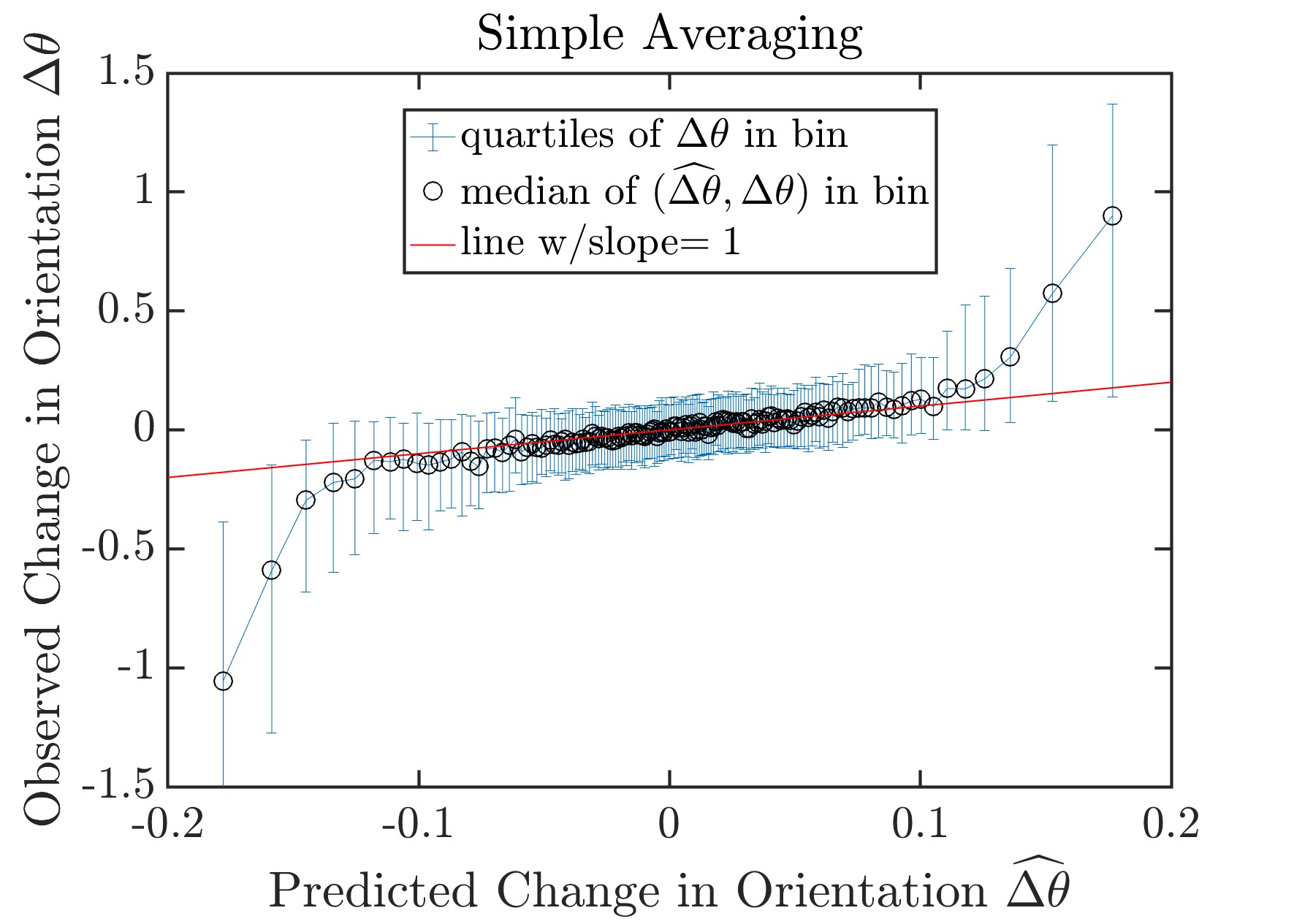}
\includegraphics[width = .49\textwidth]{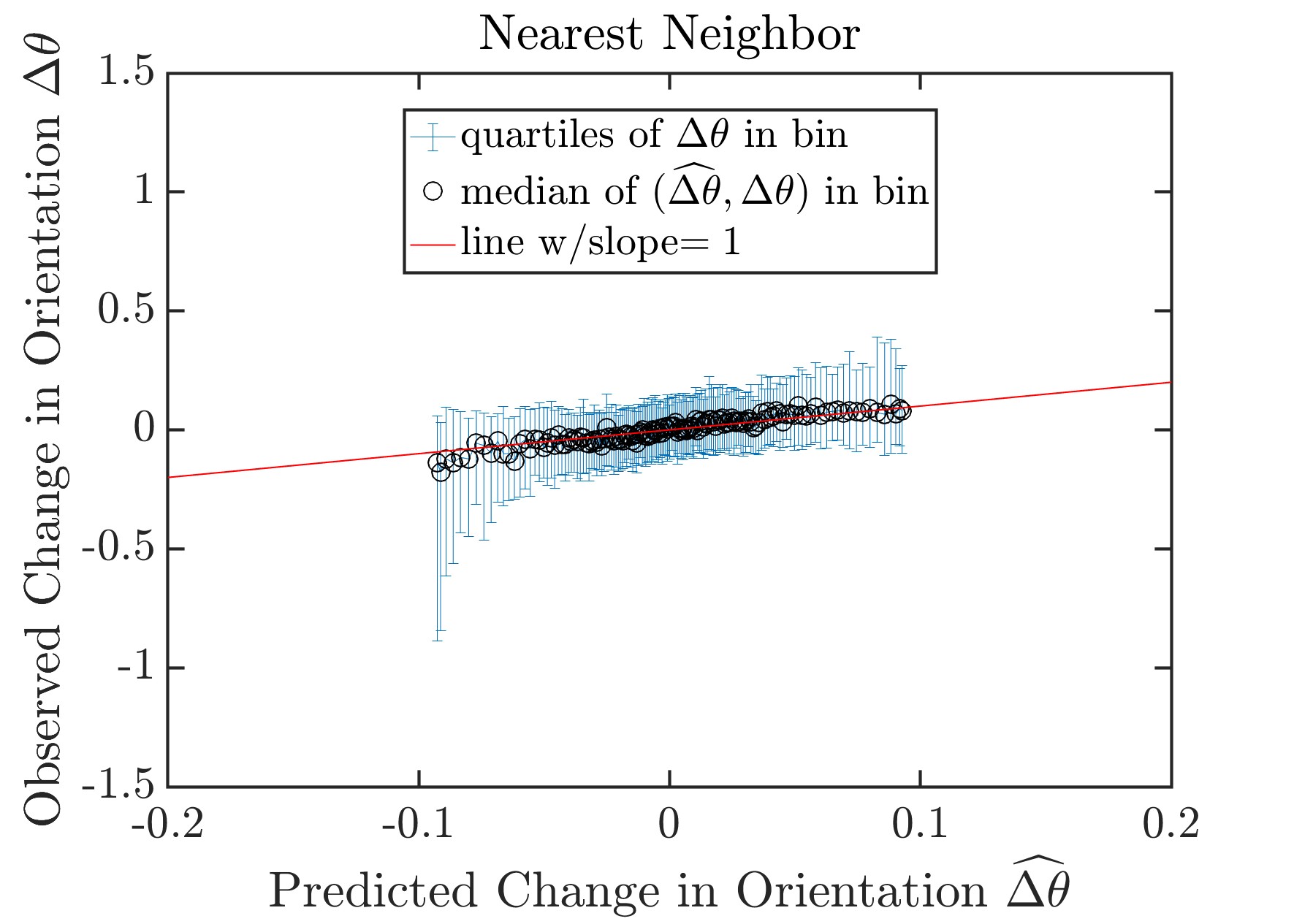}
\caption{ 
Binned predicted change in orientation of focal individuals $\DthPred$ compared to actual change $\Delta \theta$, for the \sa{} (left) and \nn{} (right). We plot medians (black circles) and quartiles (blue whiskers) from equally-sized bins. For reference, perfect predictions lie on a line with a slope of 1 (red line).
}
\label{fig:res_correlation}
\end{figure}

\cref{fig:res_correlation} reveals that the large magnitude of noise is nearly symmetric around a trend that closely matches the predictions of both models.
To generate the figure, we create bins of equal numbers of data points in increasing order of predicted orientation change $\DthPred$ and compute the median of each bin. Similarly, we compute the median of the corresponding actual orientation changes $\Delta \theta$ in each bin. Together, each bin now has a data point $\left(\text{med}_\text{bin}\{\DthPred\}, \text{med}_\text{bin}\{\Delta \theta\}\right).$ 

\cref{fig:res_correlation} shows the bin medians and quartiles, along with a line with a slope of 1 for the \sa{} on the left and the \nn{} on the right, both using clip 1 data. \rev{Focusing on small changes in orientation, which constitute the majority of data,} both panels show a clear alignment of bin and data medians (black circles) along the line (red). We conclude that, given a fixed arrangement of neighbors, both models have median predictions close to the actual torque applied to each individual focal locust, \rev{though---as we shortly discuss---neither model predicts large changes in orientation well}. Plots of the mean, rather than the median, of each bin are similar.

The primary difference between the two models appears to be the range of the predicted changes in orientation -- with the \sa{} having median predictions between $-0.2$ and $0.2$ radians and the \nn{} having predictions only in the middle half of that range. Note that for the \sa{} (left), the median data points (black circles) pull away from the line with slope 1 when median predictions are larger in absolute value than $0.1$. This suggests that the \sa{} appears to have under-estimated the magnitude of larger orientation changes. In comparison, the \nn{} simply has no large-magnitude predictions whatsoever. 

\rev{Both torque models make microscale predictions that are accurate when considered in the aggregate.} Now we turn to macroscale predictions via simulations of our full agent-based models. 

\subsection{Macroscale Comparison: Collective metrics from empirical and simulated data}
\label{sec:res_metrics}

Our goal is to assess whether a model is appropriate for modeling macroscale collective motion, so we will quantify the collective alignment of each model and compare it to the alignment observed in the empirical data. A more usual approach to compare competing models would be to compute, for example, the ratio of their likelihoods of individual predictions under the observed data (the so-called Bayes factor). However, such comparative measures hide whether both, either, or neither model reproduces the correct macroscale behavior. Furthermore, since our parameters are tuned using only microscale data, we are truly considering new information by examining the macroscale alignment.

We conduct three simulations according to the methods described in \cref{appendix:ABM}. Each simulation uses one of the three torque models described in \cref{sec:meth_abm} with the estimated parameters from \cref{tab:estim_params} and the particle filter inferred parameters from \cref{tab:consistency} (weighted means in left column of each subtable). As previously noted, parameters vary only modestly from clip to clip, so we relegate results from simulations with parameters from clips 2 and 3 to \cref{app:more_clips}. Videos of simulations of both torque models with parameters inferred from clip 1 are available in \cref{app:vids}.

The measures of polarization reported here for the empirical data are computed using only the focal locusts (see \cref{sec:meth_partFilt} for inclusion criteria). The measures of polarization for the simulated data are computed from individuals using similar inclusion criteria, although we relax the far-from-edge constraint since the simulation is conducted on a periodic domain. Calculations of both measures are described in \cref{sec:meth_metrics}.
%measured in a fashion similar to \cite{BuhSwoCli2011, Weinburd2024} 

\begin{figure}[!ht]
\begin{center}
Global polarization
\end{center}
\includegraphics[width = .49\textwidth]{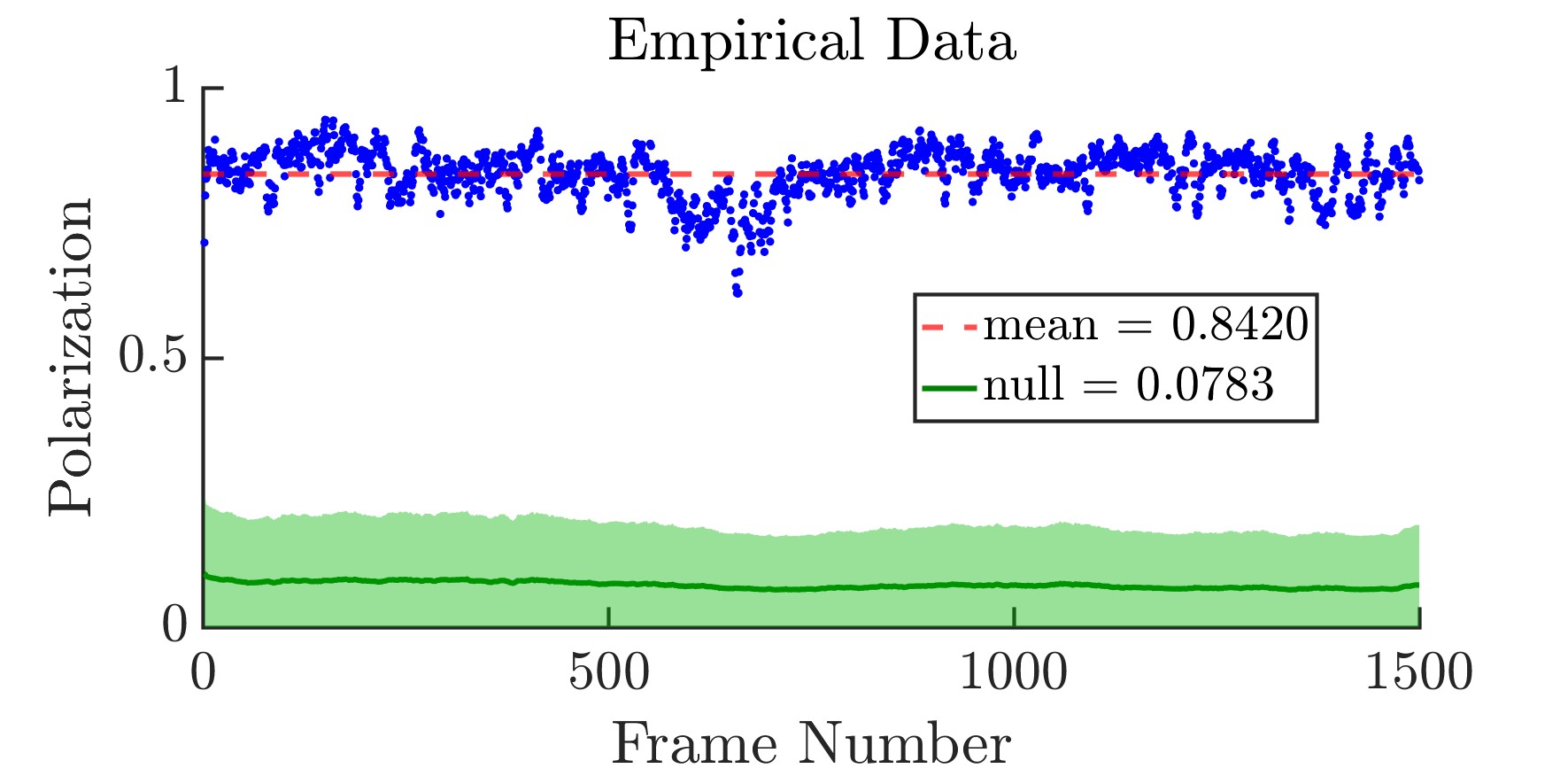}\
\includegraphics[width = .49\textwidth]{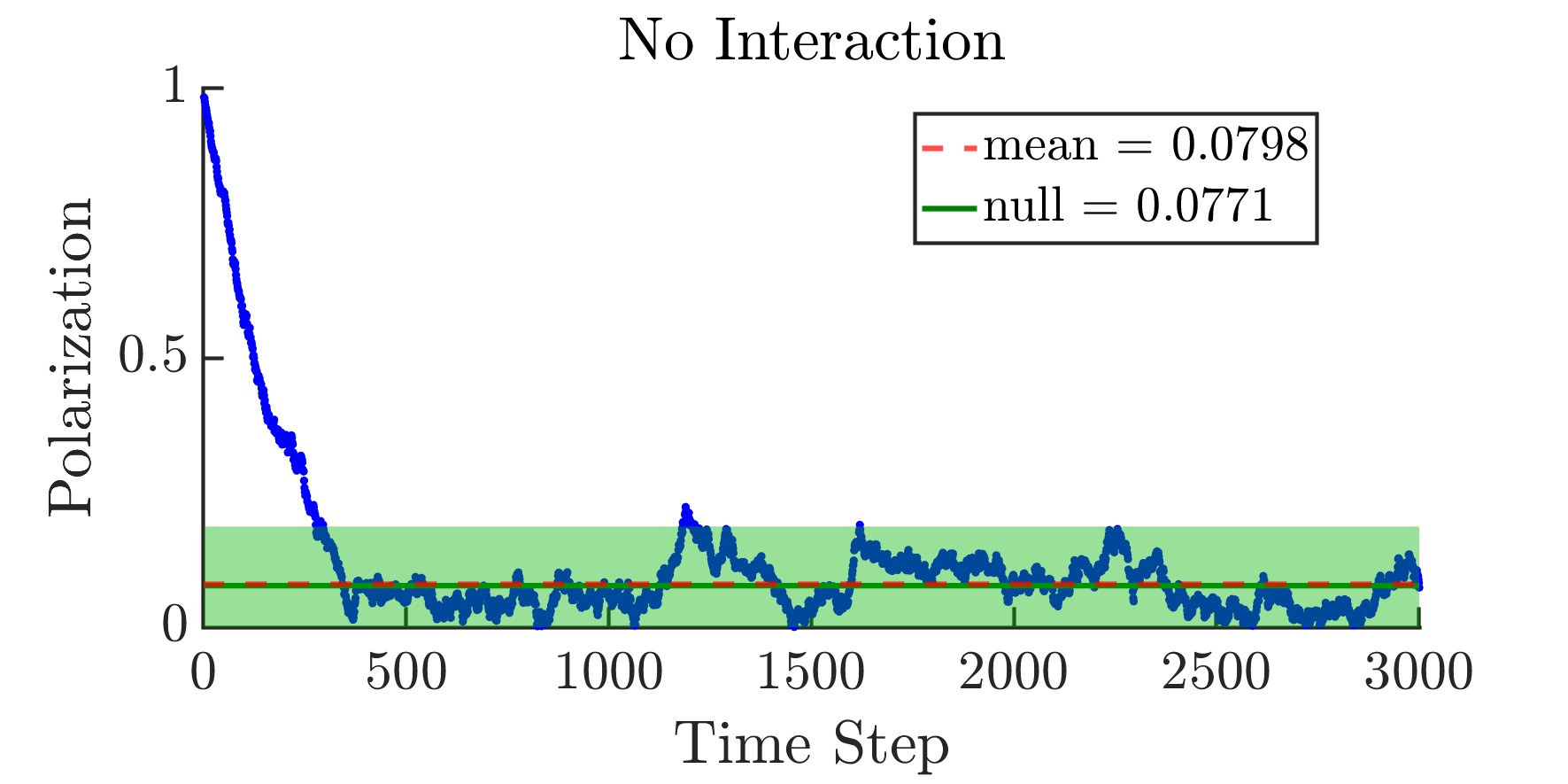}\\ 
\includegraphics[width = .49\textwidth]{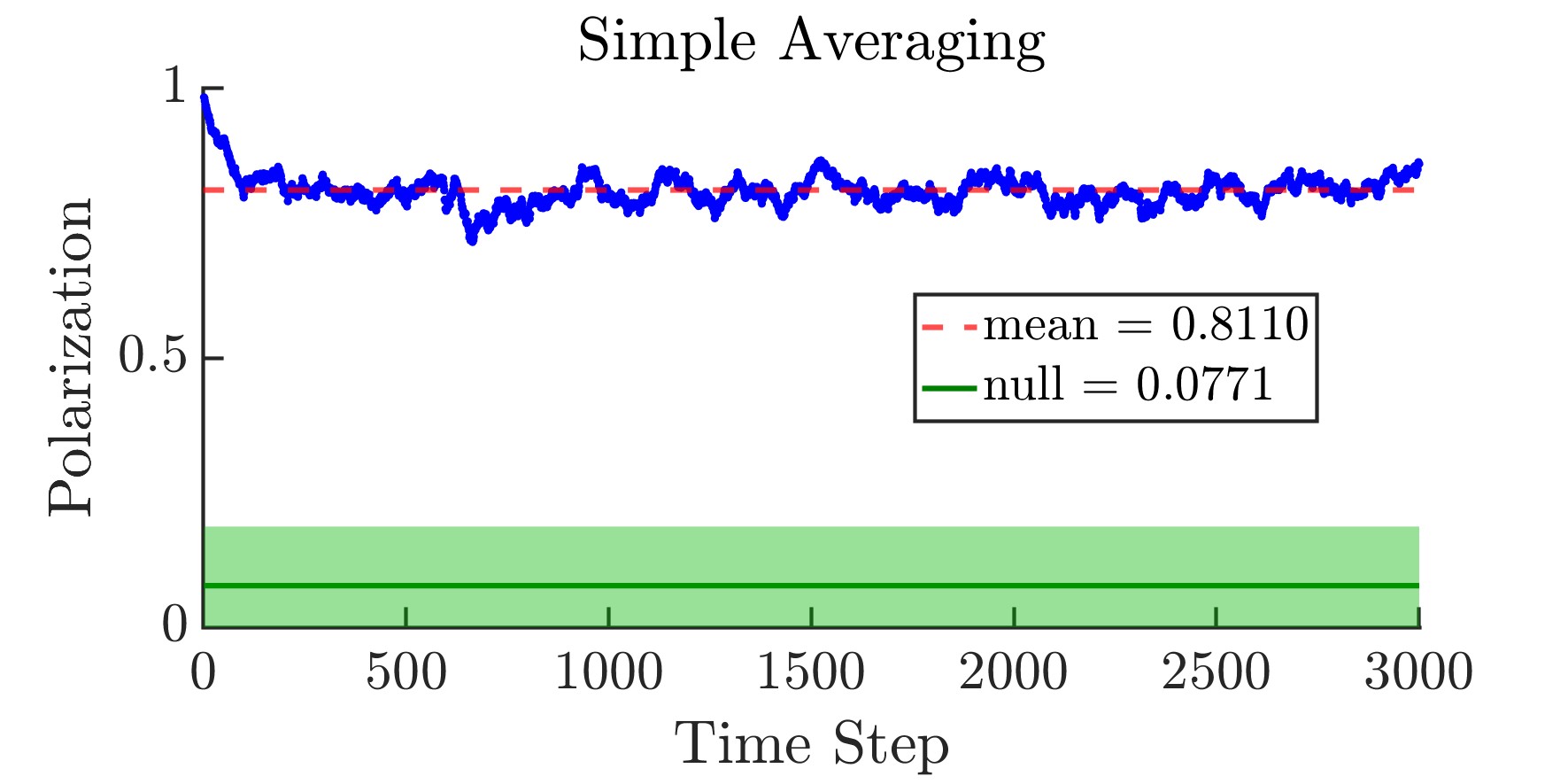}\ 
\includegraphics[width = .49\textwidth]{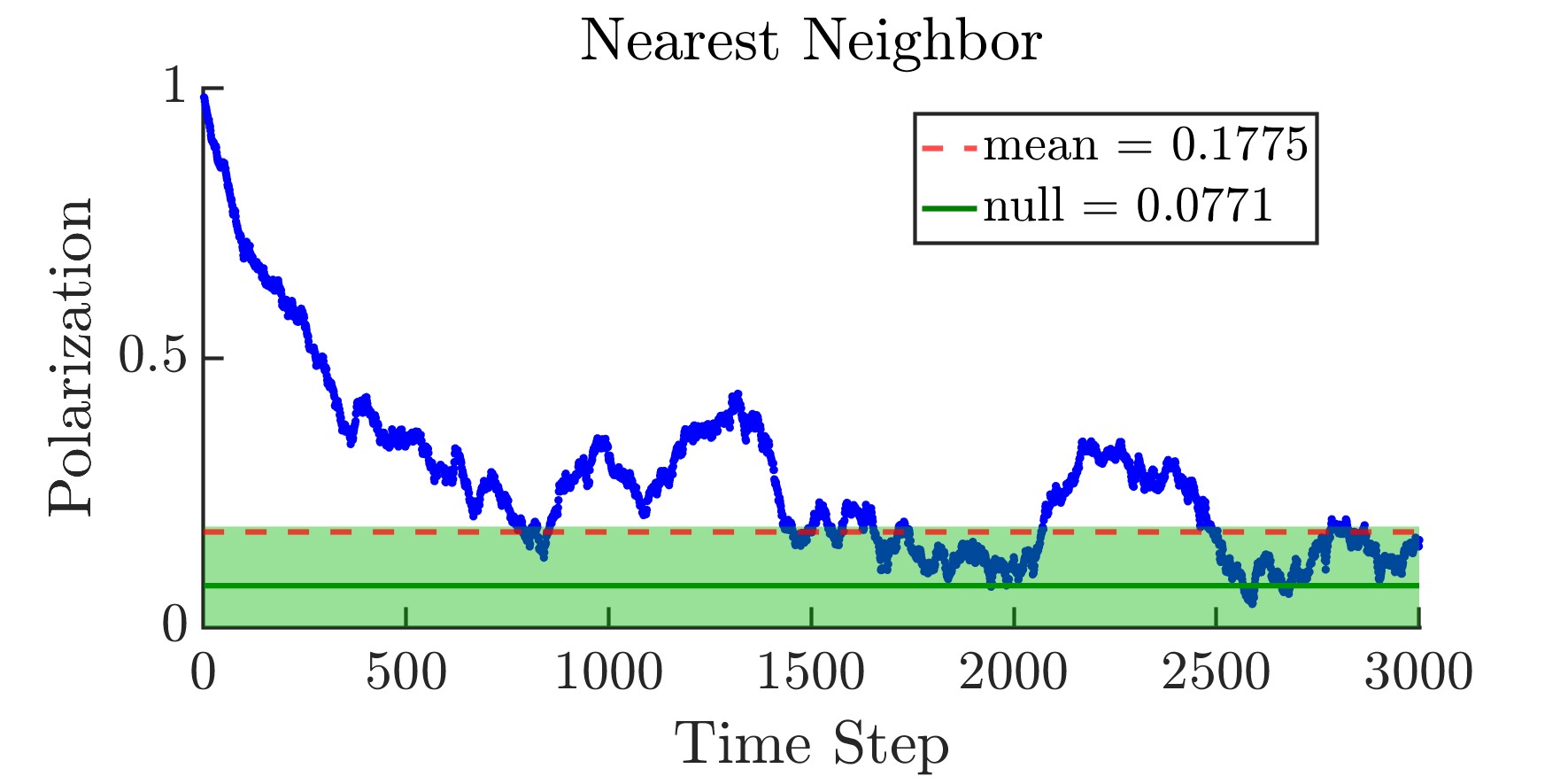}\
\caption{Global polarization (blue dot) and 99\%-confidence interval for the null hypothesis (green shading). Time series plots show the empirical data (top left) and simulated data; generated by the \nul{} (top right), the \sa{} (bottom left), and the \nn{} (bottom right). The temporal average of the global polarization over the second half of frames/steps is calculated from data (red dashed line) and computed analytically for the null hypothesis (solid green line).}
\label{fig:res_pol}
\end{figure}

\cref{fig:res_pol} shows global polarizations (blue dots) for the empirical data and all three torque models.
\rev{Mean polarizations (red dashed lines) are computed from the second half of each simulation in order to avoid transient effects stemming from the initial conditions. These can be compared to the expected values (green lines) and confidence intervals (green shading) derived from the null hypothesis that orientations are distributed uniformly at random around the circle.} 
We discuss this null model in further detail in the next subsection (\ref{sec:res_hyptesting}).

Note that the polarization of the empirical data (\cref{fig:res_pol}, top left) remains consistently high, with an average of 0.8420. Similarly, the polarization from the simulated data using the \sa{} (bottom left) has an average of about 0.81 over the second half of the simulation. By contrast, the polarization in the simulation data using the \nul{} (top right) decreases steeply at first until hovering just above zero after 400 time steps and having an average just below 0.08 in the second half. The polarization for the \nn{} (bottom right) also decreases, though more slowly, eventually hovering around an average of 0.1775 in the second half of the simulation. There is a clear match between the empirical data and the simulated data using the \sa, while the \nn{} more closely matches the \nul.

\begin{figure}[!ht]
\begin{center}
Mean Pairwise Polarization
\end{center}
\includegraphics[width = .49\textwidth]{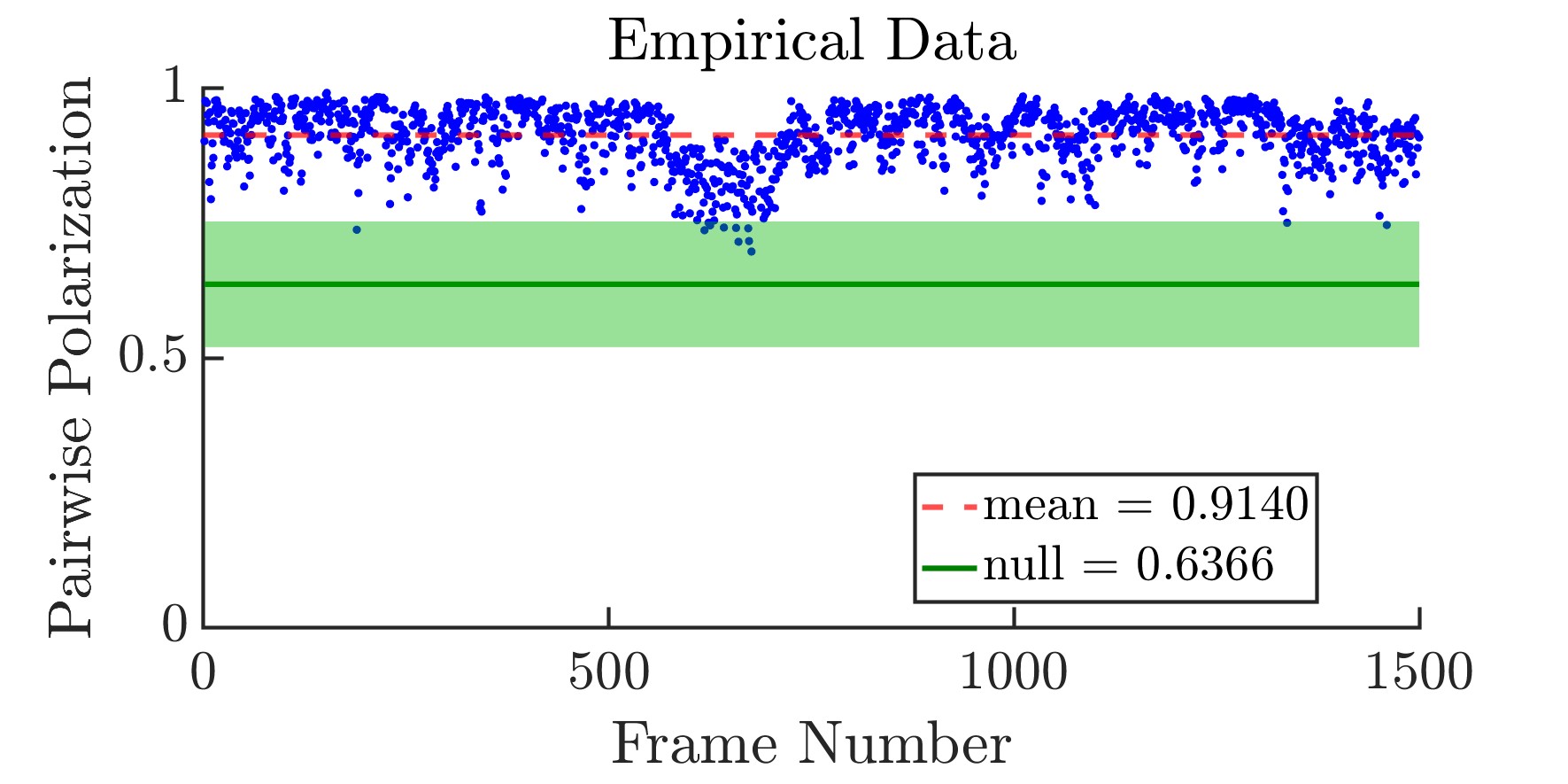}\ 
\includegraphics[width = .49\textwidth]{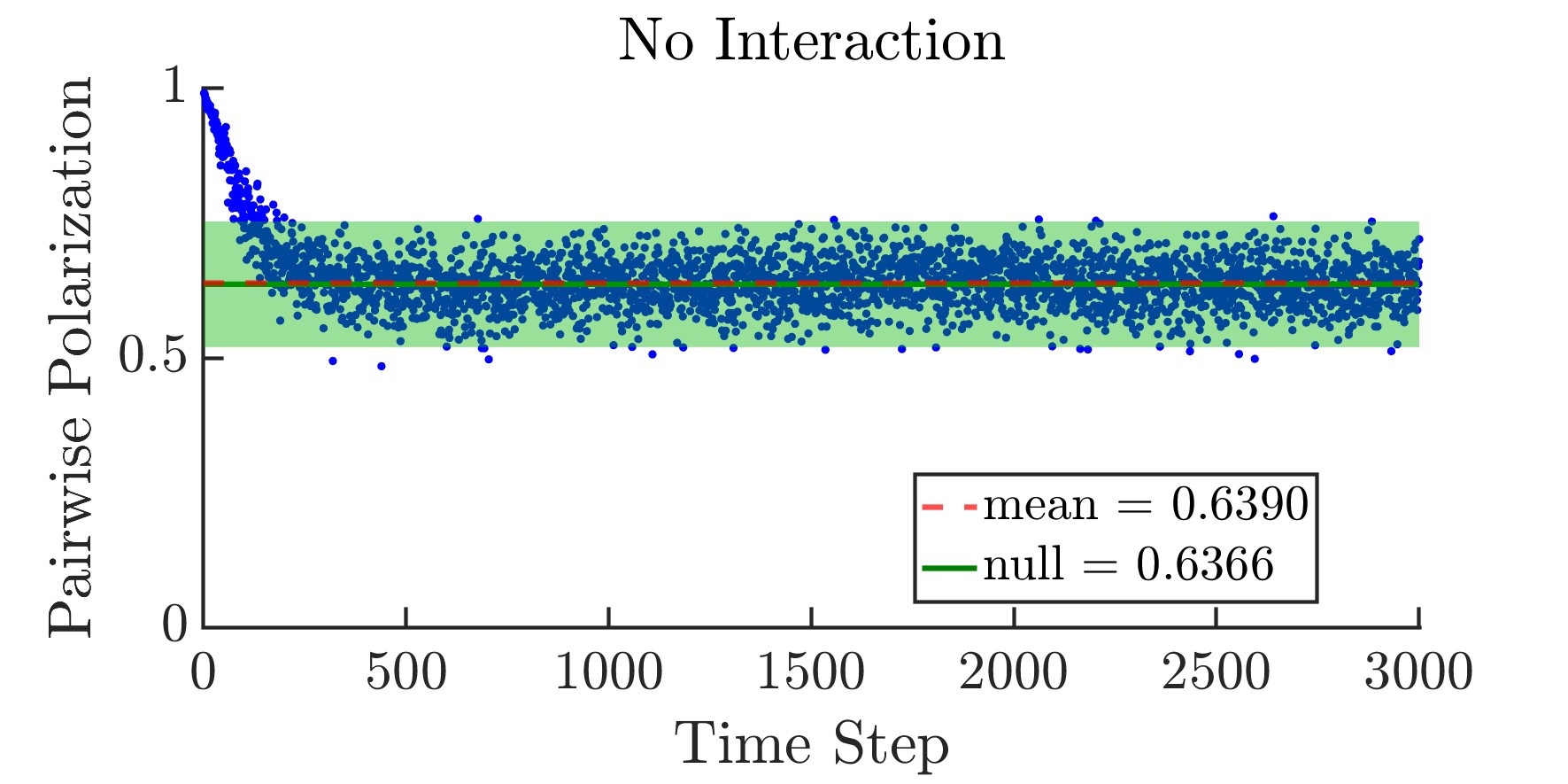}\\
\includegraphics[width = .49\textwidth]{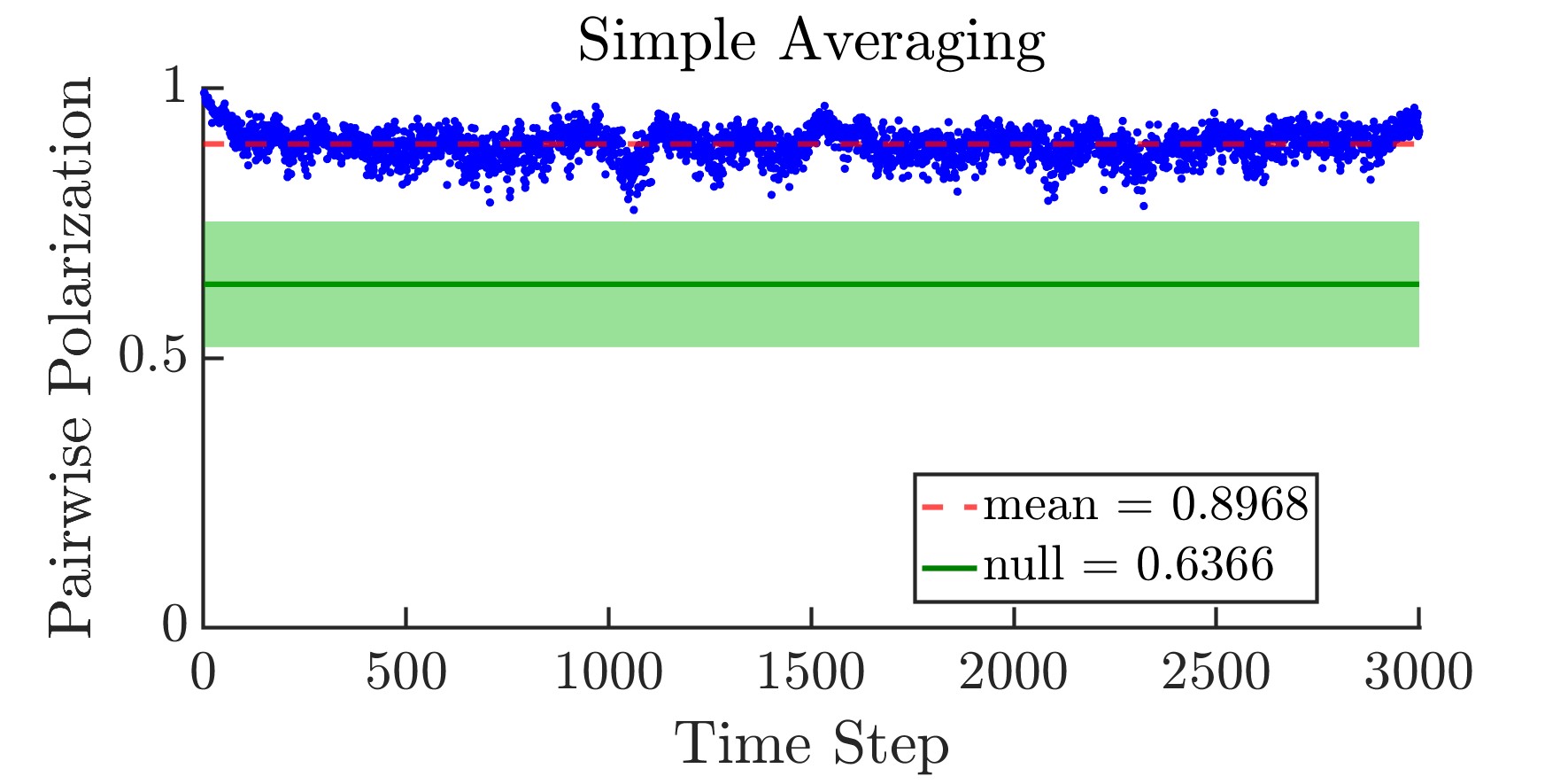}\ 
\includegraphics[width = .49\textwidth]{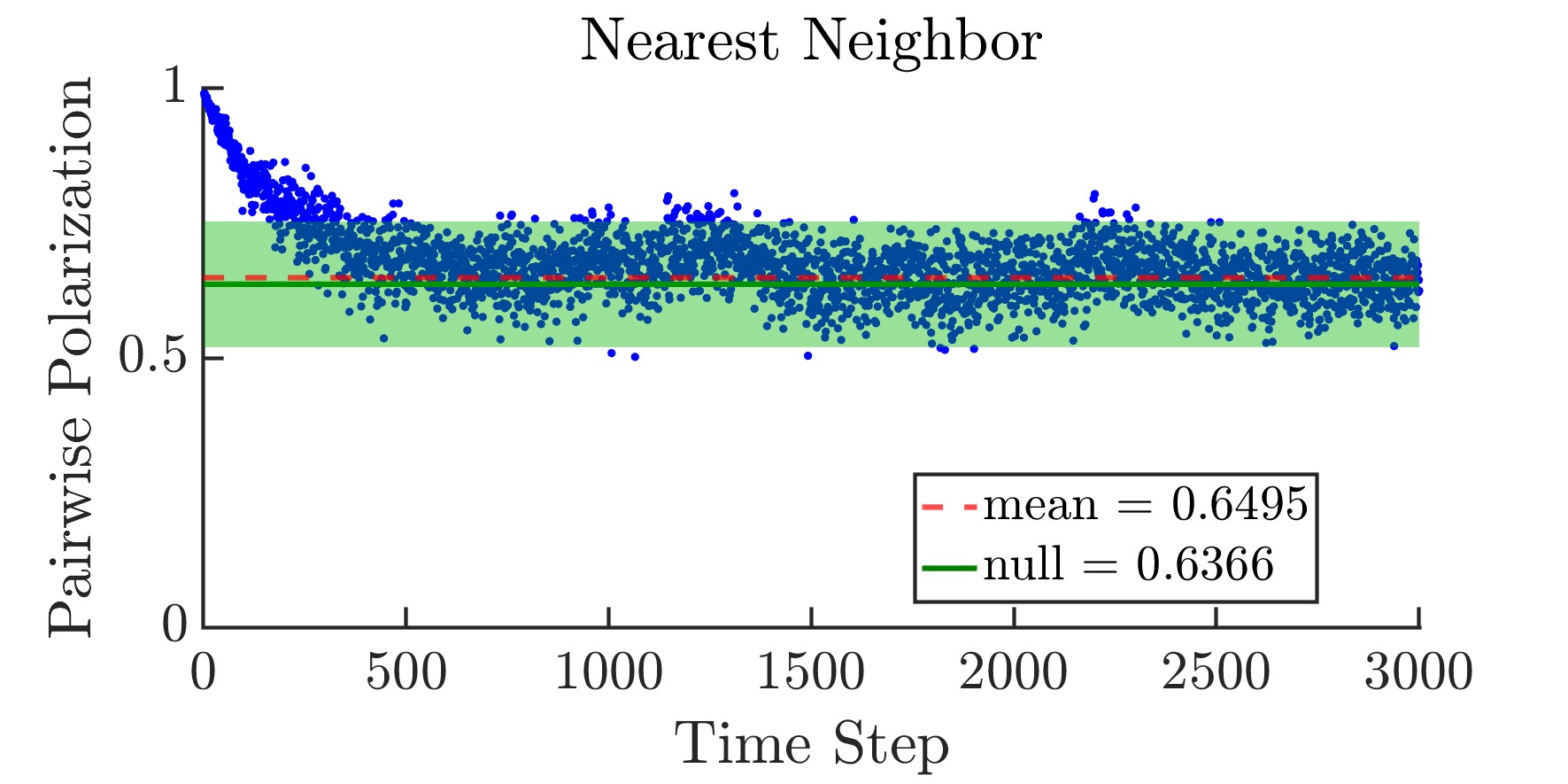}\\
\caption{ Mean pairwise polarization (blue dot) and 99\%-confidence interval for the null hypothesis (green shading). Time series plots show the empirical data (top left) and simulated data generated by the \nul{} (top right), the \sa{} (bottom left), and the \nn{} (bottom right). The temporal average of the mean pairwise polarization over the second half of frames/steps is calculated from the data (red dashed line) and computed analytically for the null hypothesis (solid green line). }
\label{fig:res_pairwise}
\end{figure}

We supplement the global polarization\footnote{Global polarization can be an ambiguous measure of ordered alignment (for instance, completely disordered angles and two aligned groups with opposite mean angles both have polarization near zero).} with a second measure of collective alignment. \rev{At each timestep we select 50 pairs of locusts (randomly, with replacement) and calculate the mean pairwise polarization} 
%\textcolor{magenta}{MEH: average of the pairwise polarizations at each time step?} 
(details in \cref{sec:meth_metrics}). We plot the results in \cref{fig:res_pairwise} and they reinforce the conclusions made above with an even starker contrast between the plots on the left (empirical data and \sa) and on the right (\nul{} and \nn).

\subsection{Hypothesis testing}
\label{sec:res_hyptesting}
\cref{fig:res_pol,fig:res_pairwise} include the expected value of the polarization in the case of the statistical null model according to the following hypotheses:
\begin{nullhyp}
    The orientations of marching locusts are typically distributed uniformly at random on the circle.
\end{nullhyp}
\begin{althyp}
    There is a bias or correlation in the typical orientations of marching locusts.
\end{althyp}
That is, given an assumption that $n$ angles are distributed uniformly at random around the circle, we calculate the expected value for the polarization and also a 99\%-confidence interval (details in \cref{sec:meth_metrics}). For each frame of video or time step in a simulation, we set $n$ to be the number of locusts at that time and we plot the expected polarization (green line) and 99\%-confidence interval (green shading). We then evaluate the null hypothesis according to whether or not the mean polarization in the second half (dashed red line) of the simulation is within this confidence interval.

The empirical data has a mean global polarization of $0.8420$, which is well outside the confidence interval, so we \textbf{reject} the null hypothesis. Adopting the alternative, we further note that the polarization is bounded far away from the 99\%-confidence interval, implying sustained aligned motion of the collective.

By contrast, the data simulated using the \nul{} has a second-half mean global polarization of $0.0798$, which is inside the confidence interval. We \textbf{fail to reject} the null hypothesis and conclude that the orientations are statistically indistinguishable from random, as we would expect in this case.

For the \nn, the global polarization in the second half of the simulation is $0.1775$. This value lies just inside the confidence interval, so we \textbf{fail to reject} the null hypothesis. Despite the larger variation of values in the polarization here, we cannot conclude with 99\% confidence that the orientations are not statistically random. 

Finally, the \sa{} has a second-half mean global polarization of $0.8110$ (far from the confidence interval), so we \textbf{reject} the null hypothesis in favor of the alternative. Similar to the empirical data, we note that the polarizations are bounded far away from the confidence interval suggesting that the locusts are consistently aligned.

The hypotheses can also be evaluated with the pairwise polarization as shown in \cref{fig:res_pairwise}, yielding similar results. 
The only new conclusion is for the \nn{} (bottom right). Here, the pairwise polarization appears to show nearly complete disorder because the mean pairwise polarization (blue dot) is almost always within the 99\%-confidence interval of the null hypothesis (green shading), whereas the global polarization (blue dot, \cref{fig:res_pol}) appeared to indicate traces of partial order because the mean global polarization is sometimes outside the 99\%-confidence interval of the null hypothesis (green shading). We guess that the simulations of the \nn{} may have some small groups of agents moving in the same direction, the effect of which is not observable when pairs are chosen at random from the whole group. We leave it to the eye of the reader to pick out such a subtle distinction in the videos of our simulations in \cref{app:vids}.

\section{Discussion}
\label{sec:discussion}

The major contribution of this work is to provide a blueprint for evaluating interaction mechanisms that may drive collective behavior. Our framework includes strategies for overcoming major obstacles common in similar inverse problems for collective behavior: 
(1) it is generally difficult to isolate individual interactions with a swarm, flock, or school of animals; %When trajectory data for individuals are available, our data assimilation approach builds a distribution of possible parameter values with contributions from each individual interaction.
(2) tuning parameters in biological models is challenging due to the large proportions of noise that are common in available data; and %We quantify this noise through careful approximation and comparison to simulations, lending increased confidence to the parameters established by our adapted Bayesian particle filter.
(3) reproducible validation and comparison of models across data sets or species is absent from the literature due to the case-specific nature of each study. %Because our parameter inference relies only on the microscale information, it generalizes across systems...
The specific implementation of our framework presented here provides both proof of concept and its own important results.

Because it is difficult to isolate individual interactions within a large collective, numerous approaches have been used to fit collective behavior models to data. Often, collective behavior models are validated by tuning parameters to reproduce the observed collective phenomenon, for example in ducks \cite{LukLiEde2010} and locusts \cite{BerCulEve2020}.
Another approach is to aggregate information from interactions and infer parameters from averages or 2D histograms (heat maps). See \cite{HerPerMan2011, KatTunIoa2011} for this method at work in models of fish.
The fundamental distinction of our approach is that we use only microscale information to tune our candidate model by systematically selecting parameters via data assimilation. We use information from each individual at each timestep, rather than conditioning parameter selection on aggregate information that represents the collective behavior itself. This allows us to subsequently compare the efficacy of these models based on resulting macroscale metrics because they were not embedded in the parameter tuning. 

A second common difficulty in tuning biological parameters is the magnitude of the noise present in available data. Generally, one assumes such noise is composed of measurement error, explainable variation due to a causation or correlation, and unexplainable variation from the natural randomness of the given system. The challenge is to reduce the first, model the second, and identify the third without allowing it to be incorporated into the model, i.e. without fitting the model to the noise. The measurement error in the data used in this paper was handled and quantified in \cite{Weinburd2024}, and we discuss future possible reductions below. Our \sa{} explains $\sim4\%$ ($\FVU = 0.9584$) of the remaining variation in the data. Since this number represents the split between explainable and unexplainable noise, the relatively small size of the explained variation suggests that our parameters were not tuned to the inherent noise (else, we might expect the model to explain more of the variation). 

Reducing measurement error presents an alternative pathway to further addressing the noise in biological systems. Specifically for locusts, two notable and recent advances at the Max Planck Institute for Animal behavior may soon provide data in more controlled settings. First, the virtual reality experiments of \citet{SayCouPet2025} isolate a single locust's motion and response to projected images of conspecifics. Second, large-scale arena experiments with as many as 10,000 individuals \cite{Bok2023, CenAdvColBeh2026} may soon bridge the gap in the size of groups so far considered in laboratory experiments (hundreds) and field studies (tens of thousands). Both of these provide opportunities for applying our framework to data sets with a smaller amount of error.
 
In the present implementation of our framework, we evaluate each candidate model by formulating a falsifiable hypothesis. Our results reject a \nn{} for locust interaction. We fail to reject the \sa. 
\revv{One of our most interesting findings is that the \sa{} is successful at reproducing the macroscale alignment of the empirical data, as measured by polarization, while simultaneously exhibiting very limited microscale predictive power, as measured by the fraction of variance unexplained (FVU). In other words, an appropriate model for swarming locusts need not be very good at predicting the behavior of an individual. 
} 

\revv{%Unfortunately, implications of this idea 
This tension between micro- and macroscale modeling 
makes it difficult to directly compare models based on typical measures of model fit. For instance, statistical information criteria, such as the Bayesian information criterion, rely on the maximum likelihood function. At their core, these measures quantify microscale predictive power of a model by comparing predictions to observed data (similar to the FVU). 
We may expect other models exhibiting emergent consensus to have similarly low levels of microscale predictive power, frustrating direct comparison based on typical model measures of model fit. 
In the future, we hope to refine our framework with additional macroscale measures allowing us to directly compare two or more models to each other%, even when they all reproduce aligned motion
. For example, one might define a metric of distance between a model's simulated collective alignment and the alignment measured in the empirical data.} 
In this way, we could move beyond \revv{the framework of} model validation/rejection \revv{employed in this manuscript and} towards model \emph{selection}. 

Our framework is a reproducible procedure that can be applied to various models, with various data, for various systems. This represents a significant step toward a unified understanding of collective behavior. For a given collective behavior, we envision that models might eventually be organized in a hierarchy characterized by results from associated data assimilation, microscale predictive power, and quantitative agreement with macroscale observables of the phenomenon under study.

More concretely, there are two natural next steps for our framework: incorporating additional data sets and evaluating additional interaction models. First, we have identified another set of trajectory data for locusts, introduced and analyzed in \cite{GorObeCos2024}, where we expect our data assimilation methods could be leveraged to great effect. 
Second, we hope to investigate torque models qualitatively different from the classical forms involving explicit alignment seen here. For example, recent models incorporate the visual field viewpoint as in \cite{BasRom2020, BleSheKam2024, BleGalAya2026}, anisotropic interactions as suggested by \cite{Weinburd2024} and implemented in \cite{GaoCou2025}, and those of the neural ring paradigm \cite{SayCouPet2025}. Promising candidates appear in \cite{SriLiGor2020} and \cite{StrBer2026}.

\begin{appendices}
\appendix
\FloatBarrier

%\newpage
\section{Numerical Simulation of the agent based model for locust hopper bands} 
\label{appendix:ABM}
\begin{figure}
    \centering
    % this figure created with the google slides document here:
    % https://docs.google.com/presentation/d/1MCMpYaMwSOA5GD3nS06HtrN2456l2j_6DsqVEZ_Fmik/edit?usp=sharing
    \includegraphics[width=0.9\textwidth]{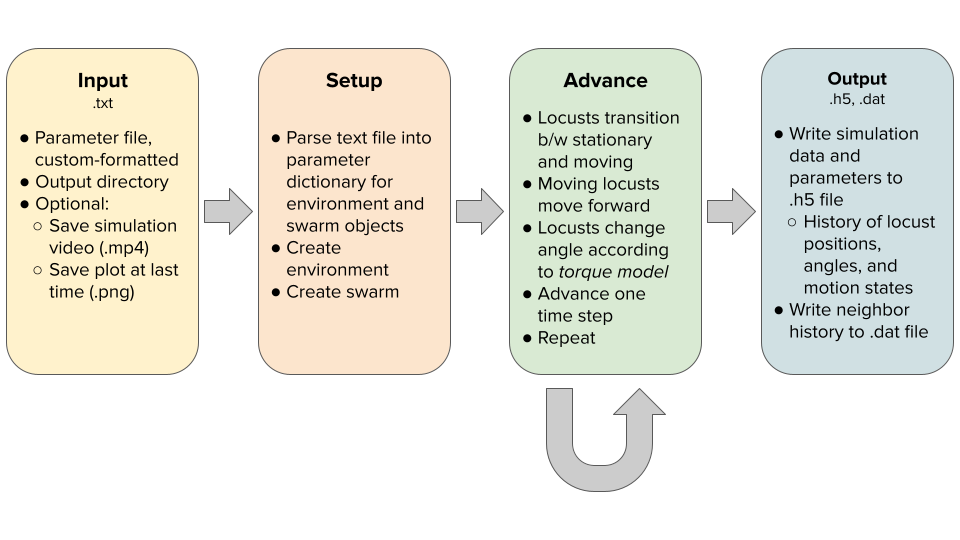}
    \caption{A visual outline of the basic workings of our \texttt{Python} implementation of our ABM. The main two simulations steps are: Setting up objects for the swarm and environment; and advancing the locust swarm. In the \textbf{Advance} step we use parameters extracted from the empirical data, including both direct estimates and those inferred by the particle filter.}
    \label{fig:abm_outline}
\end{figure}

Our simulations were conducted using Python modules developed with a high degree of generalizability. 
An outline of the basic procedure is displayed in 
\cref{fig:abm_outline}.  
We utilize the parameters from the input text file to create a locust environment and swarm.  We then advance the swarm for \texttt{t\_steps} time steps, where at each time step locusts move (or not) and then change orientation based on the particular torque model described in the parameter file.  We output the locust data in two files: 
\begin{enumerate}
\item a .h5 file which contains locust space-time (trajectory) data and parameters, and
\item a .dat file with neighbor information from the simulation.  
\end{enumerate}
The following paragraphs will describe each part more thoroughly. In this description, we have attempted to conform to the variable names appearing in the code, which cannot match perfectly the values or symbols used in our description of the model in more theoretical terms (\cref{sec:meth_abm}). For instance, the motion state in the main text is $s_j \in \{0,1\}$ but here appears more simply as M for moving and S for stationary.

\subsection{Simulation setup}
We construct the locust environment and locust swarm in \texttt{abm2d.py}, which contains two classes: an environment class and swarm class. The environment class establishes the locust environment based on region size.  The environment is specifically of size $(dx\cdot Nx)\times (dy\cdot Ny)$. See \cref{tab:enviro_params} for details on each parameter in the environment class. The values here are drawn from the real-world size of the video data's field of view which is $0.56 \times 0.99\ \text{m}^2$.

\renewcommand{\arraystretch}{1.25}
\begin{table}[htbp]
\resizebox{\textwidth}{!}{
    \centering
    \rowcolors{2}{MidnightBlue!7}{darkgray!5}
    \begin{tabular}{|c|c|l|}
    \hline
       \textbf{Parameter}  & \textbf{Simulation Value} & \textbf{Description}\\
       \hline
        dx & 0.01 & width of grid box (meters)\\
        \hline
        dy & 0.01 & height of grid box (meters)\\
        \hline
        Nx & 99 & number of spaces between grid points in x-direction\\
        \hline
        Ny & 56 & number of spaces between grid points in y-direction\\
        \hline
        % R & 0 & starting resources\\
        % \hline
    \end{tabular}
} %end resizebox
    \caption{Environment class parameters and their descriptions. Simulation Value indicates the parameters used in our simulations for this paper.}
    \label{tab:enviro_params}
\end{table}

The swarm class produces the locust swarm behavior.  The class initializes state variables including the position $(x_j,y_j)$, motion state of either moving (M) or stationary (S), and orientation $\theta_j$ of each locust. It also assigns parameters to appropriate variables and initializes a particle-in-cell setup for efficiently determining which locusts are nearby others by creating a grid of boxes with a dictionary of locusts in each box.

\subsection{Advance swarm}
The first step in advancing the swarm is performing state transitions for the locusts.  In our ABM, we produce a random number between 0 and 1 for each locust.  Then, if a locust is in state M and if the random number is less than $1-e^{k_{ms}dt}$, then that locust transitions from M to S. Otherwise, if the locust is in state M and if the the random number is greater than or equal to $1-e^{-k_{ms}dt}$, the locust does NOT change its current state.  Similarly, if a locust is in state S and if the random number is less than $1-e^{-k_{sm}dt}$, then that locust transitions from S to M. 

When a locust moves, the new position of the locust depends on the direction of the movement and the speed of the locust.  The torque model from the previous time step determines the orientation of the locust, and length of the position change is given by \texttt{spd}$\cdot$\texttt{dt}. For each locust that switches state during the current time interval, a movement interval \texttt{move\_int} is calculated and the position change is instead given by \texttt{spd}$\cdot$\texttt{move\_int}.

The next step in advancing the swarm is to calculate the orientation changes for each locust.  For each locust, we input the locust's neighbors' information into our torque model which outputs an updated orientation. In the code, our generalized torque model for locust $j$ is of the form
\begin{align}
    \omega_j = \begin{cases}
        \frac{\alpha}{(\alpha-1)+\sum_{i=1}^{K_j} w(d_{ij})} \sum_{i=1}^{K_j} c_i w(d_{ij}) \sin(\theta_i-\theta_j) & \quad K_j>0\\
        0 & \quad \text{otherwise}
    \end{cases}
\end{align}
where $d_{ij}$ is the distance between the $i$\textsuperscript{th} and the $j$\textsuperscript{th} locust and where $K_j$ is the number of locusts within the coupling distance $\l$ of the $j$\textsuperscript{th}. This generalized torque model also includes an implicit parameter $K$, which establishes a maximum value for $K_j$ effectively turning this into a $K$-Nearest Neighbor Model.  The function $w(d)$ is a distance weighting function.  The code provides three 
different functions for $w(d_{ij})$ which we call \texttt{norm\_type}:
\begin{itemize}
    \item \texttt{none}: $w(d) = 1$,
    \item \texttt{ind}: $w(d) = I_{\l}(d)$, an indicator function, and
    \item \texttt{lin}: $w(d) = \left( 1 - \tfrac{d}{\l}\right)I_{\l}(d)$, a piece-wise linear decreasing function
\end{itemize}

For our simulations in the \sa, we let $\alpha = 1$, $c_i = \cav$, and $w(d) = I_{\l}(d)$ (\texttt{norm\_type} = \texttt{ind}).  The resulting function 
\begin{align}
     \omega_j = (\wav)_j \equiv  \frac{\cav}{K_j} \sum_{i=1}^{K_j} I_{\lav}(d_{ij}) \sin(\theta_i-\theta_j)
\end{align}
matches that found in \cref{eqn:simple_averaging}.

For the \nn, we also let $\alpha = 1$ and $w(d) = I_{\l}(d)$ (\texttt{norm\_type} = \texttt{ind}); however, we only have one nearest neighbor locust to align with, so $K=1$ with $c_i = \cnn$ to make
\begin{align}
    \omega_j = (\wnn)_j \equiv \cnn I_{\lnn}(d_{ij}) \sin(\theta_i-\theta_j),
\end{align}
matching \cref{eqn:nearest_neighbor} discussed in the main text.

We multiply this torque $\omega$ by our time-step size $dt$, and add this orientation change to the locust's current orientation along with scaled orientation noise.  We calculate the scaled orientation noise as
\begin{align}
    r\cdot \sqrt{dt\cdot \texttt{angle\_noise}},
\end{align}
where $r$ is taken from the standard normal distribution. This effectively implements the noise as described in \cref{eqn:white_noise}.

We advance the swarm \texttt{t\_steps} times. Afterward, we save the simulation information into a .h5 file which contains three different groups of data: locust data, environment data, and simulation data.  The .dat file contains the particle-in-cell history.  If a video or plot was flagged, then we save a .mp4 video of the locust swarm or we save the plot of the locust swarm at the last time step.

All parameters for our simulated locust swarms are in \cref{tab:swarm_params}. The Sim Value column either provides explicit values used in our simulations or gives parameter's corresponding symbol from the main text of the paper, implying that these values in each simulation are estimated from the data (see \cref{tab:estim_params}) or inferred using the particle filter (see \cref{tab:consistency}).

\renewcommand{\arraystretch}{1.25}
\begin{table}[h!]
\resizebox{\textwidth}{!}{
    \centering
    \rowcolors{2}{MidnightBlue!7}{darkgray!5}
    \begin{tabular}{|c|c|c|l|}
    \hline
       \textbf{Parameter} & \textbf{Default} & \textbf{Sim Value} & \textbf{Description} \\
       \hline
       envir & $1\times 1$, gridded & $56 \times 99$ & locust environment (created from environment class)\\
       \hline
        pos\_ic & left10 & random & initial position for locusts (options include: random, center, unitcircle)\\
        \hline
        angle\_ic & rightish & leftish & initial angle for locusts (options: rightish, leftish, zero, random)\\
        \hline
        state\_ic & S & random &initial state locusts (options: S, M, random)\\
        \hline
        torque\_type & align & align & alignment model or pursuit-escape model (options: align, PE)\\
        \hline 
        norm\_type & None & ind & normalization function (options: None, ind, lin\\
        \hline
        alpha & None & 1 & saturating function (options: None, floating point value)\\
        \hline
        $K$ & None & None, 1 & positive integer for KNN or None for all neighbors within $\l$\\
        \hline
        c\_weights & 1 & $\cav, \cnn$ & coupling strength] for torque model (array for $K$ nearest locusts)\\
        \hline
        angle\_noise & 0.02 & $\epsilon$ & angle noise for locusts\\
        \hline
        N & 300 & $n$ & number of locusts\\
        \hline
        spd & 0.04 & None & constant locust speed\\
        \hline
        spd\_list & None & $V$ & distribution of locust speeds\\
        \hline
        %munch\_rate & $1e^{-5}$ & 0 & rate of locust resource consumption\\
        %\hline
        align\_dist & 0.135 & $\l$ & the locust social alignment distance in meters\\
        \hline
        ksm\_0 & 0.0045 & $k_{sm}$ & parameter in the switching rate function from S to M\\
        \hline
        ksm\_inf & 0.0036 & $k_{sm}$ & parameter in the switching rate function from S to M\\
        \hline
        rsm & 0.005 & 0 & parameter in the switching rate function from S to M\\
        \hline
        kms\_0 & 0.02 & $k_{ms}$ & parameter in the switching rate function from M to S\\
        \hline
        kms\_inf & 0.14 & $k_{ms}$ & parameter in the switching rate function from M to S\\
        \hline
        rms & 0.03 & 0 & parameter in the switching rate function from M to S\\
        \hline  
        seed & None & 517 & seed for the random number generator for reproducibility\\
        \hline
        pool & None & None & pool for multiprocessing\\
        \hline
        dt & n/a & 0.04 & size of one time step\\
        \hline
        t\_steps & n/a & 3000 & number of time steps to advance the swarm\\
        \hline
    \end{tabular}
} %end resizebox
    \caption{Parameters to simulate a locust swarm using the swarm class.  Sim Value indicates the parameters used in our simulations for this paper.}
    \label{tab:swarm_params}
\end{table}

\newpage
\section{Model Agnostic Approximation of Noise}
\label{appendix:noise}

Our data provides time series of locusts' orientations which we model as evolving with a deterministic and a random component. This presents a challenge due to \emph{heterogeneity} - variation in behavior from locust to locust due to extrinsic factors (environmental stimuli including the evolving configuration of neighboring locusts) and intrinsic behavioral variations among locusts. Our goal is to come up with a metric for estimating the amplitude of the noise that is insensitive to these variations. Our strategy is to first model the probability distribution of the evolving orientation of an individual locust and then to build a statistic that, at least at leading order, is independent of these variations and which will allow us to estimate the noise amplitude.

\subsection{Modeling the evolution of the probability distribution of an individual locust's orientation}
\label{B1}
We propose an SDE that describes the evolution of a locust's orientation,
\begin{equation}
\frac{d \theta}{dt}  = \w + \wnoise \ , \qquad \theta(t_0)=\theta_0 \ .
\label{AppB:torquemodel}
\end{equation}
Here $\omega = \omega(\theta,t)$ is an unknown but deterministic torque that may depend on the intrinsic characteristics of an individual locust and extrinsic factors such as the location of other nearby locusts and variations in the environment. 
The locust also feels a stochastic torque, modeled as 
\begin{equation}
\wnoise = \sqrt{\cnoise} \, \dot{W},
\end{equation}
where $\dot{W}$ is stochastic (white) noise (the derivative of a Wiener process) and $\cnoise$ scales the  amplitude. Finally, the initial orientation at time $t_0$ is taken as $\theta_0$.

The evolution of a locust orientation's probability density, $\rho(\theta,t)$ is governed by a Fokker-Planck equation \cite{Ris1996}
\begin{equation}
\rho_t + (\omega \rho)_\theta = \frac{\cnoise}{2} \rho_{\theta \theta} \ , \qquad \rho(\theta,t_0) = \delta(\theta-\theta_0) \ .
\label{AppB:FP}
\end{equation}
%where $\cn=2\epsilon$.  
We assume that the evolution of the orientation due to the torque $\omega(\theta,t)$ occurs on an order unity timescale and that the diffusion due to noise is small on this timescale; that is, $\cnoise \ll 1$. Balancing the advection and the diffusion at short times suggests  the scaling
$$\xi = \frac{\theta-\theta_0}{\cnoise} , \qquad \taut = \frac{t-t_0}{\cnoise} .$$
Now, expand the torque around $(\theta,t)=(\theta_0,t_0)$
\begin{align*}
\omega(\theta,t) &= \omega(\theta_0,t_0) 
+ (\theta-\theta_0) \frac {\partial \omega} {\partial \theta} (\theta_0,t_0)
+ (t-t_0) \frac {\partial \omega} {\partial t} (\theta_0,t_0) 
+ \cdots  \\
&= \alpha + \cnoise \beta \xi + \cnoise \gamma \taut + \cO(\cnoise^2) 
\end{align*}
where 
$$ \alpha =\omega(\theta_0,t_0)  , \qquad \beta = \frac {\partial \omega} {\partial \theta} (\theta_0,t_0) , \qquad \gamma = \frac {\partial \omega} {\partial t} (\theta_0,t_0)  .$$
We also expand the density 
$$\rho(\theta,t) =  \frac 1 {\cnoise} P_0(\xi,\taut) + 
P_1(\xi,\taut) + \cO(\cnoise^2) $$
which yields the hierarchy of equations
\begin{align*}
(P_0)_\taut + (\alpha P_0)_\xi &= \frac 1 2 (P_0)_{\xi \xi} 
\qquad P_0(\xi,0)= \delta(\xi) , \\
(P_1)_\taut + (\alpha P_1)_\xi &=  \frac 1 2 (P_1)_{\xi \xi}  
- \beta (\xi P_0)_\xi  - \gamma \taut (P_0)_\xi \qquad P_1(\xi,0)=0 \ .
\end{align*}
We extend the range of $\xi$ to the real line which due to the rescaling only incurs an exponentially small error in $\cnoise$. Solving at leading order yields
$$P_0(\xi,\taut) = \frac{1}{\sqrt{2 \pi \taut} }
\exp \left ( -\frac{(\xi - \alpha \taut)^2}{2 \taut} \right )$$
which implies that at leading order the distribution of observed orientations is normally distributed with the mean being advected with \emph{drift velocity}, $\alpha$. The correction at next order can also be computed explicitly,
$$P_1(\xi, \taut) = \left [ \beta \left [
\frac{\xi}{2} (\xi - \alpha \taut) 
-\frac{\taut}{2} \right ]+
\gamma \frac{  \taut}{2} (\xi - \alpha \taut)  
\right ]P_0  \ .
$$
The mean of the distribution is 
$$\mu(P) = \alpha \taut + \cO(\epsilon \taut^2)$$
which depends on the drift velocity, $\alpha$, and the variance
$$\sigma^2(P) =  \taut + \cO(\epsilon\taut^2). $$
which is independent of $\omega$ at leading order, and therefore is model agnostic to this order. 

We will now examine these distributions through the lens of statistical sampling.
This is challenging as we must combine the information from many locusts each with their own individual $\alpha$ and $\cnoise$ to obtain information about the distribution of $\cnoise$ for our observations.

\subsection{Noise estimates from variance measures}
If we can estimate the variance of the evolving locust orientations from our experimental data, we can estimate the noise amplitude. Assume that we have a set of $N$ time samples of locust orientations $\theta_i$ at times $t_i$, $t_i+\Delta t$, and $t_i+2 \Delta t$, that is we know the set 
$ \{ \theta_i(t_i), \theta_i(t_i+\Delta t), \theta_i(t_i + 2 \Delta t) \}$ for $1 \le i \le N$.
In practice, our sample size ($N$) is large.
The difficulty at this point is that, presumably, each locust has its own drift velocity $\alpha_i$ and noise amplitude $\epsilon_i$.
Consider first the statistic
\[
  \Sone_i = \theta_i(t_i+\Delta t) - \theta_i(t_i),
\]
and let $\Soneset$ denote the set of $\Sone_i$ for $1 \le i \le N$, where each
index $i$ refers to one observation of a locust at time $t_i$. Heuristically,
if the locust in sample $i$ evolves according to the torque
model~\eqref{AppB:torquemodel} with noise amplitude $\cnoise_i$, then
\begin{align*}
\theta_i(t_i+\Delta t) - \theta_i(t_i)
  &= \int_{t_i}^{t_i+\Delta t} \frac{d\theta_i}{dt}\,dt \\
  &= \int_{t_i}^{t_i+\Delta t} \bigl(\w(\theta_i(t),t) + \wnoise\bigr)\,dt \\
  &= \int_{t_i}^{t_i+\Delta t} \w(\theta_i(t),t)\,dt
     + \sqrt{\cnoise_i}\,\bigl[W(t_i+\Delta t) - W(t_i)\bigr] \\
  &= \alpha_i\,\Delta t
     + \sqrt{\cnoise_i}\,\bigl[W(t_i+\Delta t) - W(t_i)\bigr]
     + O\bigl(\Delta t^{3/2}\bigr),
\end{align*}
where $\alpha_i = \w(\theta_i(t_i),t_i)$ is the drift velocity defined in section \ref{B1}. Hence, to leading order in $\Delta t$, each $\Sone_i$ is
approximately normally distributed,
\[
  \Sone_i \;\sim\; \mathcal{N}\bigl(\alpha_i\,\Delta t,\ \cnoise_i\,\Delta t\bigr),
\]
consistent with the leading-order solution $P_0$ found in section \ref{B1}, which also
gives the higher-order corrections. The drift shifts the mean of $\Sone_i$ but,
at leading order, does not affect its variance. Note, however, that the pooled
set $\Soneset$ is not itself normally distributed: it is a mixture of normals
whose means $\alpha_i\Delta t$ (and variances $\cnoise_i\Delta t$) may vary from
sample to sample. As we show next, the spread of the drift velocities
contaminates the sample variance of $\Soneset$.

We refine this argument by assuming the data conforms to the Fokker-Planck model above \eqref{AppB:FP}. The approximate probability distribution function for $\Sone_i $,
$$ \Sone_i \sim \rho (\theta,\Delta t;\alpha_i,\epsilon_i)$$
at leading order is a normal distribution whose mean is shifted by the drift velocity,
$$ \rho (\theta,t;\alpha,\epsilon) \approx
\ND(\alpha t, \epsilon t) =
\frac{1}{\sqrt{2 \pi \epsilon t} }
\exp \left ( -\frac{(\theta - \alpha t)^2}{2 \cnoise  t} \right )
\ , $$
and for which corrections can be computed using the calculation above.
A modest calculation shows that the expected value of the mean of $\Soneset$ is 
$$
\mu(\Soneset)  \equiv \left \langle \frac 1 N \sum_{i=1}^N \Sone_i \right \rangle  =   \Delta t \left ( \frac 1 N \sum_{i=1}^N \alpha_i \right )  
+ \cO \left ( (\Delta t)^2 \right )
$$
which states that the mean of $\Soneset$ is the mean torque times the elapsed time
$\Delta t$. The expected value of the variance is 
\begin{align*}
\sigma^2(\Soneset) 
&\equiv \left \langle\frac 1 N \sum_{i=1}^N [\Sone_i-\mu(\Soneset)]^2\right \rangle \\
&=\left \langle\frac 1 N \sum_{i=1}^N [\Sone_i]^2\right \rangle -[\mu(\Soneset)]^2 \\
&=
  \frac { \Delta t} {N} \sum_{i=1}^N \epsilon_i   
+(\Delta t)^2 \left ( \frac 1 N \sum_{i=1}^N \alpha_i^2 +\epsilon_i \beta_i \right )  -(\Delta t)^2 \left ( \frac 1 N \sum_{i=1}^N \alpha_i \right )^2  
+\cO \left ( (\Delta t)^3 \right )  \\
&=  \Delta t \, \bar{\epsilon} + (\Delta t)^2 \left [ \sigma_\alpha^2 + \overline{\epsilon \beta}\right ] +\cO \left ( (\Delta t)^3 \right ) \ .
\end{align*}
where  
$$ \bar{\epsilon} =\frac 1 N \sum_{i=1}^N \epsilon_i , \quad 
\sigma_\alpha^2 = \left ( \frac 1 N \sum_{i=1}^N \alpha_i^2 \right )
- \left ( \frac 1 N \sum_{i=1}^N \alpha_i \right )^2 , \quad  
\overline{\epsilon \beta} =\frac 1 N \sum_{i=1}^N \epsilon_i \beta_i \ .
$$
The first term here reflects the contribution to the width of the orientation distribution due to noise, while the second reflects the contribution due to variance in the drift velocity, $\sigma_\alpha^2$. The third term captures the interaction between the noise and the variation of the torque but is sub-dominant to the first.  The problem here is that the noise term will only dominate the value of the variance term if
$ \Delta t \ll \bar{\epsilon}/\sigma_\alpha^2$ which in practice limits $\Delta t$ to be quite small.

To ameliorate this difficulty, we construct a second statistic
$$\Stwo_i = \theta_i(t_i+2\Delta t)- 2\theta_i(t_i+\Delta t) + \theta_i(t_i) \ ,
$$
and let $\Stwoset$ denote that set of $\Stwo_i$ for $1 \le i \le N$.
Writing
$\Stwo_i$ as the difference of two consecutive increments,
\[
  \Stwo_i = \bigl[\theta_i(t_i+2\Delta t) - \theta_i(t_i+\Delta t)\bigr]
          - \bigl[\theta_i(t_i+\Delta t) - \theta_i(t_i)\bigr],
\]
and proceeding as above for each increment, we obtain
\begin{align*}
\Stwo_i
  &= \int_{t_i+\Delta t}^{t_i+2\Delta t} \w(\theta_i(t),t)\,dt
   - \int_{t_i}^{t_i+\Delta t} \w(\theta_i(t),t)\,dt \\
  &\qquad + \sqrt{\cnoise_i}\,\Bigl(\bigl[W(t_i+2\Delta t) - W(t_i+\Delta t)\bigr]
   - \bigl[W(t_i+\Delta t) - W(t_i)\bigr]\Bigr) \\
  &= \int_{t_i}^{t_i+\Delta t}
     \bigl[\w(\theta_i(s+\Delta t),s+\Delta t) - \w(\theta_i(s),s)\bigr]\,ds \\
  &\qquad + \sqrt{\cnoise_i}\,\Bigl(\bigl[W(t_i+2\Delta t) - W(t_i+\Delta t)\bigr]
   - \bigl[W(t_i+\Delta t) - W(t_i)\bigr]\Bigr).
\end{align*}
The leading-order drift contributions $\alpha_i\,\Delta t$ from the two increments cancel. The two Wiener increments are taken over disjoint intervals, so they are independent, each distributed as $\mathcal{N}(0,\Delta t)$, and their
difference is distributed as $\mathcal{N}(0,2\Delta t)$. Hence, to leading
order in $\Delta t$,
\[
  \Stwo_i \;\sim\; \mathcal{N}\bigl(0,\ 2\cnoise_i\,\Delta t\bigr).
\]
In contrast to $\Sone_i$, the drift velocity $\alpha_i$ no longer appears at
leading order: the second difference removes the displacement due to the drift,
leaving a statistic centered at zero whose variance depends only on the noise
amplitude. 

If we again assume the data  is in accordance with the Fokker-Planck model \eqref{AppB:FP}, then we can approximate the probability distribution function for $\Stwo_i $ as
$$ \Stwo_i \sim \rho^* (\theta,\Delta t;\alpha_i,\epsilon_i)$$
which is a normal distribution with zero mean,
\begin{equation}
\rho^* (\theta,t;\alpha,\epsilon) \approx \ND(0,2 \epsilon t) =
\frac{1}{\sqrt{4 \pi \epsilon t} }
\exp \left ( -\frac{\theta^2}{4 \epsilon t} \right )
. 
\label{StwoDensity}
\end{equation}
The zero mean reflects that the leading order drift velocity cancellation.  A modest calculation shows that the expected value of the mean of $\Stwoset$ is
$$
\mu(\Stwoset)  \equiv \left \langle \frac 1 N \sum_{i=1}^N \Stwo_i \right \rangle  =  (\Delta t)^2 \left [ \frac 1 N \sum_{i=1}^N \alpha_i\beta_i +\gamma_i \right ]  
+ \cO \left ( (\Delta t)^3 \right )
$$
and the expected value of the variance is 
$$
\sigma^2(\Stwoset)  \equiv \left \langle\frac 1 N \sum_{i=1}^N [\Stwo_i-\mu(\Stwoset)]^2\right \rangle =
2 \Delta t \, \bar{\epsilon}
+ \cO \left ( (\Delta t)^3 \right ) \ .
$$
For this statistic the variance measures the mean noise amplitude at leading order and is independent of the  drift velocities, $\alpha_i$.

To summarize, we propose a measure of the mean noise,
\begin{equation}
\bar{\epsilon} \approx \frac{\sigma^2(\Stwoset)}{2 \Delta t} 
\label{NoiseEst}    
\end{equation}
where the variance $\sigma^2(\Stwoset)$ is estimated from our data.

\subsection{Practical noise estimates - taming non-normal effects in our measurements}
Guided by the analysis in our previous study \cite{Weinburd2024}, we choose a lag of 9 frames (corresponding to $\Delta t = 0.36 \sec$) which is the smallest lag where autocorrelation is statistically insignificant. Also,  we can remove some outliers almost certainly due to imperfect data processing. The change in locust orientation in a single frame (that is, in $0.04 \sec$) should be small. In practice, the distribution of this orientation change is sharply peaked near zero but has small tails that extend to the maximum value of $\pm \pi$. We retain only the data where $|\Delta \theta|<\pi/2$, which eliminates roughly 1\% of the data. 

\begin{figure}[!ht]
\begin{center}
Histogram of the noise statistic ($\Stwoset$) \medskip \\ \qquad 
\quad (a) Empirical Data \hfill \qquad (b) Simulated Data \hfill \qquad \qquad  \\
\end{center}
\includegraphics[width = .49\textwidth]{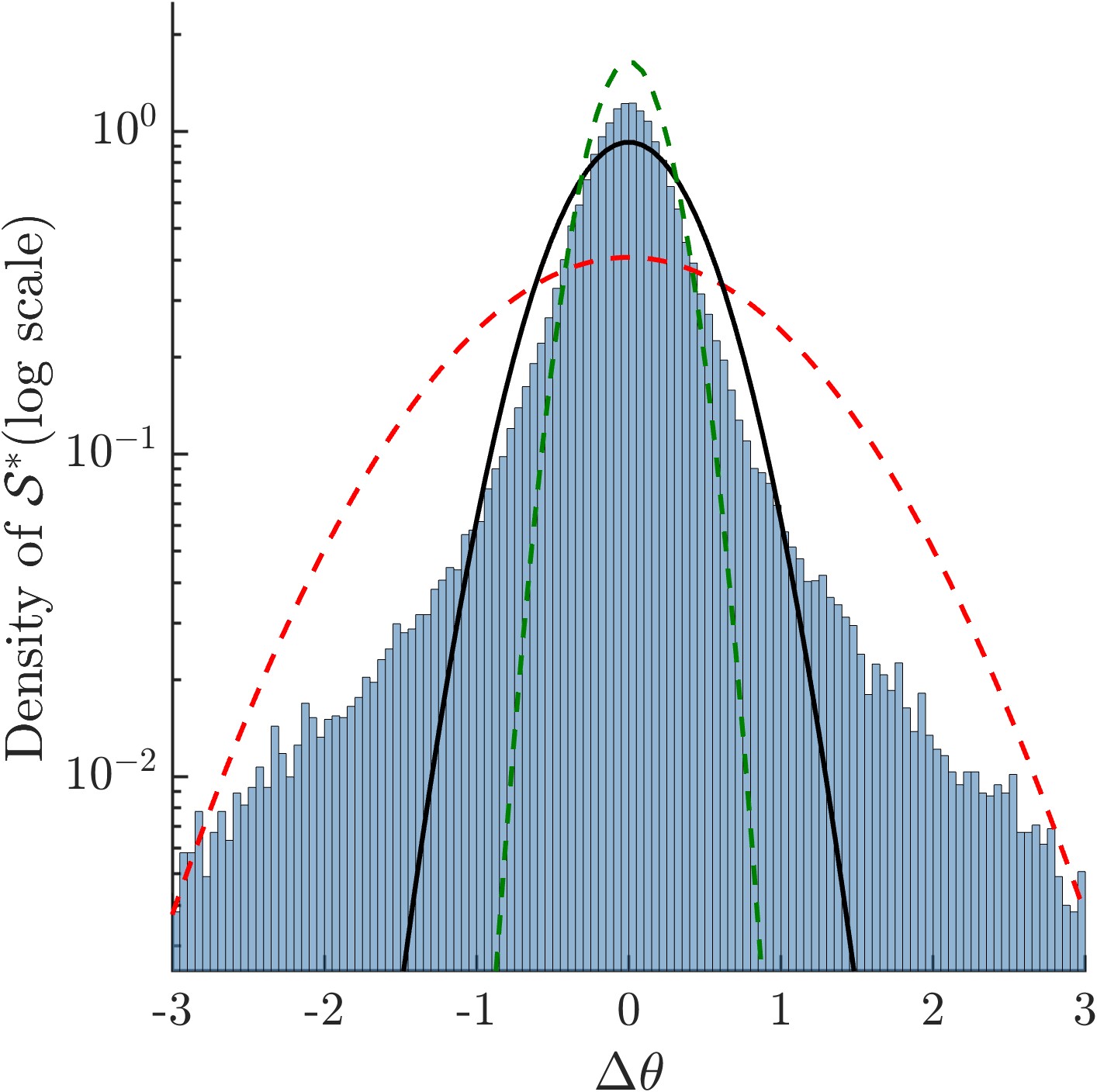}\
\includegraphics[width = .49\textwidth]{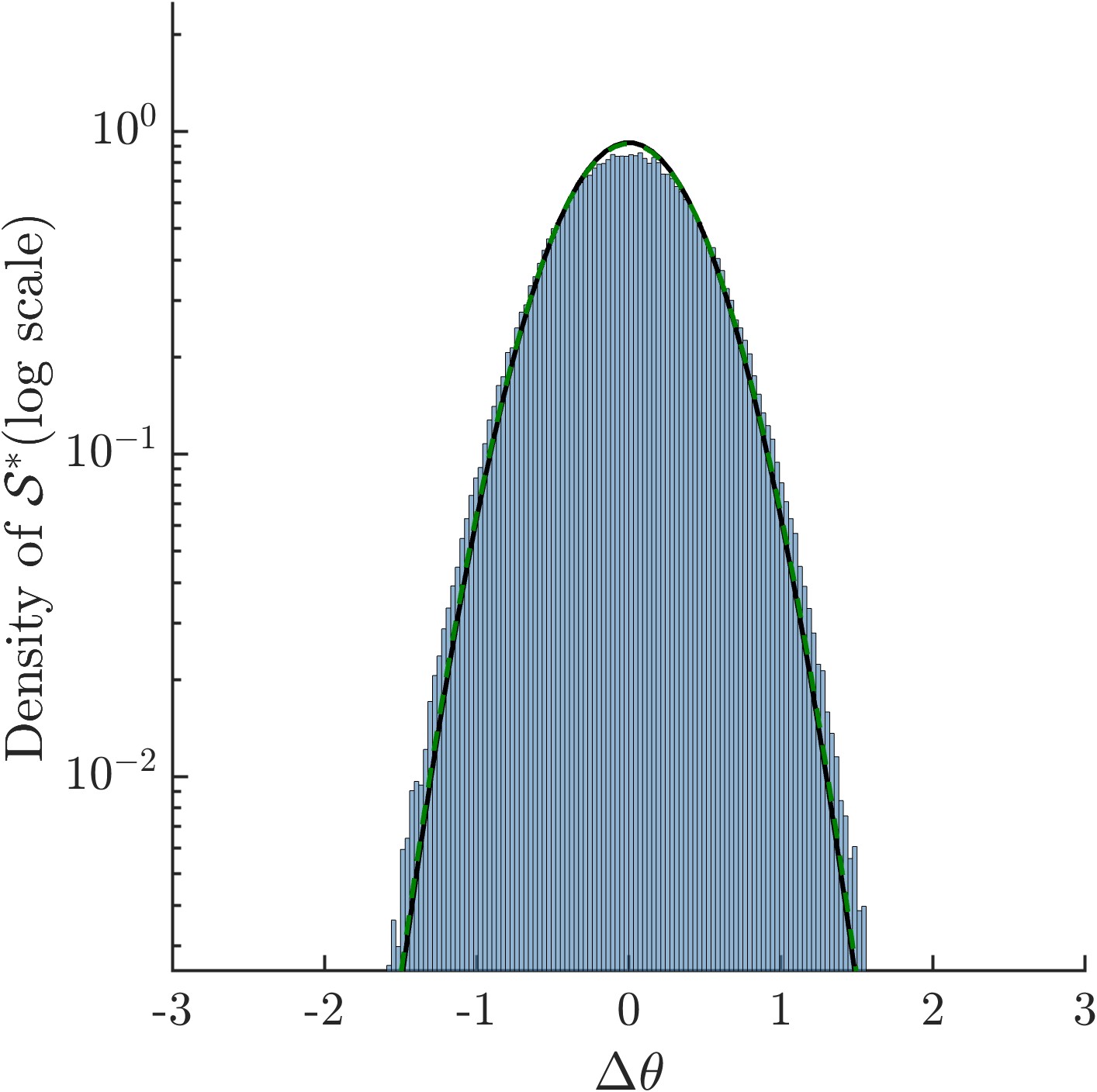}\\ 

\caption{Histogram of the data density for the noise statistic $\Stwoset$. This is a logarithmic histogram of the pdf of the statistic $\Stwoset$. If the data is normally distributed the  histogram should be parabolic in shape.
(a) Empirical Data. Note that the core of the distribution is parabolic, reflecting a normal distribution while the tails of the distribution are significantly larger indicating the distribution has fat tails with large deviations over-represented relative to a normal distribution. The black curve represents our chosen fit for the data, while the red and green dash curves represent upper and lower values for the chosen noise amplitude.
(b)  Simulated Data. Analyzing the output of our ABM recovers a normal distribution and the chosen, upper, and lower limits of the noise values are essentially indistinguishable from the data.}
\label{fig:histogram}
\end{figure}

After filtering the data, consider the set  $\Stwoset$ of statistics,
$$\Stwo_i = \theta_i(t_i+2\Delta t)- 2\theta_i(t_i+\Delta t) + \theta_i(t_i) \ .
$$
where $1 \le i \le N$. A logarithmic histogram of a typical dataset \cref{fig:histogram} reveals that while small angular deviations may conform to a normal distribution, large deviations are over-represented relative to a normal distribution, commonly referred to as \emph{fat tails}.

The problem with various choices for noise estimates based on the variance is that the answer depends on how much the center of the distribution (which is normal) is weighted and how much the fat tails of the distribution are incorporated. We propose three measures of the noise amplitude which collectively provide an interval of potential noise values.

\subsubsection{Estimating Noise from Sample Variance} The noise can be estimated using the sample variance
$$\mathbf{Var}(\Stwoset) =  \frac 1 N \sum_{i=1}^N [\Stwo_i-\mu(\Stwo)]^2 \ , \quad 
\mu(\Stwoset) =  \frac 1 N \sum_{i=1}^N \Stwo_i \ .$$
We've included the mean here, although in practice it is small and could be taken as zero.  
The sample variance yields the Maximum Likelihood Estimate (MLE) for the width of a normal distribution; arguably as this measure goes as the square of $\Stwo_i$ it heavily weighs the outliers in the distribution.  From equation \eqref{NoiseEst} above this yields an estimate for the mean noise,
$$\bar{\epsilon}_\mathrm{MLE} =\frac{\textbf{Var}(\Stwo)}{2 \Delta t} .$$
corresponding to the Maximum Likelihood Estimator under the assumption that the data is selected from a normal distribution.

\subsubsection{Estimating noise via quantile fits}
Our observations suggest that for our data the distribution of the statistic $\Stwoset$ is roughly normal for small deviations but has fat tails for large deviations. One strategy for fitting the distribution that reflects the smaller deviations is to measure the width by quantiles. Consider  a normal distribution of width $\sigma$ and mean $\mu$. If a data point, $z$, satisfies
$$\frac{|z-\mu|}{\sigma} \le w_\text{Q}(p) \qquad w_\text{Q}(p) =  \sqrt{2} \, \textrm{erf}^{-1} \left ( p \right ) $$
then it is in the fraction $p$ of data closest to the mean (where $0 \le p  \le 1$). As an example, for $p= \tfrac 1 2$ this would specify that $z$ is in the second or third quartile.

We can use this to estimate the width of an empirical distribution. For simplicity we assume the distribution is symmetric and has zero mean (which is reflected empirically by our data). It is convenient to sort the data; let $\Stwot_i$ be the re-indexed  $\Stwo_i$,
$$\Stwoset = \{\Stwot_i \} \ \textrm{where } |\Stwot_i |  \le |\Stwot_j |  \ \textrm{ if } i < j .$$
and define $n_p = \textbf{round}(pN)$, the integer closest to $pN$. Then
 the quantile estimate of the width of the distribution is 
$$\sigma_\text{Q}(p) = \frac{|\Stwot_{n_p}|}{w_\text{Q}(p)} .$$
The associated estimate of the noise amplitude is then 
$$
\bar{\epsilon}_\text{Q} (p)=\frac{\sigma_\text{Q}^2(p) }{2 \Delta t} %= \frac{\left [w_\text{Q}(p) |\Stwot_{n_p}| \right ]^2}{2 \Delta t} 
.
$$

\subsubsection{Estimating noise by minimizing the total variation distance} The total variation distance, $d_\text{TV}$, between two distributions is defined as the integral  
of the absolute value of the difference of the two associated cumulative distribution functions (CDFs). We can estimate the mean noise, $\bar{\epsilon}$, from our sample statistic $\Stwoset$ by minimizing the distance, $d_\text{TV}$, between the cumulative distribution of our sample and the normal distribution \eqref{StwoDensity}. For simplicity, we will again assume that the mean is zero and the distribution is symmetric. 

To estimate the CDF of our sample, we use the sorted data $\Stwot_i$ defined above.
Define
$$d_\text{TV}(\sigma) =\frac 1 N \sum_{1 \le i \le N} \left | \Phi(\Stwot_i,\sigma) -\chi(\Stwot_i)\right |$$
where $\Phi$ is the cumulative distribution function of the half-normal distribution associated with $|\Stwot_i|$
$$\Phi(z;\sigma) = \int_{y=0}^z  \frac{1}{\sigma} \sqrt{\frac 2 {\pi}} 
e^{-y^2/2 \sigma^2} 
\, dy = \textrm{erf}(z/\sigma \sqrt{2} ) 
$$
and $\chi$ is the cumulative indicator function for the sample
$$\chi(\Stwot_i) = \frac {i- \tfrac 1 2} {N} , $$
where we have used the midpoint rule.
Then, 
$$\sigma_\text{TV} = \argmin_{\sigma >0} \, d_\text{TV}(\sigma) \ .$$
The associated estimate of the noise amplitude is then 
$$
\bar{\epsilon}_\text{TV} =\frac{\sigma_\text{TV}^2 }{2 \Delta t} .
$$
The mean absolute value ($L^1$) error here is less sensitive to fat tails than the variance-based $\bar{\epsilon}_\text{MLE}$  (which is an $L^2$ measure).

\subsubsection{Comparing the noise estimates}
\begin{figure}[!t]
\includegraphics[width = .95\textwidth]{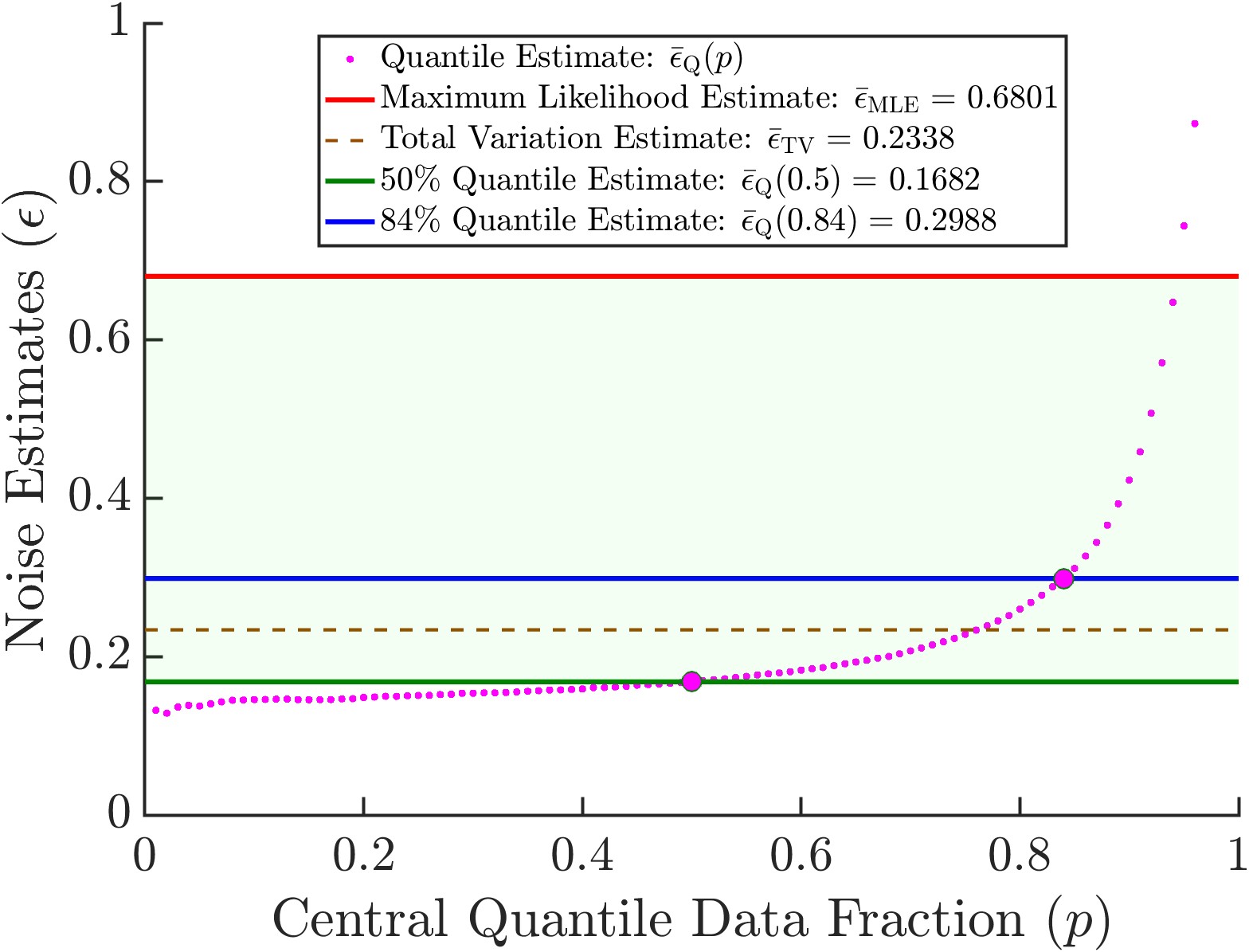}\\ 
\caption{A comparison of noise estimates for the empirical data.
The dotted line (magenta) shows the noise estimate via a quantile fit, $\bar{\epsilon}_\text{Q} (p)$ as a function of the central data fraction used ($p$). For $p \le 1/2$ the value of $\bar{\epsilon}_\text{Q} (p)$ is roughly constant reflecting that the core of the distribution is consistent with a normal distribution. Larger values of $p$ have significantly higher values of $\bar{\epsilon}$ reflecting the fat tails.
The blue line indicates $\epsilon = \bar{\epsilon}_\text{Q} (0.84)$ which is our primary estimate of the noise which we use in our numerical simulations.  The green region is our estimate for the plausible range of $\epsilon$. The lower boundary (green) is   $\epsilon = \bar{\epsilon}_\text{Q} (0.5)$ which is heavily biased toward the core of the distribution while the upper boundary (red) is the maximum likelihood estimate, $\bar{\epsilon}_\text{MLE}$, which is biased by the fat tails of the empirical data.  Finally, we note that the total variation estimate, $\bar{\epsilon}_\text{TV}$ lies within this band and close (and consistent with) our estimate $\epsilon$.
}
\label{fig:quant_noise}
\end{figure}

\cref{fig:quant_noise} compares the various noise estimates for an empirical data set.
A quantile fit, $\bar{\epsilon}_\text{Q} (p)$ is shown as a function of the central data fraction used ($p$). For $p \le 1/2$ the value of $\bar{\epsilon}_\text{Q} (p)$ is roughly constant reflecting the fact that the core of the distribution can be well fitted by a normal distribution. However, as $p$ increases towards $1$, the fat tails significantly increase the noise estimate (by at least a factor of three).  The maximum likelihood estimate, $\bar\epsilon_\text{MLE}$, also significantly weights the fat tails of the distribution, while the total variation estimate, $\bar\epsilon_\text{TV}$, is also higher but less so. This difference can be explained heuristically by noting that the maximum likelihood estimate weighs the square of the error (it is an $L^2$ estimate) while the total variation estimate uses the absolute value of the error (it is an $L^1$ estimate).

In practice we choose a compromise estimate of the noise $\epsilon =  \bar{\epsilon}_\text{Q} (0.84)$ for our simulations because it provides an intermediate value within the interval $[\bar{\epsilon}_\text{Q}(0.5),\bar{\epsilon}_\text{MLE}]$ generated by the estimates discussed above, which we also report in \cref{fig:quant_noise}. The lower limit reflects a conservative estimate using just the core of the distribution (essentially ignoring the fat tails) and the upper limit is the  maximum likelihood estimate derived from the sample variance which heavily weighs the outliers in the distribution tail.

\newpage
\section{Derivation of the particle filter} 
\label{app:PF}

In this appendix, we provide details on our parameter inference, which is situated within the framework of Particle Filters \cite{rojahn_particle_2023}. Recall that we have trajectory data for each locust indexed by $j$, including a time series of positions $\mathbf{x}_j(t_i)$ and \emph{orientations} $\theta_j(t_i)$. We also have an agent-based model (ABM) built around a torque model that determines the next orientation for each individual and depends on parameters $\varphi$. Our task is to infer $\varphi$ by comparing the data $\theta_j(t_i)$ to model predictions $\thPred_j(\theta_i;\varphi).$

To begin, we introduce a small abuse notation to emphasize the time-series nature of our procedure. We drop the index $j$ for individual locusts and convert the dependence on time to its own index, so that the collection of predicted focal locust orientations at time $t_i$ is given by
\[ \thPred_i \equiv \left\{\thPred_j(t_i;\varphi)\right\}_{j=1}^{n_i}.\]
Additionally, we denote one time step in the locust ABM by the map
\( \thPred_i = f(\thPred_i;\varphi_i).\)
Given that our data are particularly accurate, we assume that the ABM can be initialized at time $t_{i-1}$ via the position and orientation data for all locusts, so that 
\[ \thPred_i = f\left(\mathbf x_{i-1}, \theta_{i-1};\varphi_i\right).\]

Following the data processing steps described in \cite{Weinburd2024}, the orientation data for focal locusts generally has small errors, albeit with fat tails that seem to correspond to errors in the tracking software. After these points are removed, we employed in \cref{sec:meth_partFilt} a standard deviation of 0.12 radians for the mean observation error in the orientation. This is based on the observation error in positions  (standard deviation 0.025 meters) and the fact that orientations were computed from positions. 
We considered modeling the orientation likelihood as a dynamic distribution depending on the movement of the locust between time steps. A comprehensive study of the ratio of Gaussians is found in \cite{marsaglia_ratios_2006}, from which an accurate approximation can be written down. This approximation turns out to have standard deviation approximately $0.06$--$0.12$, which is a sufficiently small range that we preferred the simpler fixed option of $0.12$ radians.
Thus, if the real headings of a collection of $n$ focal locusts were $\theta_\textrm{true}$, our likelihood model for our observed data is $\theta \mid \theta_\textrm{true},\, n \sim \mathcal{N}( \theta_\textrm{true},\,\sigma_o^2 \mathbf{I}_n) $ with $\sigma_o = 0.12.$

 Our model for the collection of predicted orientations $\thPred_i$ at each time $t_i$ will be a Gaussian mixture model centered at points $(\varphi_i,\,\thPred_i)$ with uncertainties $\Sigma_i$ and weights $w_i$. The collection $\{\varphi_i,\,\thPred_i\}_{p=1}^P$ are the \emph{particles}: they are guesses for the unknown true parameters and orientations. The number $P$ of these guesses remains fixed. The orientation uncertainties $\Sigma_{i,p}$ are covariance matrices that express the relative confidence or lack of confidence in the \emph{model prediction} for $\thPred_{i,p}$. The non-negative weights $w_{i,p}$, which sum to 1, track the `goodness' of each guess and, unlike the orientation uncertainty, allow the relative merits of different parameter combinations to be assessed.

The Particle Filter (PF) iterates through the times at which data is available, as follows. Given a set of $P$ parameter estimates and orientations at time $t_{i-1}$, that is $\{\varphi_{i-1},\,\theta_{i-1}\}_{p=1}^P$, we use the ABM to predict $\{\thPred_{i}\}_{p=1}^P$. The task of the PF is to 
\begin{enumerate}[label=(\roman{*}), ref=(\roman{*})]  
 \item\label{Sig.est} associate each prediction $\thPred_{i,p}$ with a Gaussian envelope $\Sigma_{i,p}$ describing the confidence in that prediction,
 \item\label{w.calc} calculate normalized weights $w_{i,p}$ that allow inference on the parameters, and
 \item\label{w.resamp} obtain a new set of parameters $\{\varphi_{i}\}_{p=1}^P$ for use in future predictions.
\end{enumerate} 
Steps \Cref{w.calc,w.resamp} are performed via the Optimal Proposal Particle Filter, as described in \cite[e.g.]{snyder_particle_2011,leeuwen_particle_2019,maclean_particle_2021}; we now explain how step \cref{Sig.est} is carried out.

When we entangle the data $\theta_i$, the distribution $\theta_i \mid \theta_{\text{true},i}$ is a Gaussian mixture \cite{snyder_particle_2011,rojahn_particle_2023}. If we predict locust orientations at $\thPred_{i,p}$ with (as of yet undefined) uncertainty $\Sigma_{i,p}$, and observe data $\theta_i$, then the \emph{weights} of the particles are updated according to 
\begin{align}
\label{pf.w}
\resizebox{.9\hsize}{!}{
$w_{i,p} \propto \frac{w_{i-1,p}}{\sqrt{ (2\pi)^n |\Sigma_{i,p}+\sigma_o^2 \mathbf{I}_{n_i}|}} \exp{\left[-\frac12 (\thPred_{i,p}-\theta_i)^T \left(\Sigma_{i,p}+\sigma_o^2 \mathbf{I}_{n_i}\right)^{-1} (\thPred_{i,p} - \theta_i) \right]}.$
}
\end{align}

%We employ a simple strategy to estimate $\Sigma_{i,j}$. 
We assume $\Sigma_{i,p} = \eta^2_{i,p} \mathbf{I}_{n_i}$, after which assumption we estimate $\eta_{i,p}$ in a data augmented fashion. For each $i$ and $p$, consider \cref{pf.w} as a distribution for $\eta_{i,p}$, holding all other variables fixed at their observed or predicted values. In that case, the distribution of $\eta_{i,p}|\thPred_{i,p},\,\theta_i,\,\sigma_o$ is a shifted inverse gamma distribution, and we choose to estimate $\eta$ by the mode of that distribution. 

The result is that a sensible choice for the time-$i$ uncertainty $\eta_{i,p}$ associated with parameter set $p$ is 
\begin{align}
\label{pf.eta}
\eta_{i,p} = \left\{\begin{gathered} 0\,,\qquad e_{i,p}^2 \leq \sigma_o^2\\
\sqrt{e_{i,p}^2 - \sigma_o^2}\,,\qquad \sigma_o^2 < e_{i,p}^2 \leq \sigma_o^2 + \sigma_{\max}^2 \\
\sqrt{\sigma_{\max}^2 - \sigma_o^2}\,,\qquad e_{i,p}^2 > \sigma_o^2 + \sigma_{\max}^2
\end{gathered} \right.\;.
\end{align}
Here $e_{i,p}^2 = \frac{(\thPred_{i,p}-\theta_i)^T(\thPred_{i,p}-\theta_i)}{n_i+2}$ is proportional to the forecast error, and $\sqrt{e_{i,p}^2 - \sigma_o^2}$ is the modal estimate of the inverse gamma random variable $\eta_{i,p}$ in \cref{pf.w}. The $\sigma_{\max}$ is the maximum standard deviation we are willing to employ in \cref{pf.w}, after which we cease scaling $\eta$ and fix the model uncertainty.

The idea here is that if the forecast orientation error is sufficiently small, then the simplest choice is to treat the ABM as noiseless. If the forecast orientation error is larger than the observation standard deviation $\sigma_o$, then a maximum a posteriori (MAP) estimator inflates the ``total uncertainty" $\Sigma_{i,p} + \sigma_o^2 \mathbf{I}_{n_i}$ to $e_{i,p}^2 \mathbf{I}_{n_i}$. 
 However, we do not allow the MAP estimator total control over the model uncertainty. Thus, we choose $\sigma_{\max}=0.5$ radians to limit the maximum uncertainty that it is sensible to consider in the orientations to about 30\textdegree. 

 The impact of \cref{pf.eta} is to ameliorate the famous curse of dimensionality experienced by particle filters. Rather than decay exponentially with model error, the weights will decay exponentially at small model error, then linearly at moderate model error, and finally penalize large model error with an exponential decline, albeit less harshly than at small model error. 

Resampling is performed after each assimilation step via a stratified resampling algorithm, as described in \cite{hol_resampling_2006} and using the implementation from \cite{blanco_resampling_2023}.  

%\newpage
\section{Mean pairwise and global polarization}
\label{Appendix:Polarization}

In this appendix we examine the statistics of mean pairwise and global polarization of a swarm and notably compute the mean, standard deviation, and full distribution of these values for the null model where orientation of each agent is chosen randomly and independently. To recapitulate,
we define a unit vector for the $i$\textsuperscript{th} agent oriented an angle $\theta$ as 
$$ \unit_i = \unit(\theta_i)= \langle \cos\theta_i, \sin\theta_i \rangle \ .$$
The pairwise polarization of two agents is defined as
\[
P_2 =P_2 (\theta_1,\theta_2)=\frac{1}{2}\left|\unit_1+\unit_2\right|,
\]
and the global polarization of $n$ agents is
\[
P_n=\frac{1}{n}\left|\sum_{i=1}^n \unit_i\right| .
\]
We will now calculate the distribution of these two metrics in the limit of a large number of agents satisfying the null hypothesis that each agent's orientation is chosen independently from a uniform distribution on the circle.

\subsection{Pairwise Polarization}
Let $\theta_i$ for $1 \le i \le n$ be sampled independently from a uniform distribution on the unit circle. In this case, we can compute the expected value (mean) of $P_2$ 
\begin{align*}
\mu_2 = \mu(P_2) &\equiv \mathbb{E}\left[P_2 \right ] \\
&= \frac{1}{(2 \pi)^2}\int_{\theta_1=0}^{2 \pi} \int_{\theta_2=0}^{2 \pi} 
P_2(\theta_1, \theta_2) \ d \theta_1 \, d \theta_2 \\
&= \frac{2}{\pi} \approx 0.6366 .
\end{align*}
Similarly, the variance is given by 
\begin{align*}
(\sigma_2)^2 \equiv  \mathbf{Var}(P_2) &= \mathbb{E} \left[
 \left (P_2-\mu_2\right)^2 \right ] 
 =\mathbb{E}\left[(P_2)^2 \right ]-\mu_2^2 \\
 &= \frac 1 2 -  \frac{4}{\pi^2} 
\end{align*}
from which it follows that $\sigma_2\approx .3078$.

We also consider the distribution of the mean of $N$ pairwise polarizations
$$\mu_{2,N} = \frac{1}{N}  \sum_{i=1}^N (P_2)_i  \ .$$
If we once again assume the values of $\theta$ are sampled independently from a uniform distribution on the unit circle, the expected value of the mean is just the expected value of each pairwise polarization, 
$$\mathbb{E}\left[\mu_{2,N} \right ] =\mu_2 .$$
The variance of the distribution is slightly more nuanced; if the $2N$ angles of the $N$ pair are chosen independently of each other, the pairwise polarizations will be statistically independent and the variance sum law will apply
\begin{align*}
(\sigma_{2,N})^2 \equiv \mathbf{Var}(\mu_{2,N}) &=  \mathbf{Var} \left ( \frac{1}{N}  \sum_{i=1}^N (P_2)_i \right ) , \\
& = \frac{1}{N^2}  \sum_{i=1}^N \mathbf{Var}\bigl ( (P_2)_i \bigr ) \\
&= \frac{\sigma_2^2}{N} . 
\end{align*}
That is, $\sigma_{2,N} = \dfrac {\sigma_2}{\sqrt{N}}$.
For large $N$, the Central Limit Theorem will apply and the distribution will approach normality as the sample size increases.
In practice, we randomly choose 50 pairs of locusts to compute the mean pairwise polarization - this number is large enough to reduce the statistical uncertainty ($\sigma_{2,N} =0.0435$) to a small percentage of the interval while small compared to the total number of possible pairs (which is typically around 5000).

\subsection{Global Polarization}

We will now study the global polarization of $n$ agents,
\[
P_n=\frac{1}{n}\left|\sum_{i=1}^n \unit_i\right| .
\]
We will consider a null model for these two metrics in the case where the agent's orientations are chosen uniformly and independently.

This is known classically as the Pearson problem \cite{Pearson1905,Rayleigh1905,Kluyver1906,Greenwood1955} which asks for the probability density of the length of the sum of $n$ random unit vectors.  As we show below, the mean and standard deviation of this distribution both scale like $1/{\sqrt{n}}$ for large $n$ so it is clear the distribution is not normal. We can determine an asymptotic approximation for the cumulative distribution function for $P_n$ in the limit of large $n$.

Note that for any given realization $0 <P_n < 1$. Define the probability that $P_n > z$ as
$$Q(z,n) = \textrm{Prob}( z< P_n <1)$$
An exact solution was derived by Kluyver \cite{Kluyver1906,Greenwood1955} (rescaled into our coordinates)
$$Q(z,n) = 1-  b\int_{s=0}^\infty [J_0(s)]^n J_1(b s) \, ds \qquad b={nz} ,$$
where $J_n$ is the $n^{\textrm{th}}$ Bessel function.
%% Greenwood reports Kluyver's result - their r=nz
There are three values that can be computed exactly here, 
$$Q(0,n)=1, \qquad Q(1,n)=0, \qquad Q(1/n,n)= \frac{n}{n+1}.$$
In the limit of large $n$ but finite $z$, Lord Rayleigh gave the approximation \cite{Rayleigh1905}
%% Greenwood has exp(-z ) where z=r^2/n = (nz)^2/n =nz^2 in our notation
\begin{equation}
\label{PolarCDF}
Q(z,n) \sim e^{-nz^2}\left [ 1+\mathcal{E}(z,n) \right ]  
\end{equation}
where the error term is derived from Greenwood \cite{Greenwood1955} ,
%% This is z^2/n = r^4/n^3 = nz^4
$$\mathcal{E}(z,n) = \mathcal{O} ( nz^4 )  . $$
The corresponding probability density is  
$$\rho(z,n) = - \frac{\partial}{\partial z} Q(z,n) \sim 
2 n z e^{-nz^2}\left [ 1+\mathcal{O}(nz^4) \right ]  $$
which has mean and standard deviation of 
$$\mu_n \sim 
\frac{\sqrt{\pi}}{2}  \frac  1 {\sqrt{n}}
+\mathcal{O} \left (  \frac  1 {n^{3/2}} \right ) , \qquad 
\sigma_n\sim \frac{\sqrt{4-\pi}}{2} \frac  1 {\sqrt{n}}
+\mathcal{O} \left (  \frac  1 {n^{3/2}} \right ) .
$$
From \eqref{PolarCDF}, we can compute the probability, $p$, that the global polarization is larger than some value $z_p$ for the null model,
$$p \equiv \textrm{Prob}( P_n > z_p )= e^{-nz_p^2} $$
which implies that for a given $p$ that
$$z_p  = \sqrt{\frac{\ln (1/p)}{n} }$$
which is valid as long as $\ln(1/p) \ll \sqrt{n}$. 

\newpage
\section{Additional clips}
\label{app:more_clips}
\begin{figure}[!ht]
\begin{center}
Global polarization in clip 2
\end{center}
\includegraphics[width = .49\textwidth]{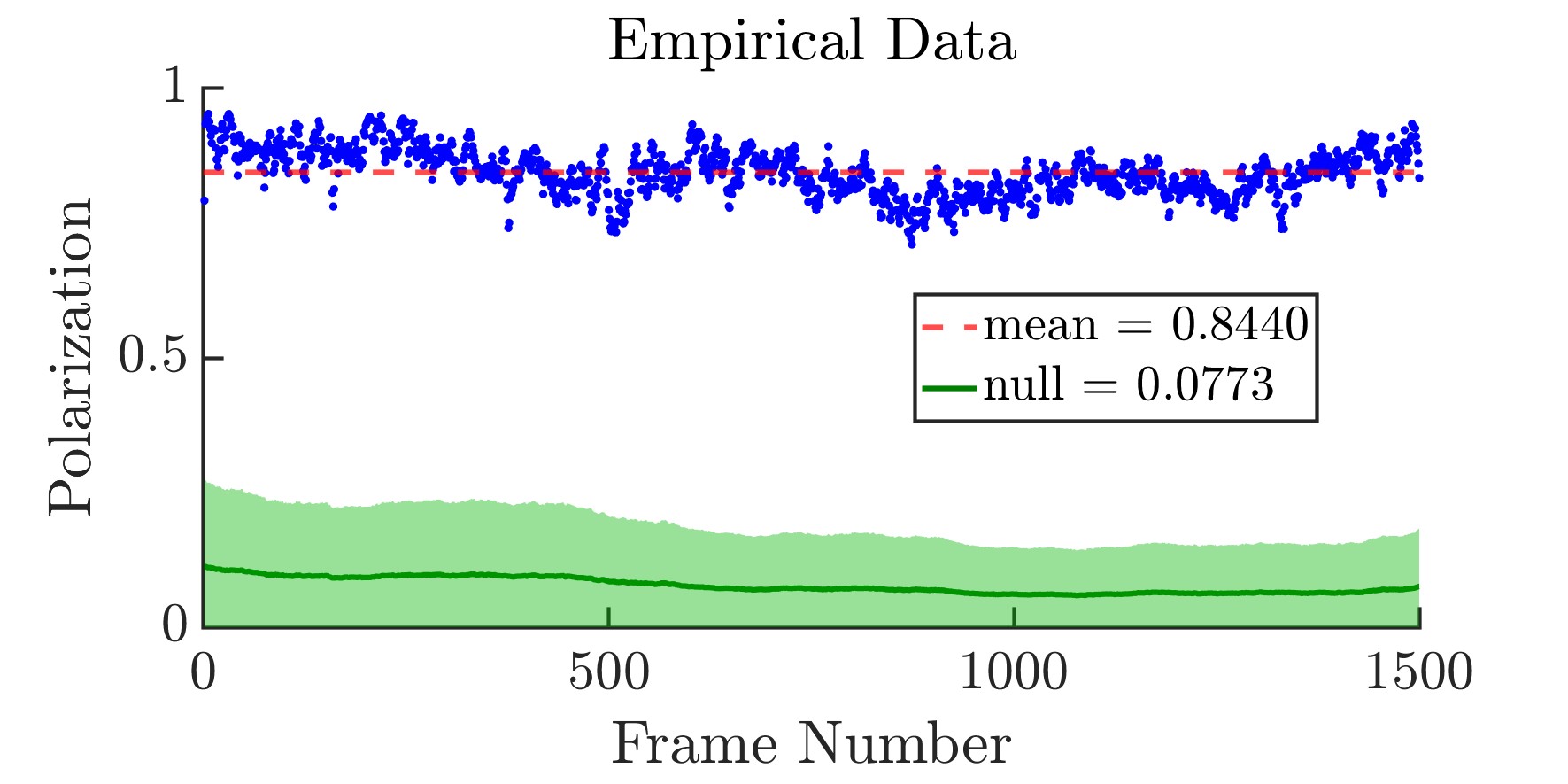}\
\includegraphics[width = .49\textwidth]{figs/id_9999_polarization.jpeg}\\ 
\includegraphics[width = .49\textwidth]{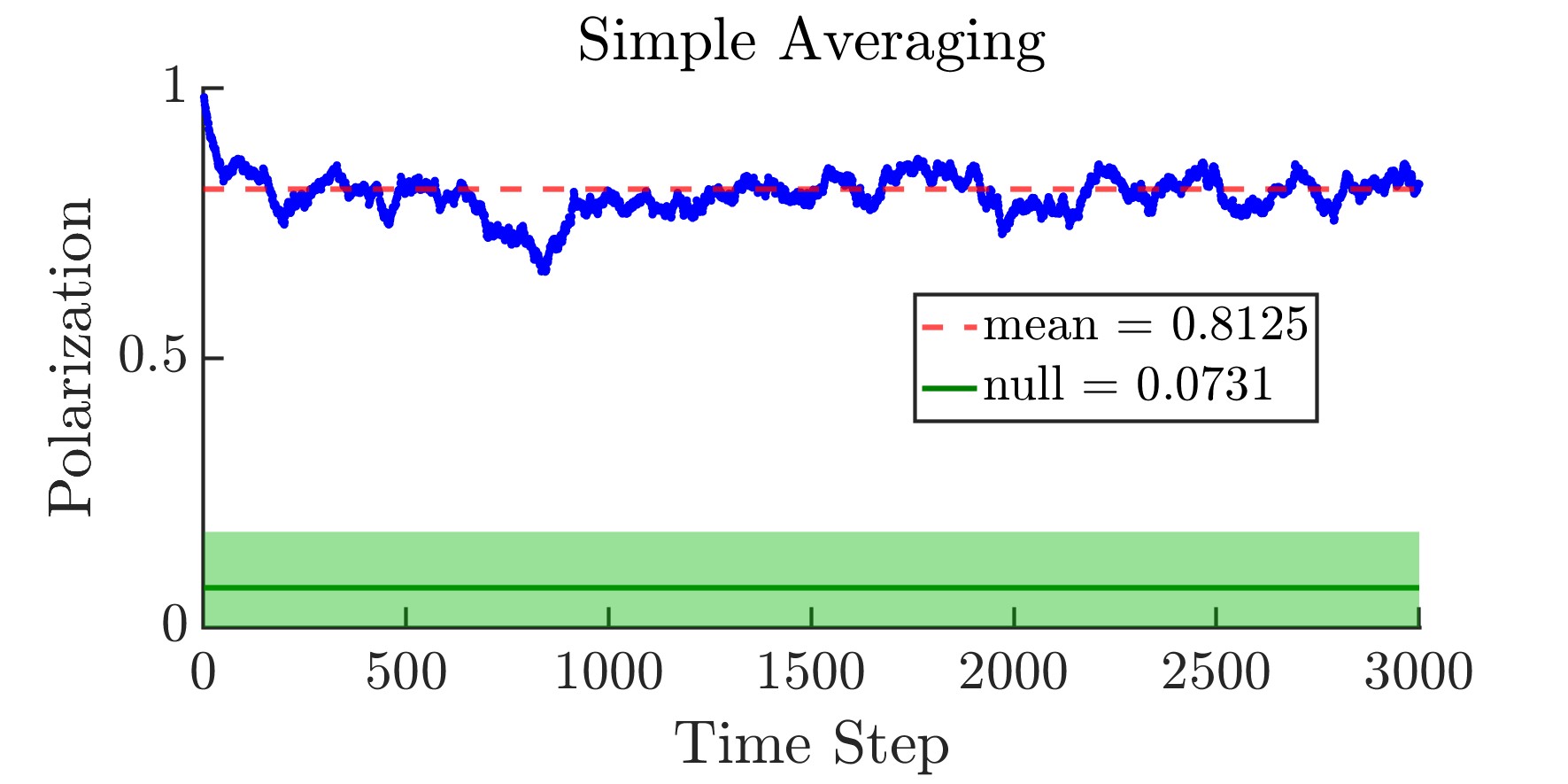}\ 
\includegraphics[width = .49\textwidth]{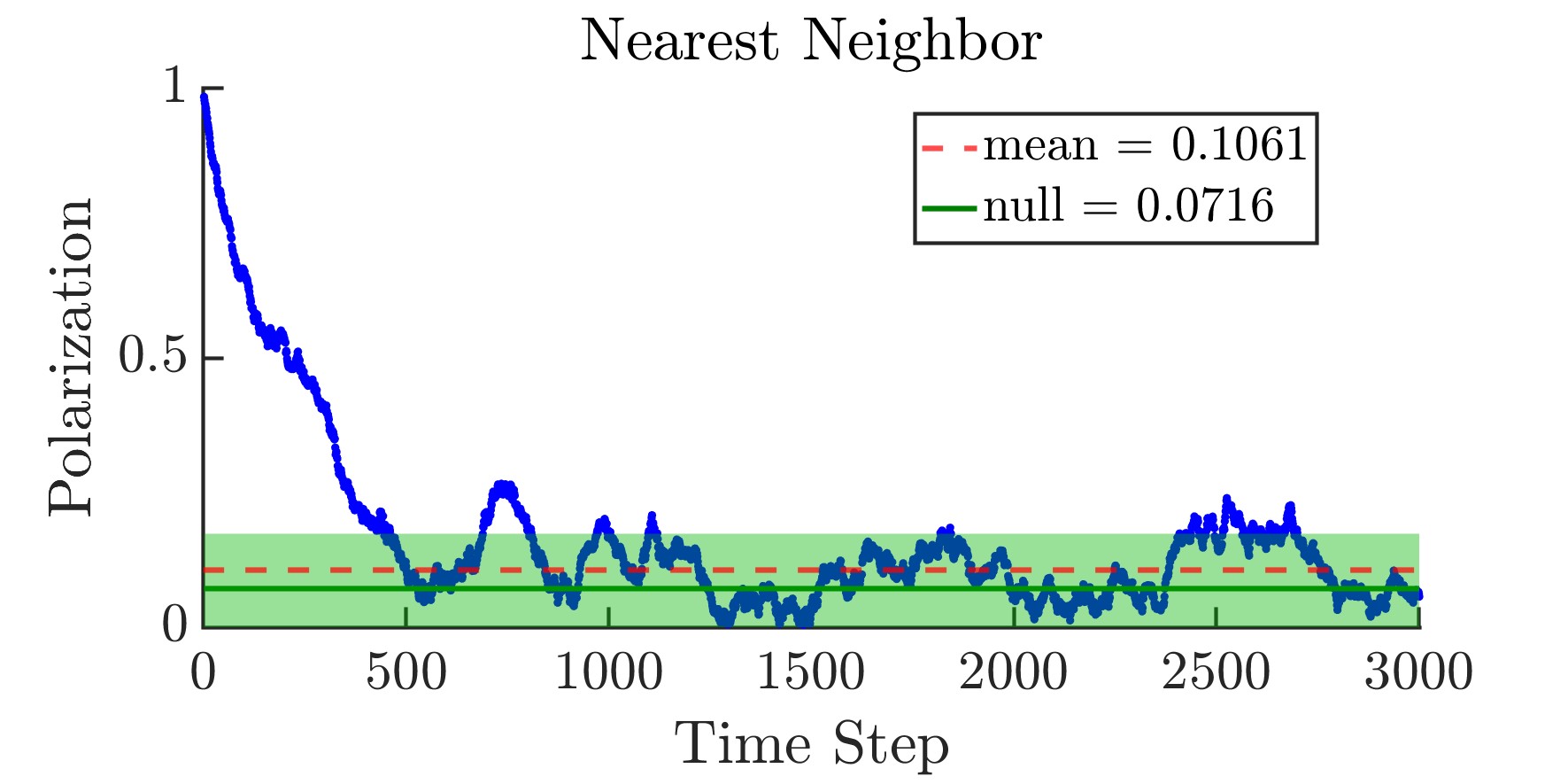}\
\caption{Global polarization (blue dot) and 99\%-confidence interval for the null hypothesis (green shading). Time series plots show the empirical data (top left) and simulated data generated by the \nul{} (top right), the \sa{} (bottom left), and the \nn{} (bottom right). The temporal average of the global polarization over the second half of frames/steps is calculated from data (red dashed line) and computed analytically for the null model (solid green line).}
\label{fig:app_pol2}
\end{figure}

\begin{figure}[!ht]
\begin{center}
Mean Pairwise Polarization in clip 2
\end{center}
\includegraphics[width = .49\textwidth]{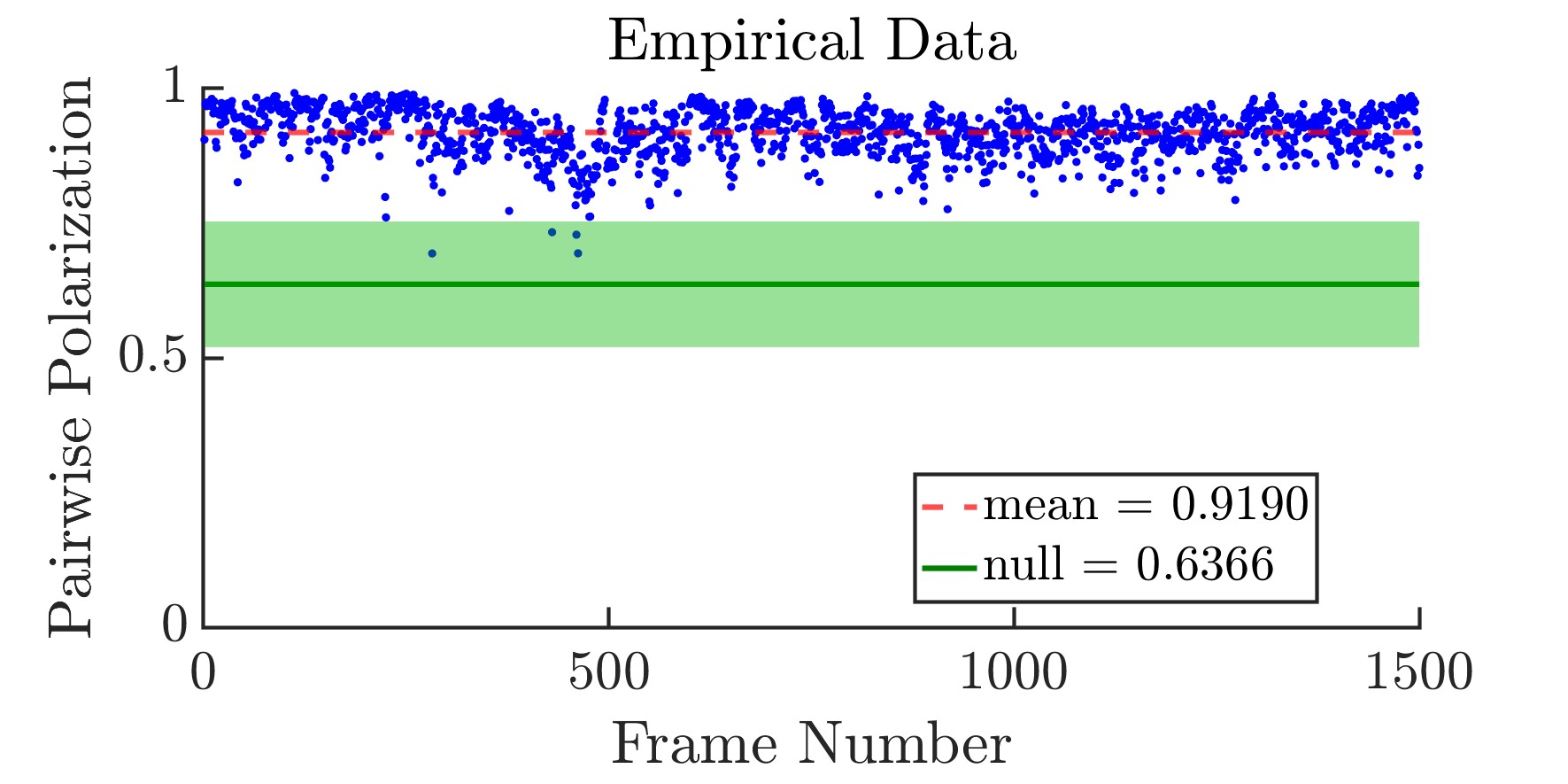}\ 
\includegraphics[width = .49\textwidth]{figs/id_9999_pair_pol.jpeg}\\
\includegraphics[width = .49\textwidth]{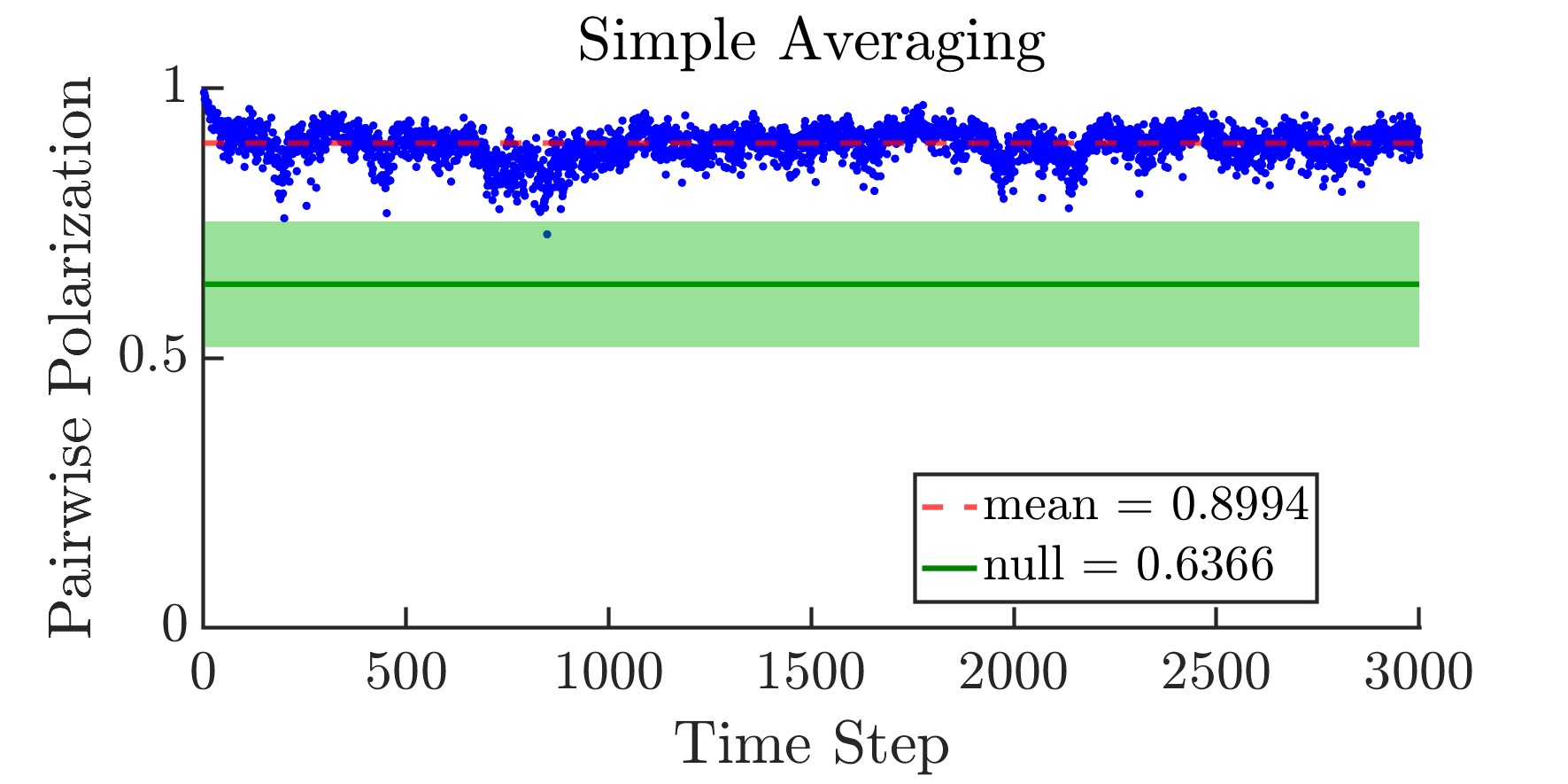}\ 
\includegraphics[width = .49\textwidth]{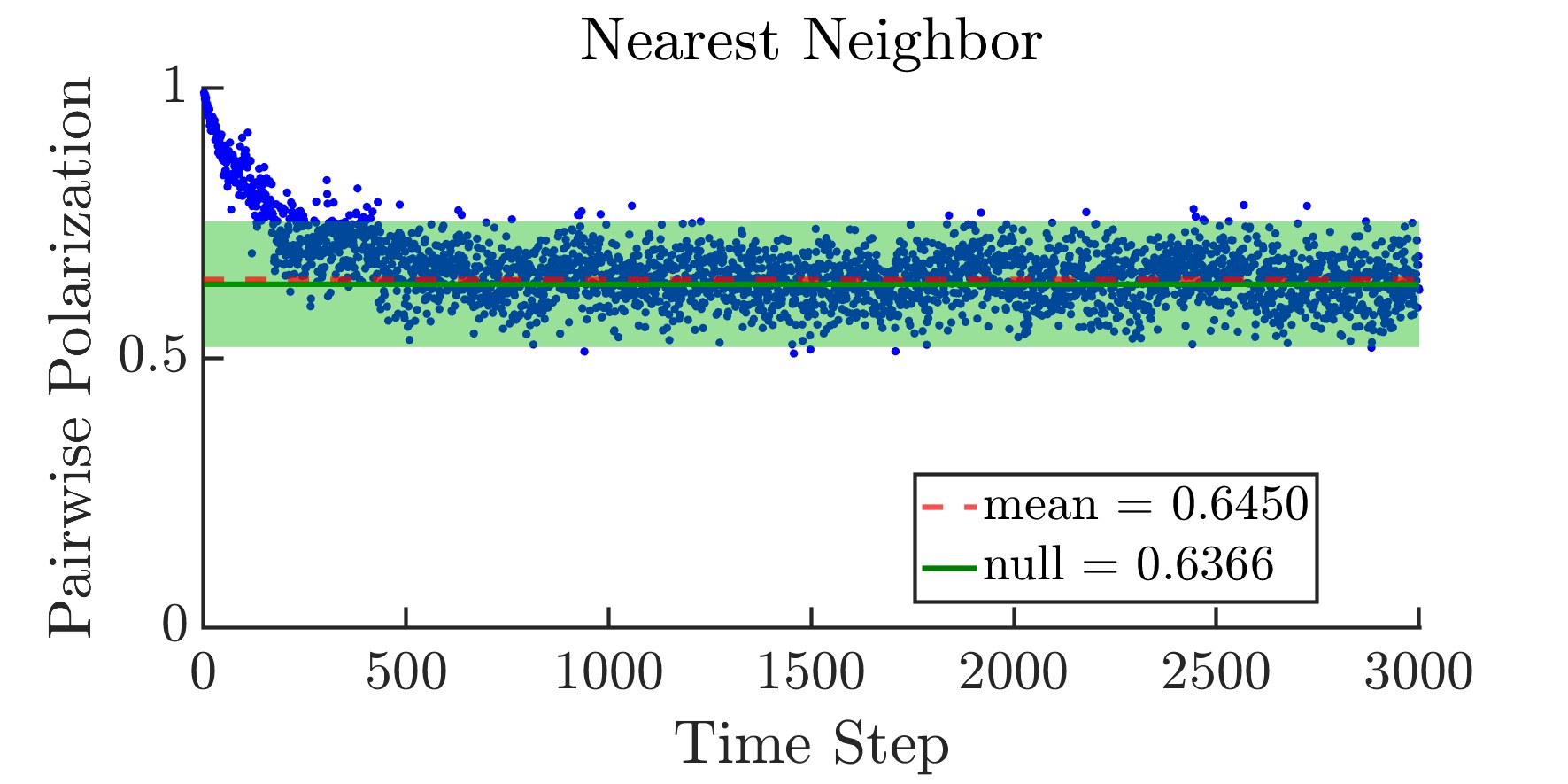}\\
\caption{ Mean pairwise polarization (blue dot) and 99\%-confidence interval for the null hypothesis (green shading). Time series plots show the empirical data (top left) and simulated data generated by the \nul{} (top right), the \sa{} (bottom left), and the \nn{} (bottom right). The temporal average of the mean pairwise polarization over the second half of frames/steps is calculated from the data (red dashed line) and computed analytically for the null model (solid green line). }
\label{fig:app_pairwise2}
\end{figure}

\begin{figure}[!ht]
\begin{center}
Global polarization in clip 3
\end{center}
\includegraphics[width = .49\textwidth]{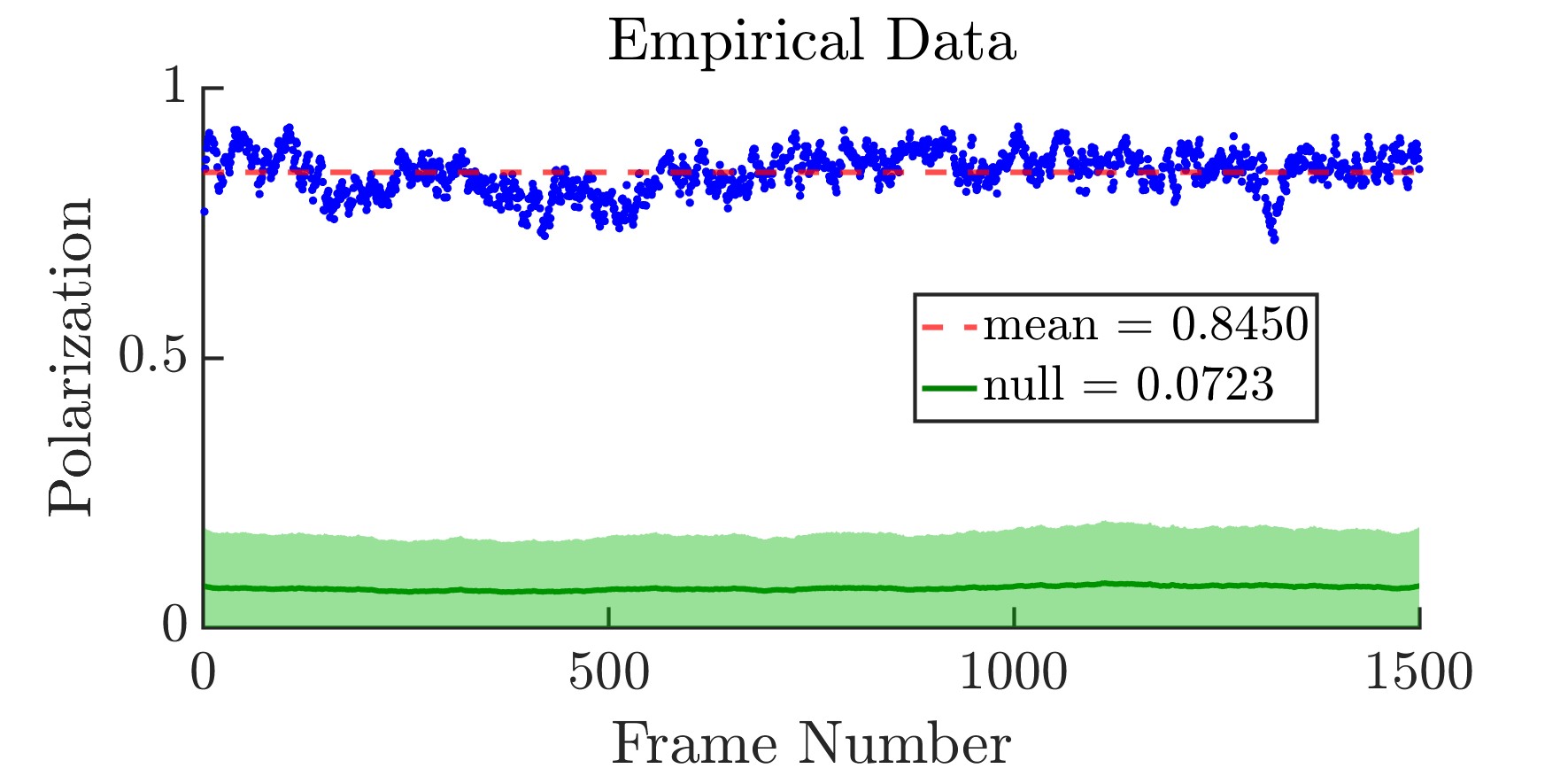}\
\includegraphics[width = .49\textwidth]{figs/id_9999_polarization.jpeg}\\ 
\includegraphics[width = .49\textwidth]{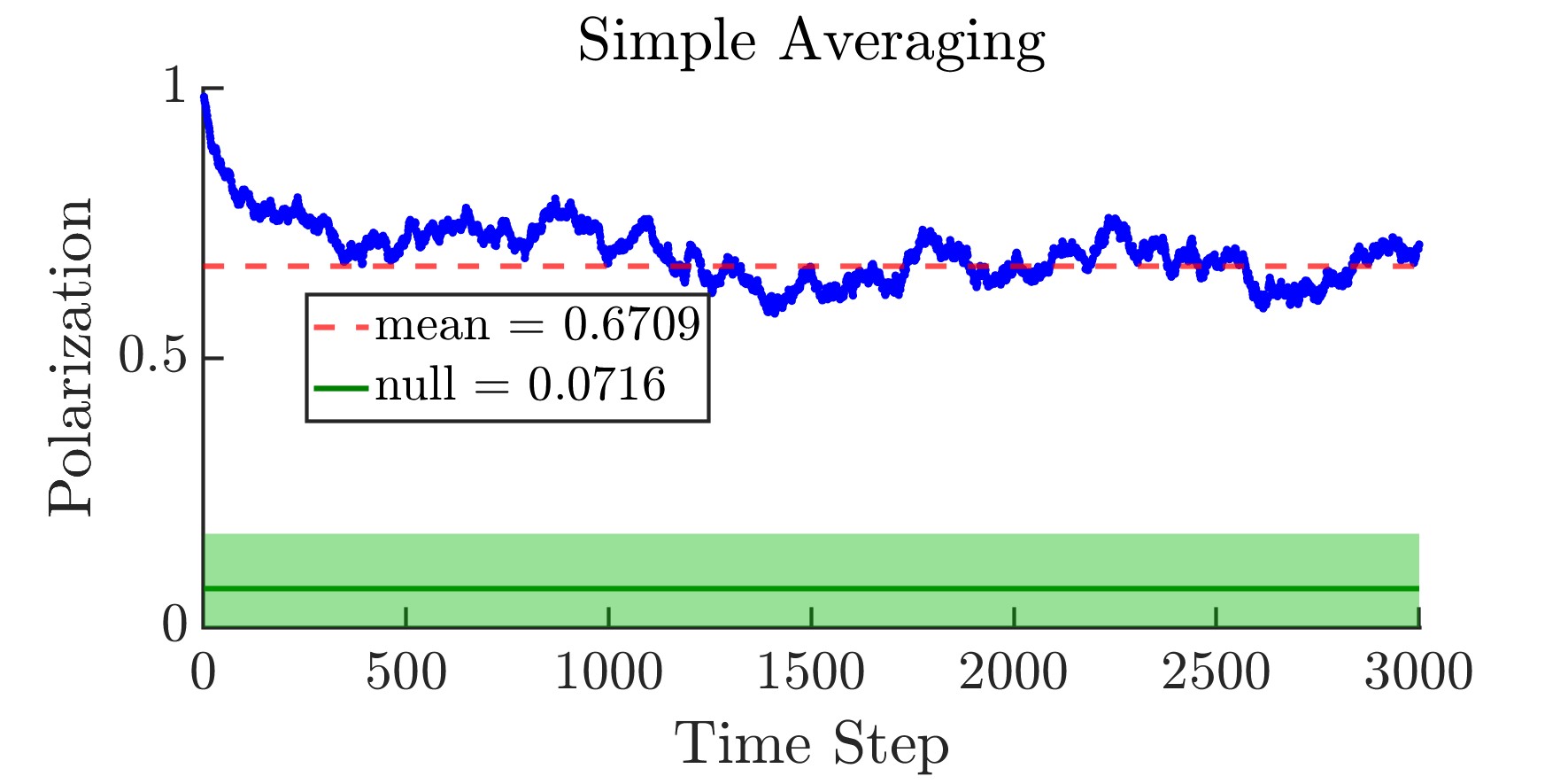}\ 
\includegraphics[width = .49\textwidth]{figs/id_0035_polarization.jpeg}\
\caption{Global polarization (blue dot) and 99\%-confidence interval for the null hypothesis (green shading). Time series plots show the empirical data (top left) and simulated data generated by the \nul{} (top right), the \sa{} (bottom left), and the \nn{} (bottom right). The temporal average of the global polarization over the second half of frames/steps is calculated from data (red dashed line) and computed analytically for the null model (solid green line).}
\label{fig:app_pol3}
\end{figure}

\begin{figure}[!ht]
\begin{center}
Mean Pairwise Polarization in clip 3
\end{center}
\includegraphics[width = .49\textwidth]{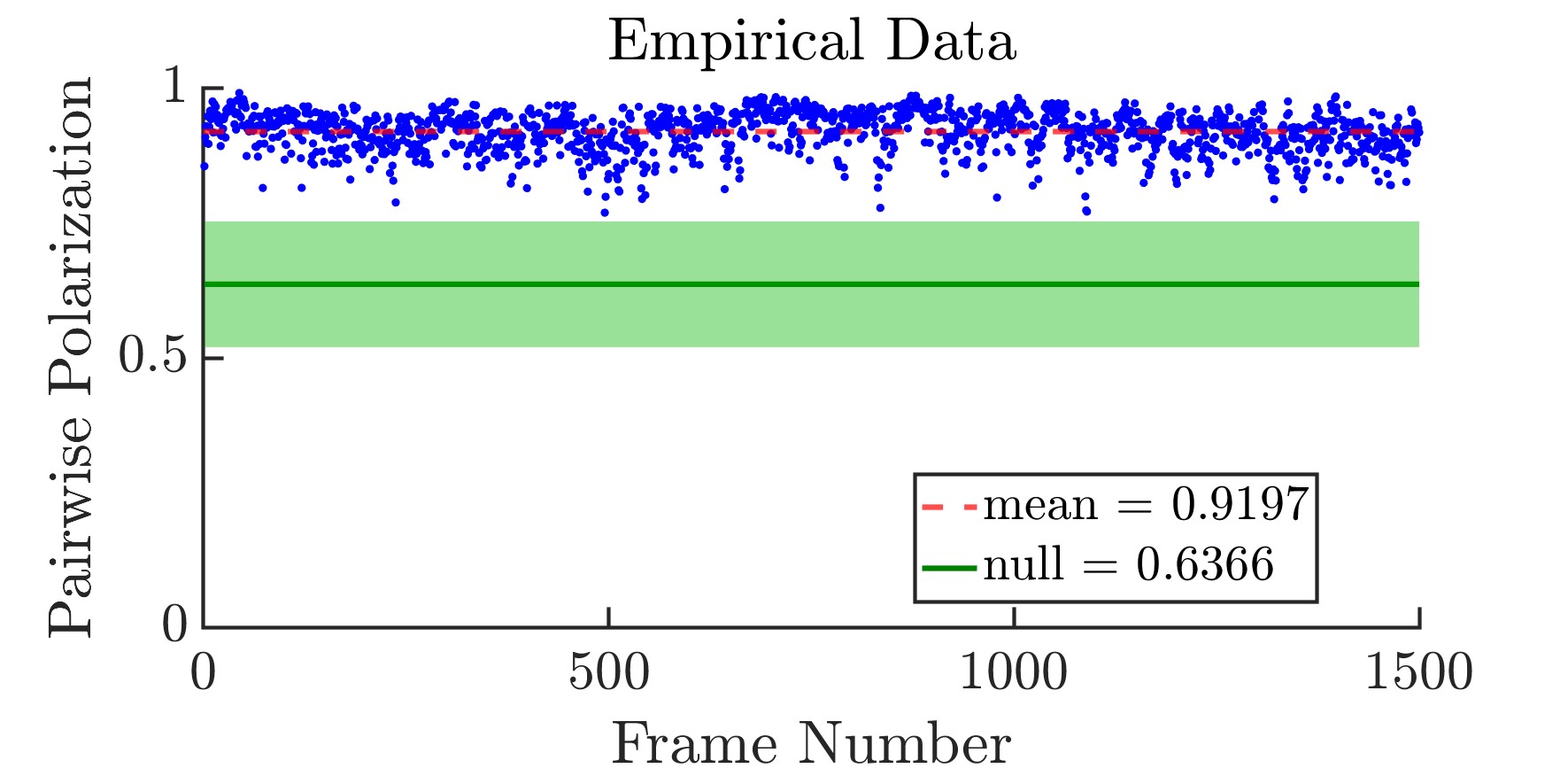}\ 
\includegraphics[width = .49\textwidth]{figs/id_9999_pair_pol.jpeg}\\
\includegraphics[width = .49\textwidth]{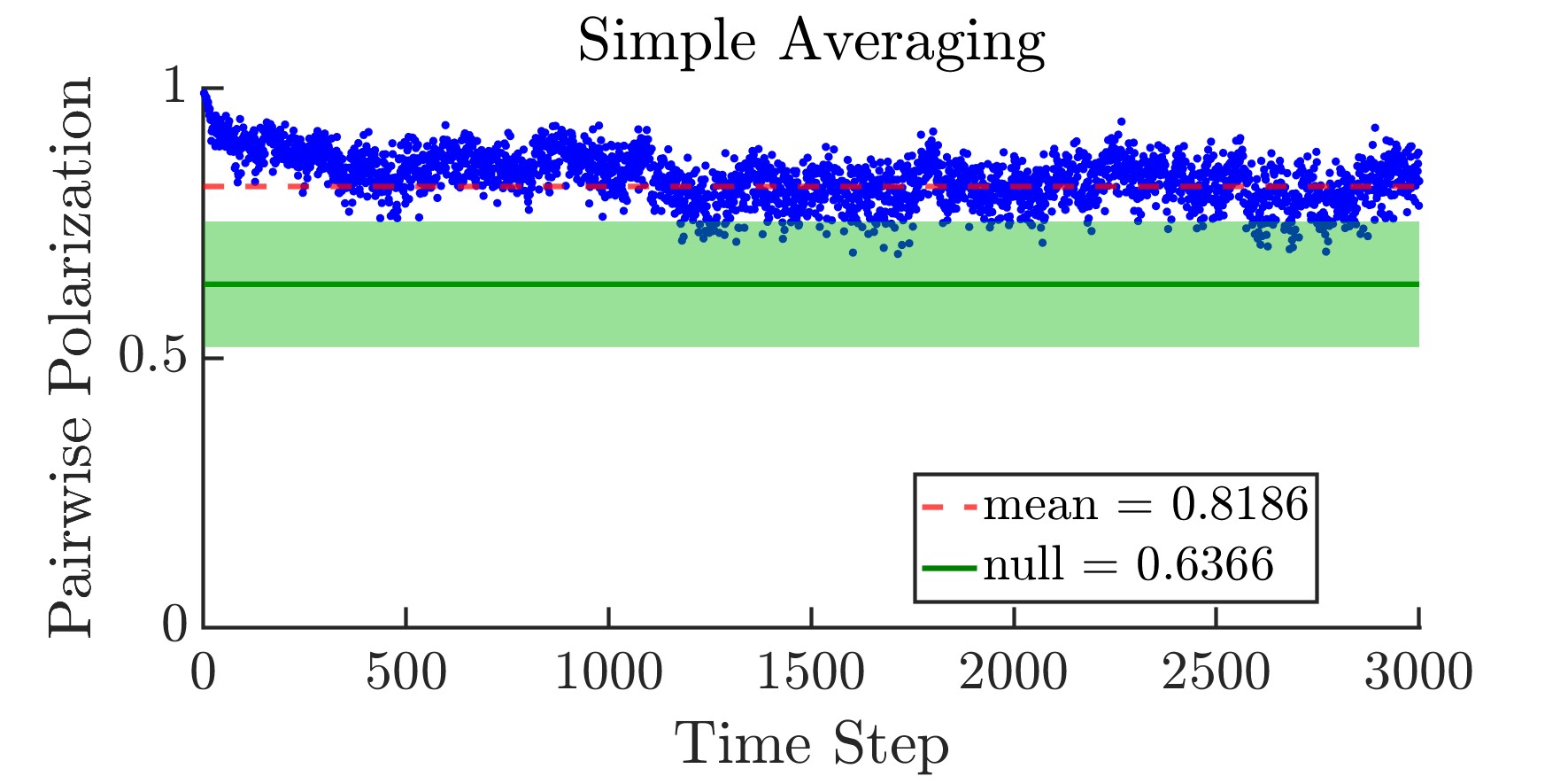}\ 
\includegraphics[width = .49\textwidth]{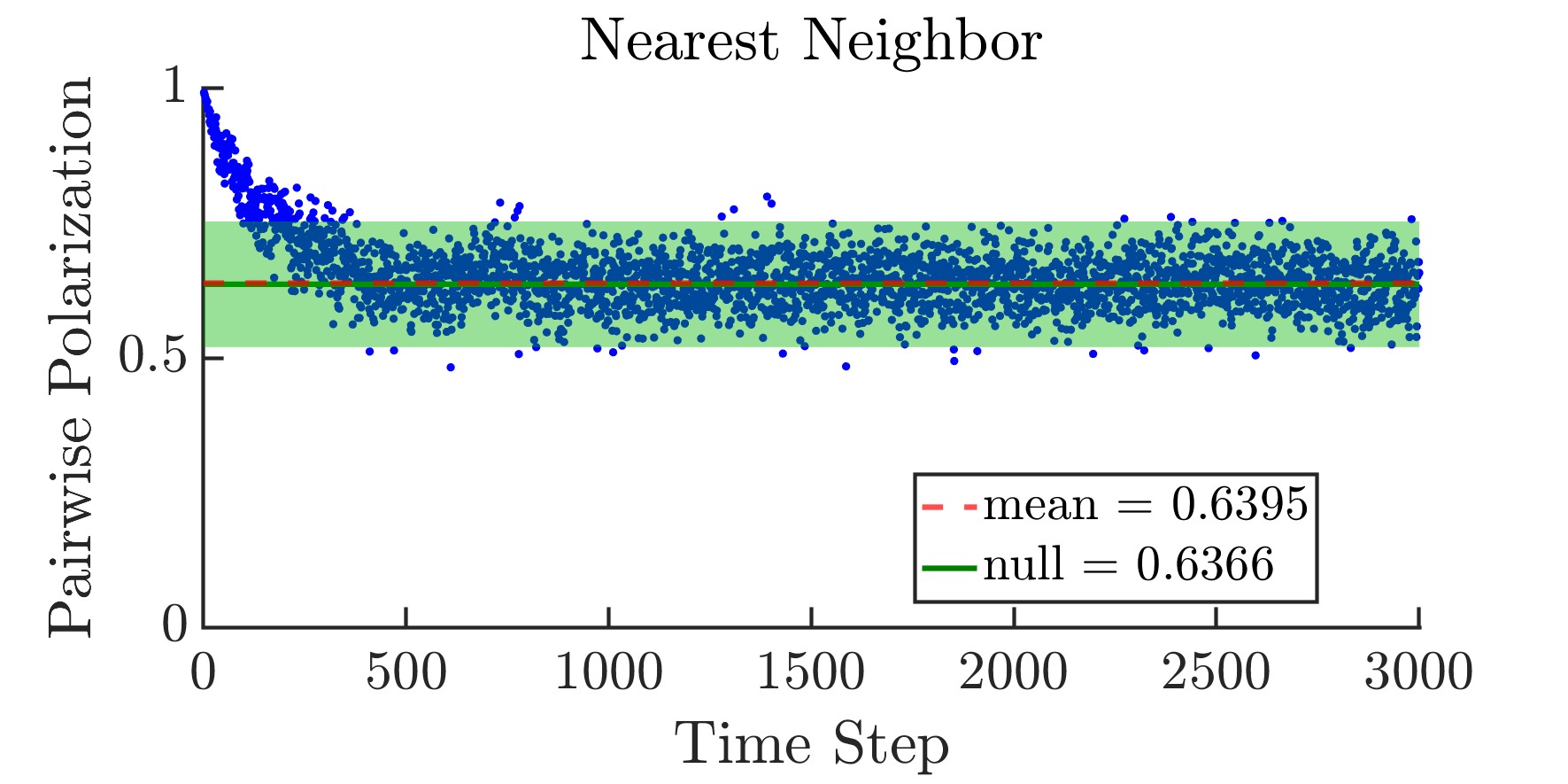}\\
\caption{ Mean pairwise polarization (blue dot) and 99\%-confidence interval for the null hypothesis (green shading). Time series plots show the empirical data (top left) and simulated data generated by the \nul{} (top right), the \sa{} (bottom left), and the \nn{} (bottom right). The temporal average of the mean pairwise polarization over the second half of frames/steps is calculated from the data (red dashed line) and computed analytically for the null model (solid green line). }
\label{fig:app_pairwise3}
\end{figure}

We provide global and mean pairwise polarization figures for data clip 2 (\cref{fig:app_pol2,fig:app_pairwise2}) and clip 3 (\cref{fig:app_pol3,fig:app_pairwise3}). 

%\subsection{Clip 2}

%\subsection{Clip 3}

\newpage
\section{Sample video and simulation videos}
\label{app:vids}
First, we include a direct link to a sample of the video underlying our data, originally provided in \cite{Weinburd2024}.
\begin{itemize}
    \item Sample video of locusts marching.\\
    \url{https://youtu.be/kTuzFzHl7Mo}
\end{itemize}
Second, we show the two simulations generated using parameters inferred from the data for clip 1.
\begin{itemize}
    \item This first simulation uses the \sa.\\
    \url{https://youtu.be/DhhlxOlBh0I}
    \item The second simulation uses the \nn.\\
    \url{https://youtu.be/JzEv4fRWflQ}
\end{itemize}

\section{Relevant Mathematical and Biological Background}
This paper considers mathematical models that represent mechanisms driving collective motion where groups of individuals align with no leader. We present a framework for validating different mathematical models using empirical data. To illustrate the method, we apply this framework to locusts and compare two models
%, which we call \emph{torque} models, 
that represent how a locust turns in response to its neighboring locusts. The first model assumes that only the nearest neighbor influences this response while the second assumes the response is the average of the influence of a set of neighbors within a certain sensing distance. In our framework, the process of validating a model requires a parameterized mathematical model, empirical data, and a method for estimating the model parameters using the empirical data. 

Here, we use an \emph{agent based model}, which is a type of model that considers the actions and interactions of individual \emph{agents}. In this paper, the agents are individual locusts. The locusts can either be stationary or moving. For a moving locust, we define a \emph{torque model} (i.e., a model within the ABM) that represents the direction of movement based on that locust's neighboring locusts. We are interested in determining which torque model best represents the underlying mechanisms in locusts. 

We use empirical data from \cite{Weinburd2024} that consists of trajectory data from a locust hopper band. We can observe this data at the microscale level (i.e., individual locust level) and at the macroscale level (i.e., population level). With this data and a specific model (i.e., torque model), we can estimate parameters in the torque model (here, using a specific method called Bayesian particle filter) which estimates values for parameters so that the model matches the microscale data. With these parameter values, we can simulate the locusts with the ABM and observe simulated population level behavior. We can then compare the simulated population to the real-world locusts. We compare the alignment of the simulated population to the empirical data (by calculating global and pairwise polarization). If the simulated population and empirical data do not have similar amount of alignment, we reject the model. This process leaves us with mathematical models that match the data at both the microscale and macroscale level and thus have potential to represent the underlying mechanisms driving collective motion.

The following references provide relevant background material for this work: 
\begin{itemize}
\item Locust biology and behavior: \citet{Uvarov1966,Uvarov1977}
\item Agent-based modeling: \citet{VicZaf2012} and references therein.
\item Agent-based models for locusts: \citet{AriAya2015} and references therein.
\item Locust field data: \citet{Weinburd2024}
\item Parameter estimation and Bayesian particle filter:
\citet{doucet2001sequential}
\end{itemize}

\end{appendices}

\section*{Declarations}
% See here for details
% https://epubs.siam.org/journal/sials/instructions-for-authors#declarations

%\newpage
\subsection*{1.) Authorship and contributions}
All authors have made substantial intellectual contributions to the work. All authors have read and approved the final manuscript.  In addition, the following contributions occurred: 
\begin{itemize}[label =$\circ$]
\item \textbf{Conceptualization}: Jasper Weinburd, John Maclean, W.~Christopher Strickland, Maryann~E.~Hohn, Rebecca A.~Everett, Andrew J.~Bernoff; 
\item \textbf{Data curation}: Jasper Weinburd, W.~Christopher Strickland; 
\item \textbf{Formal analysis}: Jasper Weinburd, John Maclean, J.~Edward F.~Green, Andrew J.~Bernoff; 
\item \textbf{Funding acquisition}: Jasper Weinburd, John Maclean, W.~Christopher Strickland, J.~Edward F.~Green, Andrew J.~Bernoff; 
\item \textbf{Investigation}: Jasper Weinburd, John Maclean, W.~Christopher Strickland, Maryann~E.~Hohn, Rebecca A.~Everett, Andrew J.~Bernoff; 
\item \textbf{Methodology}: Jasper Weinburd, John Maclean, W.~Christopher Strickland, Maryann~E.~Hohn, Rebecca A.~Everett, Andrew J.~Bernoff; 
\item \textbf{Project administration}: Jasper Weinburd; 
\item \textbf{Computational Resources}: Jasper Weinburd, W.~Christopher Strickland; 
\item \textbf{Software Design}: Jasper Weinburd, John Maclean, W.~Christopher Strickland, Maryann~E.~Hohn, Rebecca A.~Everett, Andrew J.~Bernoff; 
%\item Supervision: Jasper Weinburd; 
\item \textbf{Code Validation}: Jasper Weinburd, John Maclean, Maryann~E.~Hohn, Rebecca A.~Everett, Andrew J.~Bernoff; 
\item \textbf{Data Visualization}: Jasper Weinburd, W.~Christopher Strickland, Maryann~E.~Hohn, Rebecca A.~Everett, Andrew J.~Bernoff; 
\item \textbf{Writing — original draft}: Jasper Weinburd, John Maclean, W.~Christopher Strickland, Maryann~E.~Hohn, Rebecca A.~Everett, Andrew J.~Bernoff; 
\item \textbf{Writing — review \& editing}: Jasper Weinburd, John Maclean, W.~Christopher Strickland, Maryann~E.~Hohn, J.~Edward F.~Green, Rebecca A.~Everett, Andrew J.~Bernoff.
\end{itemize}

\subsubsection*{Use of Artificial Intelligence}
In addition to the normal grammatical suggestions in Overleaf and programming guidance in Matlab and Python, large language models (artificial intelligence) were used in the initial drafting process for some sections of this manuscript, particularly the \nameref{sec:intro} and the \nameref{sec:discussion}. The final prose in this paper is all human-written and the authors take full responsibility for the content.

\subsection*{2.) Conflicts of interest}
%\td{Funding to support open-access publication was received from BLANK}
The authors declare no conflicts of interest.

\subsection*{3.) Data \& code availability}
The empirical data is available from the report where it was originally extracted and analyzed by \citet{Weinburd2024}. Additional data from the particle filter and simulations and the code base will be made available on Github upon publication.

\subsection*{4.) Ethics}
The authors report no applicable ethics considerations.

\subsection*{5.) Funding}
This work was supported by the American Institute of Mathematics under the SQuaREs program, funded by the National Science Foundation and the Fry Foundation.
Part of this work was conducted during a visit by AJB, JW, and RE to the University of Tennessee, Knoxville, WCS and the Department of Mathematics provided facilities and research support. Additionally, WCS was supported by the National Science Foundation Award No. 2410988 and Simons Foundation Collaboration Grant that supports travel.
AJB, JM, and JEFG are recipients of an award from the Australian Research Council (project DP260101231) funded by the Australian Government, which further supported the development of ideas at the core of this project. AJB, JM and JEG acknowledge funding from Analytics for the Australian Grains Industry (AAGI), a co-funded industry investment with Grains Research and Development Corporation (GRDC) and Adelaide University. The authors thank these numerous sources of funding for their support.

\newpage
\bibliographystyle{plainnat}%{siamplain}
\bibliography{locustbib.bib}
\end{document}